# ***Chemical sensing through intrinsic collective dynamics in nanocluster networks***

Bo Xie[*,†], Mingxin Chen[†], Meng Peng[†], Wenhui Chen[†], Chengxiang Cui[†], Saibo Li[‡], Min Han[‡], Peng Mao[*, ‡]

[†]College of Chemical Engineering, Zhejiang University of Technology, Zhejiang 310014, P. R. China

[‡]National Laboratory of Solid State Microstructures, Nanjing University, Nanjing 210093, P. R. China

[*] Corresponding author; E-mail: pmao@nju.edu.cn; xiebo@zjut.edu.cn

# ABSTRACT

Structural evolution can change how a material responds electrically to the same chemical stimulus. Here we show that intrinsic electrical activity in disordered palladium nanocluster networks provides a complementary chemical readout. Hydrogen modulates discrete conductance activity generated under constant direct-current bias. Across 40 exposures of one network, hydrogen recruited activity even as the net conductance response repeatedly reversed sign. Using each recording’s initial-air reference, a frozen linear decoder achieved 94.2% balanced accuracy across held-out fabrication batches, versus 78.5% using conductance level and its history. In situ microscopy revealed heterogeneous junction changes, and network calculations illustrated how such changes can alter the electrical visibility of local dynamics. Intrinsic electrical dynamics thus offer a chemical readout in networks with evolving conductance responses.

# Introduction

Electrical chemical sensors commonly use changes in conductance to monitor chemical exposure. The measured response, however, depends on the state of the sensing material as well as its interaction with the analyte. As in other functional materials, from catalysts to batteries, the surfaces and interfaces involved can reorganize during operation (*1, 2*). In nanostructured chemical sensors, these changes can cause drift and sensitivity loss (*3*), while surface poisoning can suppress the response to a target gas (*4*). A changing conductance response raises the question of whether chemical information can be recovered from other properties of the electrical signal. Biological olfaction offers a complementary perspective: odorants modulate ongoing sensory-neuron firing (*5*), while differences between neurons can coexist with reproducible population representations (*6, 7*). For a material that generates ongoing electrical activity, can chemical modulation of that activity sustain a readout as its state evolves?

Neuromorphic chemical sensors have combined chemically sensitive elements with pulse encoders, threshold switches or neuron-like devices to produce discrete electrical outputs (*8-16*). These approaches connect chemical sensing to representations based on discrete activity. Self-assembled nanoparticle and nanowire networks offer a different starting point, in which collective electrical dynamics can emerge from interactions among disordered junctions (*17, 18*). Some of these networks exhibit intrinsic spiking under sustained direct-current (d.c.) bias, observed as abrupt, irregular conductance changes (*17, 19-25*). Such networks offer the possibility of combining the chemical interface and the source of electrical activity within the same material. In these networks, chemical transduction can potentially act directly on the material dynamics that generate discrete electrical activity.

The interaction of hydrogen ($H_2$) with palladium (Pd) makes Pd nanocluster networks a suitable system for testing this possibility (*26*). Transport in these networks depends on heterogeneous particle contacts, interparticle gaps and the paths they form (*27*). The collective electrical dynamics considered here are observed through the terminal conductance of the network, which reflects local junction changes and their contributions to network transport. The electrical effect of a local event depends not only on the junction itself but also on the surrounding network. As junctions evolve and current redistributes, structural changes can alter the baseline conductance, the local dynamics and the electrical weight with which those dynamics appear at the terminals. A chemical readout based on collective dynamics may therefore differ from one based on changes in conductance level.

Here we show that $H_2$ modulates intrinsic electrical activity in disordered Pd nanocluster networks under constant d.c. bias. Activity recruitment persisted in one network as the net conductance response changed magnitude and sign. Using each recording’s initial-air reference, a common frozen decoder based on activity features distinguished air from $H_2$ exposure across independent devices and fabrication batches, outperforming a decoder based on conductance level and its history. In situ microscopy revealed heterogeneous changes in projected junction morphology, and network modelling illustrated how evolving junctions can alter the electrical visibility of local dynamics. Together, these results establish intrinsic activity as a complementary chemical representation under the tested conditions.

## Network assembly and intrinsic conductance activity

We assembled Pd nanocluster networks directly on prepatterned printed circuit board (PCB) electrodes by conductance-guided cluster-beam deposition (Fig. 1a, fig. S1 and Supplementary Methods S1.1–S1.4). Monitoring conductance during deposition allowed network formation to be followed electrically and provided a common target for terminating growth. Conductance rose as deposited clusters formed paths across the electrodes (*27-29*). Four independently prepared networks reached the 1-$G_0$ target after 512.6–531.8 s under the same 7-W sputtering and 1-V monitoring conditions (Fig. 1b). Target recognition initiated shutter closure and source shutdown; software recognition and confirmed termination were logged separately. Here, $G_0 = 2e^2/h$. The overall rise was punctuated by irregular step-like changes on shorter timescales, visible in native-resolution excerpts from two devices (Fig. 1b and fig. S2), consistent with switching reported in percolating nanoparticle networks (*30, 31*). TEM of separately prepared deposits revealed a disordered assembly containing heterogeneous interparticle gaps and local neck-like contacts (fig. S3 and Supplementary Method S6.1). The conductance-guided protocol provided similar electrical endpoints for the four devices, while microscopy revealed heterogeneous junction geometries in separately prepared deposits.

Stochastic spiking in percolating nanoparticle networks has been linked to local junction dynamics (*31-33*). A representative Pd network exhibited irregular conductance steps and brief excursions throughout a 15,151.22-s (approximately 4.2-h) record at constant 10-V d.c. bias (Fig. 1c), without programmed voltage pulses or a dedicated pulse generator. We calculated unsmoothed increments, $\Delta G_i = G(t_i) - G(t_{i-1})$, and counted those satisfying $|\Delta G_i| > 0.005G_0$. The resulting activity rate, $R_{\text{supra}} = N_{\text{supra}}/T$, measures the frequency of suprathreshold sampled conductance increments over observation time $T$ (Supplementary Methods S2.2–S2.4). The record contained 8,287 detections, giving a mean rate of 0.547 Hz. Periods of frequent activity alternated with relatively quiet intervals throughout the recording. Activity remained detectable across the tested thresholds and after temporal resampling. Gap-defined and fixed-span grouping yielded 2,990 and 3,941 episodes, respectively (fig. S4 and Table S1). Grouping nearby detections reduced the number of counted episodes, while the underlying suprathreshold activity remained evident across the three representations (fig. S4 and Table S1).

Separately acquired recordings of a 20-$k\Omega$ resistor and a blank PCB contained no increments exceeding the same threshold under comparable constant-bias conditions and durations (Fig. 1d). The central part of the increment distribution was also broader in the Pd network (fig. S4g), supporting a network origin for the activity (Supplementary Methods S2.1–S2.3).

Intrinsic activity can depend on electrical drive and network state (*33, 34*). We measured six independently prepared Pd networks at five device-specific biases in randomized order during three air-only sessions at least 12 h apart (Fig. 1e and Table S2). Rates and peak-bias settings varied among devices and sessions. Five devices had an intermediate peak in their three-session median profile, while the sixth had a non-decreasing profile over its tested range. Although none of the six devices met the predefined fixed-state reproducibility criterion (fig. S5a–c), the median between-session Spearman rank correlation was at least 0.7 for each device (fig. S5c). The three activity representations identified the same peak setting in 17 of the 18 device–session profiles (fig. S5e). Start/end anchors also showed within-session changes (fig. S5d and Supplementary Method S2.5). Randomizing the bias order reduced a simple ordering explanation for the within-session profiles, while repeated sessions exposed changes that a single sweep would miss. The intermediate peaks therefore describe operating-state dependence rather than a unique activity-maximizing voltage that can be assigned permanently to each device.

This state dependence motivated testing whether $H_2$ could produce a recognizable activity contrast against a variable electrical background.

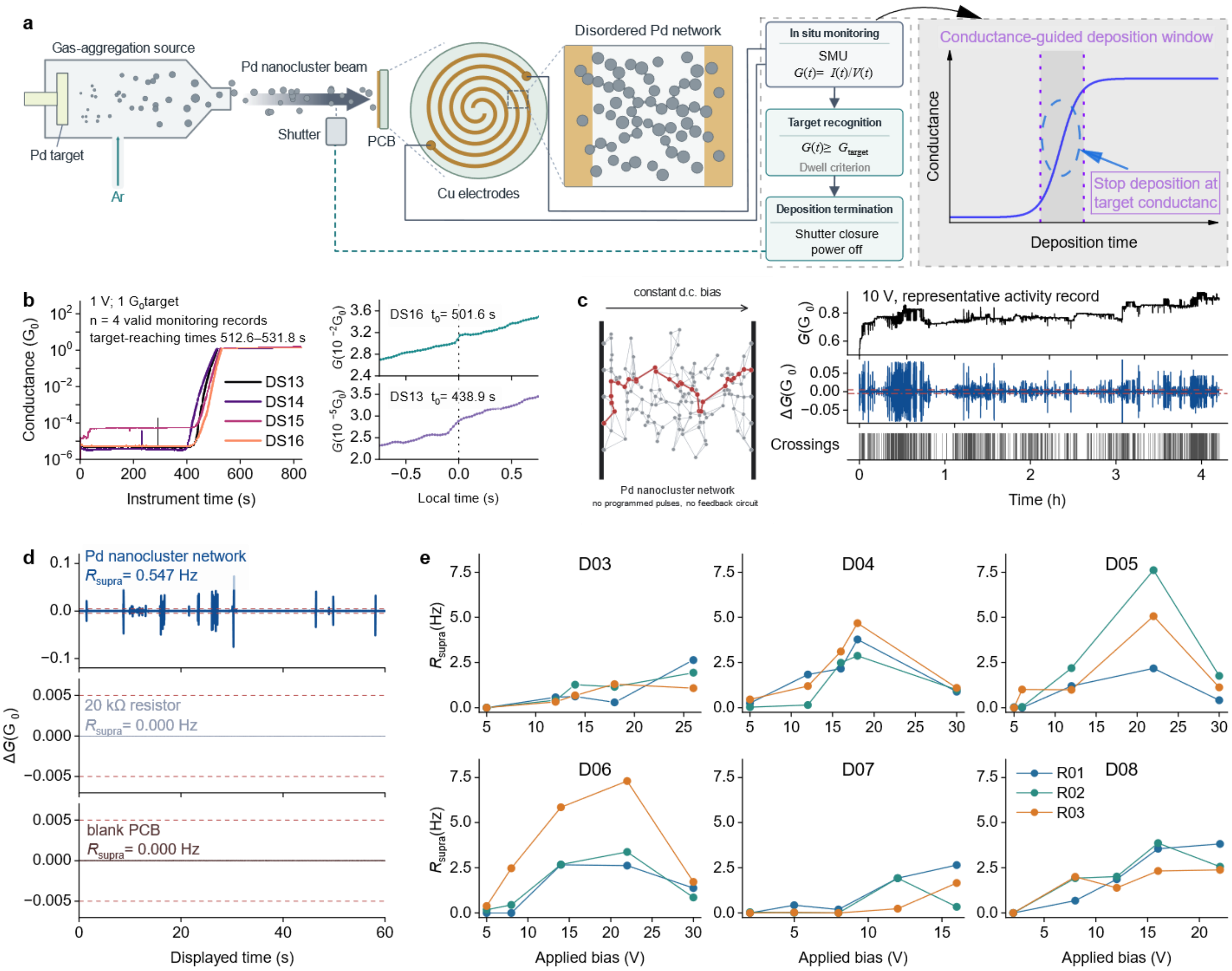

**Fig. 1 | Network assembly and sustained conductance activity.** **a**, Conductance-guided deposition onto interleaved PCB electrodes, with target recognition followed by shutter closure and source shutdown. The geometry and deposition curve in a and highlighted pathway in c are illustrative. **b**, Four independent devices (DS13–DS16; 1-V monitoring bias, 7-W sputtering power). Insets show DS13 and DS16 steps at native resolution; $t_0$ is each inset’s local origin. Markers indicate software target recognition (Supplementary Methods S1.3–S1.4). **c**, Measurement schematic and 4.2-h record at constant 10-V d.c. bias, without programmed pulses or feedback: $G(t)$, unfiltered $\Delta G_i$ and detection raster. Dashed lines mark $\pm 0.005G_0$; raster marks denote individual suprathreshold increments (Supplementary Methods S2.2–S2.4). **d**, Separately acquired Pd, 20-$k\Omega$ resistor and blank-PCB increments over 120–180 s; annotated rates use one complete approximately 4.2-h record per condition. Vertical scales differ. **e**, $R_{supra}$ versus measured bias in six devices (D03–D08). Colours denote three air-only sessions at least 12 h apart, each with five randomized target settings and 300-s analysis windows. Lines follow ascending measured bias. Sessions are within-device repeats (Supplementary Method S2.5). Conductance is expressed in units of $\boldsymbol{G_0} = 2\boldsymbol{e^2/h} = 7.748 \times 10^{-5}$ S.

## Hydrogen-modulated conductance activity

$H_2$ modulated intrinsic electrical activity under constant d.c. bias (Fig. 2a).

At a constant 14-V d.c. bias, exposure to nominally 6,245 ppm $H_2$ shifted the conductance of a representative network and increased the frequency of both positive and negative suprathreshold increments (Fig. 2b). Activity declined after $H_2$ removal and approached its pre-exposure level over the longer recovery interval (fig. S6b and Supplementary Method S3.2). Supplementary Movie S1 illustrates the measurement interface during $H_2$ exposure.

The variation in intrinsic activity seen in Fig. 1e motivated a comparison of the two readouts across sequential bias settings within one network. We compared the relative net conductance response, $S_G$, with the paired $H_2$–air difference in suprathreshold-increment rate, $\Delta R_{\text{supra}}$ (Supplementary Method S3.2). $S_G$ expresses the $H_2$-minus-air difference in conductance medians as a percentage of the preceding-air median. In an illustrative 8-V exposure, the 10-s mean conductance and suprathreshold-increment rate followed different time courses in the same conductance recording (Fig. 2c(i)).

The same network was measured sequentially at 0.5, 8 and 0.5 V, with five nominal 10,000-ppm $H_2$ exposures in each stage (Fig. 2c(ii), fig. S7 and Supplementary Method S3.3). Median net conductance responses were similar: −2.62%, −2.88% and −2.50%, respectively. In contrast, median paired $\Delta R_{\text{supra}}$ values were 0, 20.45 and 0.083 Hz. At the initial low bias, the conductance response was therefore evident with essentially no additional suprathreshold activity. At 8 V, a comparable fractional conductance decrease accompanied pronounced recruitment. Returning to 0.5 V reduced the activity gain toward its initial low-bias level, although air conductance remained shifted. The conductance state was consequently not restored simply by restoring the bias setting. The two readouts thus captured different aspects of the same electrical response. Bias, source-voltage range and measurement history covaried across the three stages, preventing a separate causal assignment to voltage alone.

We measured six independently prepared networks in three shared-gas pairs, each receiving two blocks of nine $H_2$ concentrations in randomized order (Supplementary Method S3.4). Paired gains compared full 180-s $H_2$ exposures with the preceding 60-s air windows. The mean of the six device medians rose from 2.32 Hz in air to 9.83 Hz during $H_2$ (Fig. 2d). Every device had a positive median paired gain across its 18 exposures. Session biases ranged from 12 to 20 V (fig. S8d).

The activity gain varied among networks and was negative at some concentrations in individual devices (Fig. 2e(i)). After combining the two blocks within each device and concentration, the across-device median gain was 3.63 Hz at 1,000 ppm and 10.45 Hz at 39,000 ppm. The nonmonotonic median profile and the variation among devices limit a common rate–concentration calibration (Fig. 2e(ii)).

Activity responses showed concentration-dependent trends, although their magnitude and monotonicity varied among devices and detection rules. Signed concentration correlations were higher for activity in all six devices, whereas absolute correlations were higher in five of six devices (figs. S9 and S10). These descriptive comparisons do not establish a common concentration calibration.

$H_2$ modulated both conductance level and intrinsic activity, providing complementary readouts from the same recording.

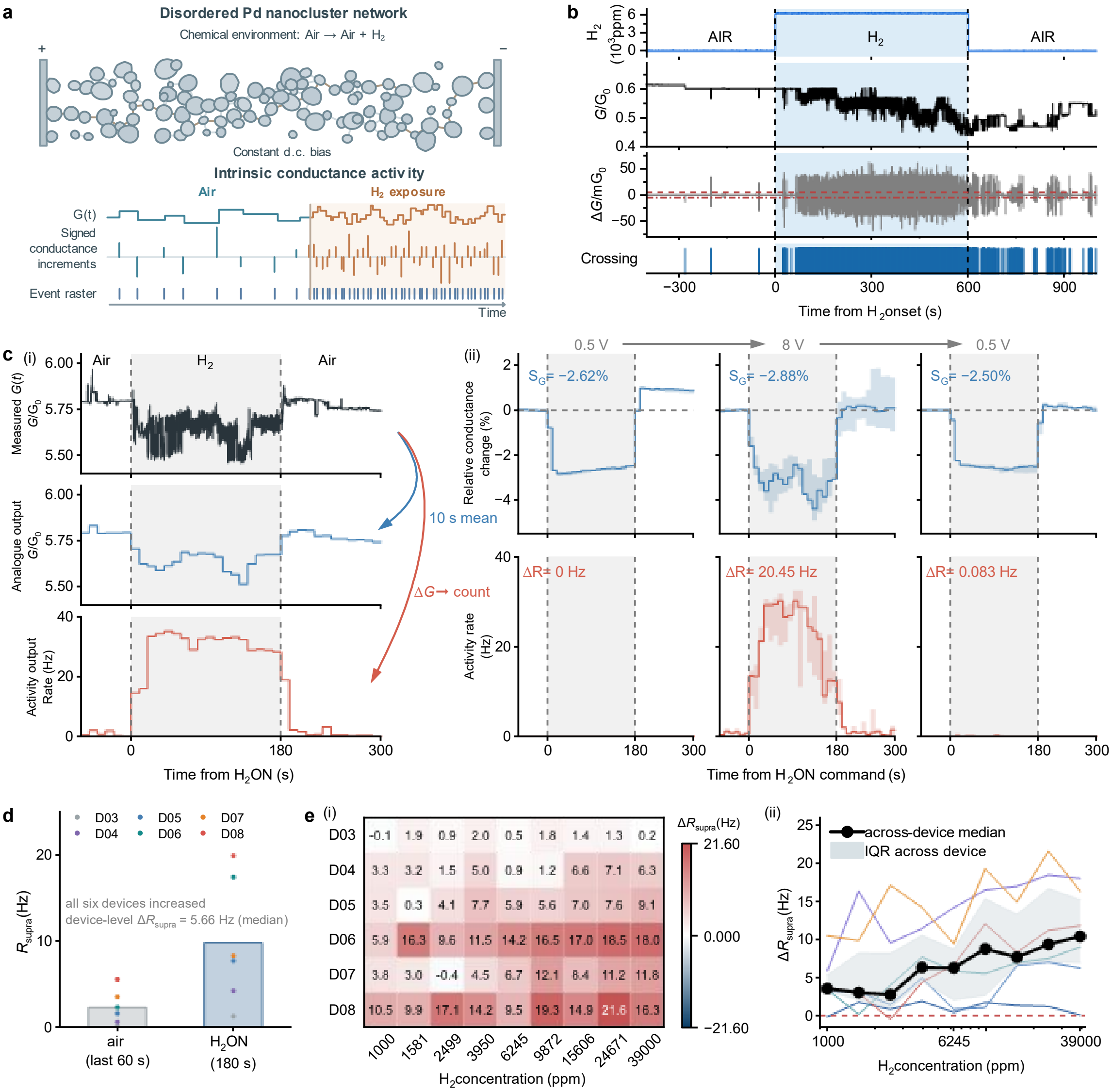

**Fig. 2 | Chemical modulation of intrinsic activity and complementary electrical readouts.** **a**, Schematic of chemical modulation under constant d.c. bias. **b**, $G(t)$, unsmoothed $\Delta G_i$ and increment raster at 14 V during air, 6,245 ppm $H_2$ and recovery; dashed lines mark $\pm 0.005G_0$. **c**, Same-record conductance and activity readouts. (i) Illustrative 8-V Cycle 4, shown as 10-s means and rates. (ii) Sequential 0.5-, 8- and 0.5-V stages, each with five 10,000-ppm exposures. Curves/bands show medians/IQRs across exposures in nonoverlapping 10-s bins. Conductance trajectories use preceding-60-s air means for normalization; $S_G$ uses conductance medians, and $\Delta R_{\text{supra}}$ is the median of paired rate differences. Bias, source range and history covaried, with output-off intervals between stages (Supplementary Method S3.3). **d**, Six-device rates: bars are arithmetic means of device medians across 18 exposures, covering nine concentrations in two randomized blocks. **e**, Paired gains. (i) Cells show medians of two block-specific gains. (ii) Thin lines denote devices; black circles/band show the six-device median/IQR. In c–e, activity uses $|\Delta G| > 0.005G_0$ and paired endpoints compare nominal full-180-s $H_2$ and preceding-60-s air windows. Shading in b,c marks $H_2$ commands. Records and window definitions appear in figs. S6–S10 and Supplementary Methods S3.2–S3.4.

## Persistence and context dependence

Material evolution and contamination can alter gas-sensor responses (*3, 35*). We tested whether $H_2$ recruitment persisted through repeated exposures after prolonged storage and how it varied with gas background (Fig. 3). The storage experiment asked whether recruitment could still be observed in a previously measured network, whereas the background-switching experiments tested how the activity contrast changed with the surrounding gas conditions.

We retested the Pd nanocluster network T15 after approximately six years of storage. Earlier 1-V measurements had documented repeated current increases and decreases during nominal 1% $H_2$ exposures in an approximately 14.5-h record (fig. S11). At a constant 8-V bias, the present measurement contained 40 successive nominal 1% $H_2$ exposures over approximately 5.5 h (Supplementary Method S3.5). Comparing each full ON interval with its preceding 60-s air window gave $S_G$ values from −12.05% to +7.19%, with eight sign changes. All 40 paired activity gains, $\Delta R_{\text{supra}}$, calculated as the full-ON activity rate minus the rate in the preceding 60-s air window, were positive, although their magnitudes and the 10-s activity rates varied within and between exposures (Fig. 3a(i) and fig. S12). The same continuous session thus contained evolving conductance responses together with repeated activity recruitment. The measurements before and after storage used different operating biases.

In E07 and E12, full-window net responses were −10.876% and +7.193%, while paired activity gains were +22.40 and +21.08 Hz, respectively (fig. S13). In E36, $S_G$ over the full $H_2$ window was only +0.048%, while $\Delta R_{\text{supra}}$ was +22.05 Hz (Fig. 3a(ii)). This near-zero full-window contrast contained a time-dependent conductance response: values calculated over the first, middle and final 60 s were −0.560%, +0.304% and +1.443% relative to the same air median. Subwindow median responses are not additive. Using the final 60 s instead of the full ON interval also yielded positive activity gains in all 40 exposures (fig. S13 and Supplementary Method S3.5). Recruitment therefore accompanied negative, positive and near-zero net responses within the same device. All 40 exposures were measured in the same continuous session.

CO adsorption can hinder $H_2$ dissociation on Pd (*35*). Two networks were measured simultaneously through Air-1, nominal 200-ppm CO and Air-2 stages, each with ten $H_2$ exposures (Fig. 3b and Supplementary Method S3.6). For each exposure, $\Delta R_{\text{supra}}$ was the full-ON activity rate minus the rate in the preceding 60-s local background. T15 at 8 V had median paired $\Delta R_{\text{supra}}$ values of 14.72, 22.45 and 13.33 Hz; T26 at 5 V had corresponding medians of 30.85, 13.07 and 18.01 Hz. Both retained positive gains in every CO-stage exposure (fig. S14). The differing stage responses were observed under different operating biases. The $N_2$ carrier in the CO premix and the fixed background order limit attribution of these changes to CO alone. The CO stage increased the median gain in T15 but reduced it in T26. On returning to air, T15 approached its first-air gain, whereas T26 recovered only part of its initial gain. These contrasting trajectories show that preserved positive recruitment need not imply a common quantitative response to a background change.

During sequential Air-1, $N_2$ and Air-2 stages, T46 at 5 V showed weaker recruitment in $N_2$ (Fig. 3c and fig. S15). Median background rates were 0.77, 4.08 and 1.53 Hz, and median $H_2$ rates were 35.38, 10.21 and 37.40 Hz. Median within-exposure gains were 33.40, 4.86 and 35.15 Hz, calculated before stage aggregation (Supplementary Method S3.7). Switching to $N_2$ raised background activity while reducing the $H_2$ rate; returning to air restored a larger separation between the two rates.

The corresponding median $S_G$ values were −1.12%, −2.93% and −1.55%: the larger conductance decrease in $N_2$ accompanied weaker activity recruitment. One $N_2$ exposure in the paired T15 device at 5 V had a nonpositive gain (fig. S15). Gas composition, humidity and measurement history varied together in the fixed sequence. Separate humidity tests exposed four networks twice at each of three measured RH conditions to 6,245 ppm $H_2$. Exposure RH medians spanned 5.0–6.3%, 20.9–23.3% and 35.3–37.0%; operating biases were device-specific. Using the final 60 s of the air and $H_2$ phases, 23 of 24 gains were positive at $0.005G_0$; the remaining gain was −0.10 Hz. The same exposures gave 24 and 22 positive gains at $0.004G_0$ and $0.006G_0$, respectively (fig. S16 and Supplementary Method S3.8). Activity recruitment was therefore observed across all three humidity ranges, with occasional nonpositive gains.

Activity recruitment thus persisted across repeated exposures while remaining sensitive to background and operating conditions. We next tested whether increment-based representations supported a common decoder across independent devices and fabrication batches.

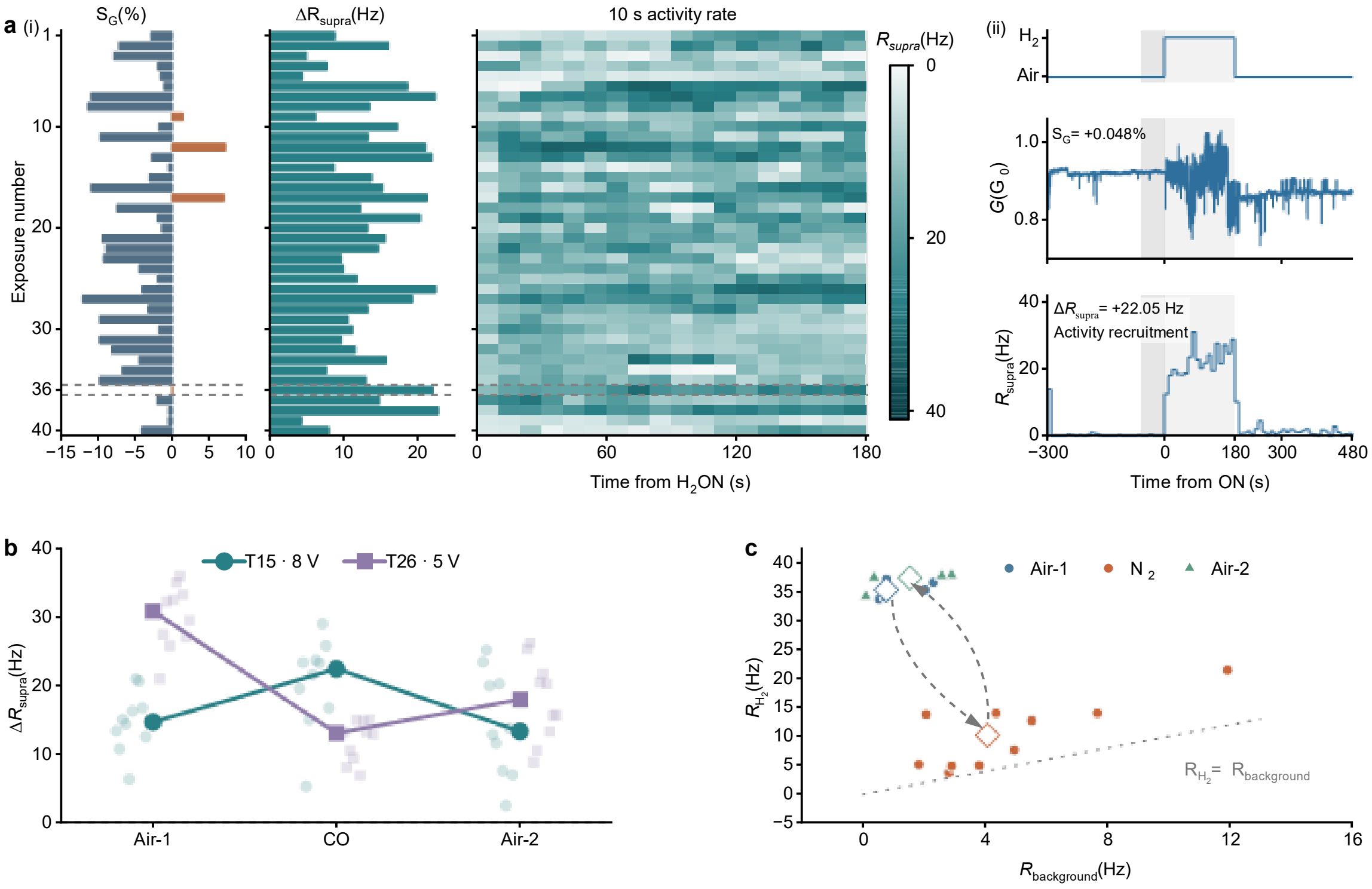

**Fig. 3 | Persistence and context dependence of hydrogen-recruited activity. a**, One approximately 5.5-h T15 record at 8 V after approximately six years of storage. (i) Signed net conductance responses (left), paired activity gains, $\Delta R_{supra}$ (middle), and a heatmap of 10-s activity rates (right) across 40 exposures. ON-aligned 10-s bins are clipped at OFF; missing intervals remain missing. (ii) E36 commands, $G(t)$ and continuous 10-s rates; shading identifies the preceding-60-s air and full-ON statistical windows (Supplementary Method S3.5). Historical measurements used 1 V (fig. S11). **b**, T15 at 8 V (teal circles) and T26 at 5 V (purple squares) through Air-1, nominal 200-ppm CO and Air-2. Pale points show paired activity gains, $\Delta R_{supra}$, for ten exposures per device/stage; large symbols show the within-device stage medians of these gains. CO/$N_2$ carrier and fixed order limit CO-specific attribution (Supplementary Method S3.6). **c**, Background/full-ON rates for 20 T46 exposures at 5 V: five Air-1, ten $N_2$ and five Air-2. Hollow diamonds show separate rate medians; stage gains use individual paired differences. The equality line marks zero gain. Gas composition, humidity and history covaried (Supplementary Method S3.7). Lines/arrows indicate acquisition order. In **a–c**, nominal $H_2$ is 1%; paired endpoints use full ON and preceding-60-s background windows, with $\Delta R_{supra}$ calculated as the ON rate minus the background rate. Exposures are within-device repeats. Air-stage rates in **c** approach the approximately 40-Hz ceiling at 25-ms sampling (figs. S12–S15).

## Transferable chemical readout and early detection

We compared chemical-exposure decoding from conductance-level and increment-based representations (Fig. 4a). ADS1220 analogue-to-digital converter (ADC) records were synchronized to a 40-Hz grid and analysed in causal, nonoverlapping 10-s windows (figs. S17 and S18). Each run’s initial-air increment median and scaled median absolute deviation (MAD) (*36*) defined a fixed reference. Multithreshold features summarized crossings at $k = 4$, 6 and 8 scales, together with signed rates and sign balance (Supplementary Methods S5.1–S5.5). Simultaneous source–measure unit (SMU) and ADC measurements from two networks over three runs per device gave Pearson correlations of 0.294–0.339 between signed conductance increments across the six device–run records. When SMU-derived features were supplied to the frozen ADC-trained decoder without refitting, binary decisions agreed with those from ADC-derived features in 91.87% of eligible windows for T73 and 98.56% for T74 (1,254 windows per device; fig. S18). Despite the relatively low pointwise increment correlations, the window-based representations supported a high degree of decision agreement between the two measurement chains. This technical comparison involved two devices from one batch; subsequent evaluations tested additional devices and batches.

A post hoc analysis after the Final blind test found higher $H_2$ crossing rates at all three thresholds in each of the 26 evaluation devices from four batches (Fig. 4b). At $k = 6$, the batch-equal mean increased from 0.64 Hz in initial air to 27.99 Hz during stable $H_2$. The fraction of $k = 4$ crossings also exceeding $k = 8$, $Q_{8|4} = N_8/N_4$, increased from 0.65 to 0.85. This pooled-count fraction is also sensitive to overall increment scale. The analysis was descriptive and did not guide model or feature selection (Supplementary Method S5.8). Counts were pooled within device and condition before taking the ratio, giving a count-weighted description of the increment distribution rather than independent information about event frequency and size.

Four linear decoders compared analogue conductance with history, continuous-increment statistics, single-threshold activity and multithreshold activity on identical eligible windows (Fig. 4c). The analogue representation described conductance level, slope, variability and recent history. Continuous-increment statistics summarized the distribution of all sampled increments without an event threshold. Single-threshold activity described total, positive and negative rates and sign balance at MAD6; the multithreshold representation additionally sampled rates at MAD4, MAD6 and MAD8. These representations emphasize different properties of the same conductance record, including its level, recent history, increment magnitude and the frequency and sign of suprathreshold changes. Development used 24 devices in 12 pairs from three batches, with whole pairs kept together during model selection and whole-pair or whole-batch outer validation (fig. S19). Stage validation comprised ten devices in five pairs from one additional batch; its interim-inspection and reserve-pair history is documented separately from the independent Final blind test (fig. S20 and Table S4; Supplementary Methods S5.6–S5.7).

Final comprised 16 devices in eight pairs from three batches held out from development. Models were applied without refitting, using each run’s initial-air reference, frozen preprocessing and the fixed 0.5 decision threshold. The technical current cutoff was revised from 10 to 100 mA after model freezing to retain valid higher-current recordings, with the fitted models unchanged (Supplementary Method S5.5). Multithreshold balanced accuracy was 94.17%, versus 78.46% for analogue conductance with history: a 15.71-percentage-point gain (95% whole-pair bootstrap interval, 12.02–20.04). Continuous increments achieved 88.01% and single-threshold activity 92.35% (fig. S21). Increment-based representations also outperformed the analogue baseline among the devices and windows eligible under the original cutoff (Table S5). Thus increment-based representations accounted for most of the improvement, with multiple thresholds adding about 1.8 percentage points over one threshold. Feature-representation sensitivity used grouped development validation (fig. S19 and Supplementary Methods S5.4 and S5.6). Runs shared an exposure/recovery schedule with different concentration orders; command labels defined initial/recovery Air and stable nonzero-$H_2$ holds (Supplementary Methods S5.3 and S5.7). The evaluation tested transfer across devices and fabrication batches under this shared schedule. Balanced accuracy was summarized from device to pair to batch with equal batch weights. The confidence interval was conditional on the observed batches and was calculated by resampling whole device pairs within each batch. In a post hoc analysis of the already unblinded Final set, excluding the 1,642 development windows from T65/T66 R1–R2 changed multithreshold balanced accuracy by −0.00125 percentage points and retained a 15.70-point advantage over analogue conductance with history (fig. S39 and Table S6).

Multithreshold activity outperformed analogue conductance with history in every Final batch (Fig. 4d), although single-threshold activity was slightly better in B2026_08 (90.87% versus 90.64%). It improved device balanced accuracy in nine of ten Stage and fifteen of sixteen Final devices; T79 and T87 were the respective exceptions (Fig. 4e). A classification timeline is shown in fig. S22, and initial-air and recovery-air specificity are compared separately for the Stage and Final cohorts (figs. S20f and S21f).

A separate retrospective alarm analysis evaluated early detection in the Stage and Final recordings (Fig. 4f–h). Alarm models and operating points were fixed using development data from 18 devices at a 5-V source setting (Supplementary Methods S5.9–S5.11). The alarm models used causal 10-s windows updated every second. M1 used low-frequency conductance, M2 used continuous-increment statistics and M4 combined conductance with single-threshold activity. Fig. 4f illustrates one exposure from Stage. Unlike stable-window classification, early warning requires a new alarm after the gas command at an acceptable air-alarm burden. All six candidate models were retained.

We calculated cumulative detection across all 90 Stage and 144 Final device-exposures, including those with a pre-existing alarm or no detection (Fig. 4g). In Final, M2 and M4 newly detected 84.03% and 84.72% of exposures within 30 s of the $H_2$ command, compared with 6.25% for M1. By 60 s, cumulative detection reached 87.50% for M2 and 93.75% for M4.

In Final initial air, M2, M4 and M1 produced 2.46, 2.20 and 1.42 new alarms per device-hour and spent 2.05%, 1.97% and 2.26% of monitoring time in alarm, respectively (Fig. 4h). M2 and M4 met both prespecified initial-air cohort-level limits in Stage and Final: six new alarms per device-hour and 5% occupancy. M0 and M1 also met the limits but detected fewer exposures; activity-only M3 and M5 exceeded them. Recovery-air new-alarm rates were higher for several increment-based models. In Final, M2 produced 22.64 and 22.19 new alarms per device-hour during the first 180 s after $H_2$ OFF and later recovery, respectively; M4 produced 13.06 and 4.12, compared with their initial-air rates of 2.46 and 2.20 (fig. S24f). M2 alarm occupancy also rose to 69.97% and 28.80% in these recovery intervals. The Source Data for fig. S24 report new-alarm rates and alarm occupancy for all six models in Stage and Final across initial air and both recovery intervals. Recovery air denotes a zero-$H_2$ command and does not establish complete gas clearance or device reset (Supplementary Methods S5.10–S5.11). Alarm-start rate and occupancy capture frequent brief alarms and prolonged alarms, respectively. The lower late-recovery alarm rate of M4 relative to M2 suggests an advantage of combining conductance-level and activity features during recovery. The activity-only failures show that a representation successful for stable exposure windows need not suffice for continuous early warning.

Increment-based representations improved cross-device exposure decoding. For continuous alarm evaluation, both detection latency and the evolving electrical background influenced the advantages of individual representations.

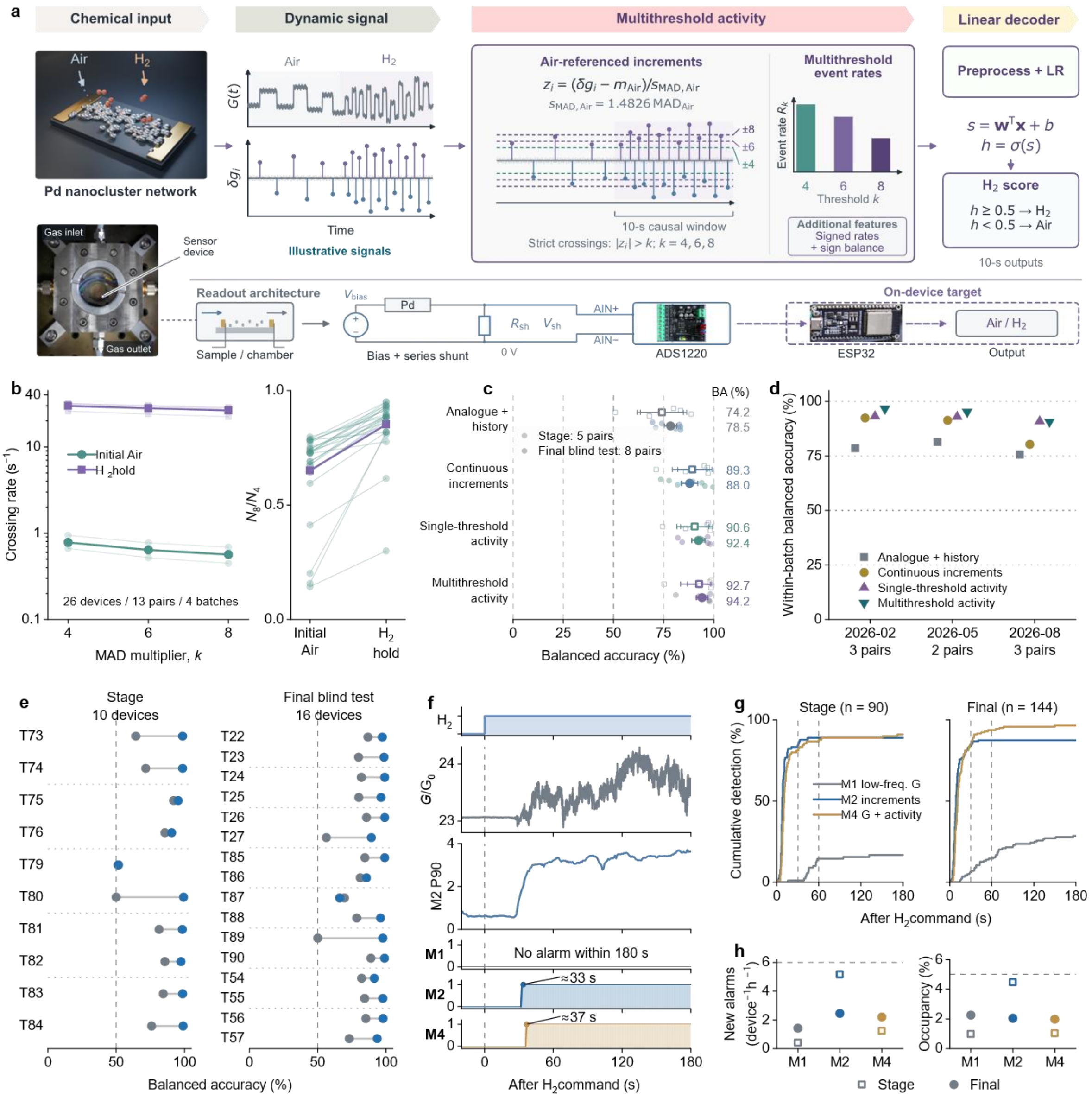

**Fig. 4 | Transferable exposure decoding and retrospective early detection. a,** Multithreshold representation, ADS1220 readout and logistic regression (LR). ESP32 inference is a proposed deployment target. **b,** Post-Final-test descriptive comparison, specified after model freezing: 26 devices, 13 pairs, four batches. Left, crossing rates at $k$ = 4, 6, 8 on logarithmic axes; thin/thick lines show batch/batch-equal means. Right, device/condition-pooled $N_8/N_4$;

thin lines pair devices and the thick line averages batches equally. Reference-calibration and recovery windows are excluded (Supplementary Method S5.8). **c,** Balanced accuracy on identical eligible windows: Stage, ten devices/five pairs/one batch/12,540 windows; Final, 16 devices/eight pairs/three held-out batches/20,064 windows. Open squares/filled circles identify cohorts; small symbols denote pairs. Bars show 95% whole-pair bootstrap intervals within fixed batches. Devices, pairs and batches are averaged in that order with equal batch weight (Supplementary Method S5.7). d, Final batch accuracies (three, two and three pairs). e, Device-paired analogue-with-history and multithreshold accuracies. f, T74/R1/E01 (Stage), 5,000 ppm $H_2$ and 5-V source setting: commands, conductance, $\log[1+P_{90}/P_{90,\mathrm{Air}}]$ and alarms. $P_{90}$ is the window 90th-percentile absolute increment; Air is the initial-air reference. M1 uses low-frequency conductance, M2 continuous increments and M4 conductance plus single-threshold activity. Causal 10-s windows update every second; first M2/M4 alarms occur at approximately 33/37 s, with no new M1 alarm in the displayed 180 s. g, New-detection proportions across all 90 Stage and 144 Final device-exposures, including pre-existing alarms and misses. h, Initial-air alarm rate/occupancy; dashed limits mark six starts per device-hour and 5%. Panels f–h show three of six models developed on 18 devices in nine pairs; inference is offline and exposures are nested within devices (fig. S24 and Supplementary Methods S5.9–S5.11).

## Local junction dynamics and electrical visibility

Local structural dynamics can affect both junction conductance and the visibility of junction changes at network terminals. We combined projected morphology measurements with static transport calculations and an illustrative dynamic model to examine these relationships (Fig. 5).

We imaged the same field of view before $H_2$ introduction, during exposure at approximately 0.4 mbar and after withdrawal (Fig. 5a and Supplementary Methods S6.2–S6.3). The apparent width of one neck-like region increased from approximately 3.0 to 6.2 nm during exposure and decreased to 4.7 nm after withdrawal. One minimum projected interparticle separation remained approximately 1.7 nm during exposure and increased to 3.1 nm afterwards. Another gap widened from 3.8 to 5.1 nm and returned to approximately 3.8 nm. These local regions thus showed different directions and degrees of recovery rather than a uniform geometric response. Such partially retained changes in neck width and interparticle separation could alter network transport after exposure. These observations complement reports of hydrogen-associated transformations and reshaping in Pd nanocrystals (*37*). They resolve projected morphology; three-dimensional junction geometry, phase identity and the electrically dominant contacts remain undetermined.

Static calculations on a separate TEM-derived network of 376 nodes and 578 candidate edges showed highly unequal differential sensitivities of terminal conductance to edge conductance (Fig. 5b(i), fig.

S25 and Supplementary Methods S6.4–S6.5). For a linear resistor network under fixed terminal bias $V$, the differential sensitivity of terminal conductance to an edge conductance is given by $S_e = \frac{\partial G_{\mathrm{net}}}{\partial g_e} = (\frac{\Delta V_e}{V})^2$, where $\Delta V_e$ is the voltage drop across edge $e$ (Supplementary Method S6.5). For small edge-conductance changes, $\delta G_{\mathrm{net}} \approx \Sigma_e S_e \delta g_e$. Thus equal local conductance changes can produce different terminal increments because their electrical weights differ. The circuit in Fig. 5b(ii) illustrates this relation; it is a schematic rather than a result of the TEM-derived calculation. We then applied finite channel-appearance or contact-rearrangement perturbations to one edge at a time. Across two perturbation types and two disorder realizations, the top 29 independently ranked edges accounted for 73.2–89.3% of each sum of 578 absolute single-edge effects (Fig. 5b(iii)). These are shares of summed separate perturbations. Gap-class edges formed 86.2–100% of those sets, compared with 49.3% of all candidate edges (fig. S25e), consistent with gap-mediated switching as a possible local contribution (*30*). Differential sensitivity describes the local slope of terminal conductance with respect to edge conductance; the finite perturbations assess a specified transmission change. Their concentration among few edges means that similar local changes can have very different electrical visibility at the terminals.

A TEM-informed dynamic model combined fast switching, chemical modulation and slow residual geometry to examine activity recruitment under electrical reweighting (Fig. 5c and Supplementary Method S6.11). Comparing geometries at a common fast-state vector isolated changes in electrical weighting from changes in fast configuration. Same-state sham branches retained prior history and continued air input, providing a matched comparison with $H_2$ exposure. In the selected trajectory, $H_2$ produced more suprathreshold increments than preceding air and same-state sham in two successive cycles, while residual gap evolution changed edge sensitivities. In these selected cycles, removing direct chemical modulation of switching rates returned counts to sham values. Of 48 persistent-slow adjacent-cycle pairs, two met both the electrical-reweighting and activity-recruitment criteria. They belonged to one trajectory and shared cycle 3; one remained qualified under the alternative common-fast-state check (fig. S26). Within the selected model trajectory, chemical recruitment remained visible as the mapping from local dynamics to terminal increments changed. Movie S2 distinguishes this simulation from two experimental decoding records from held-out batches.

We next perturbed the networks experimentally through further cluster deposition, asking how altered connections affected $H_2$ recruitment in the same devices. Increment detection was calibrated to each record’s air background (fig. S27), and the paired comparisons were drawn from the broader set of measured electrical working points (fig. S28). Across 15 matched-set-bias before/after comparisons in four devices, recruitment decreased in nine and increased in six (Fig. 5d and Supplementary Methods S4.1–S4.3). Median changes were +0.24 Hz in seven unchanged-current-range pairs and −16.68 Hz in eight range-changed pairs. The latter median stayed negative across record-specific MAD settings but could reverse under a common pairwise amplitude cutoff (figs. S27–S29). Unchanged-range pairs used 18/28 V and range-changed pairs 5/10 V. Additional low-bias records also showed contrasting activity at overlapping conductance levels (fig. S28d,e). The changes in activity recruitment following redeposition varied with electrical operating conditions and detection rule, and did not follow a common connectivity–activity relationship.

We also examined whether transport and chemical activity depended on preceding electrical paths or gas-exposure sequences (figs. S30–S33 and Supplementary Methods S4.4–S4.6). Bidirectional *I–V* cycling in six networks probed whether repeated driving approached a reproducible transport state. None of the 36 device–run–stage series met the predefined convergence criterion: late-cycle hysteresis-area changes remained above the specified tolerance (fig. S30). Fixed-bias conditioning experiments then brought low- and high-bias paths to the same device-specific anchor before $H_2$ or matched sham exposure. The preceding-air path imprint decreased toward the end of the relaxation period in five of six devices (fig. S31), yet the prespecified chemical-by-history contrast in clustered-event rate was positive in three devices and negative in three (fig. S32). Thus relaxing an air-state path difference did not establish a common direction of chemical history dependence.

Counterbalanced $H_2$/$D_2$ tests on four networks asked whether isotope substitution produced a common activity contrast. Rate and increment-magnitude differences varied with device and exposure sequence (fig. S33). In the more active records, threshold crossings occupied 81–92.5% of valid sample intervals, reducing the available range for rate discrimination; separate gas lines and unverified specimen composition further limit isotope attribution. These tests retain evidence of state- and sequence-dependent responses without selecting a unique microscopic origin.

Memory can alter simulated network spiking (*38*). A separate qualitative junction-state model illustrated chemical recruitment and slow-state relaxation (figs. S35, S36 and S37a–d), whereas finite-rate transport candidates failed to reproduce the recorded high-activity air tail (fig. S37e,f). These distinct implementations test complementary aspects of the proposed physical picture rather than reconstructing all measured dynamics quantitatively (Supplementary Methods S6.6–S6.10).

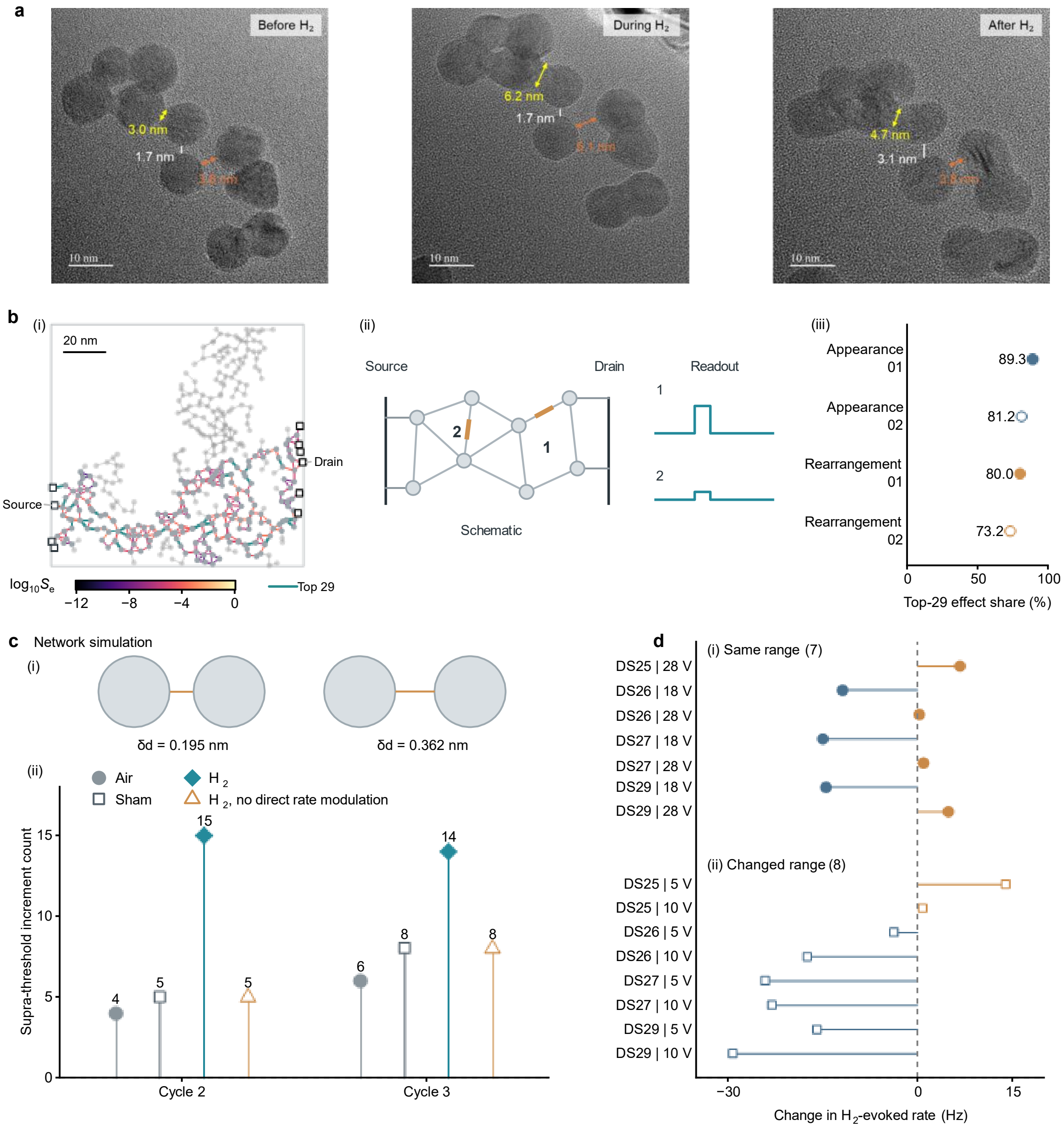

**Fig. 5 | Local structural evolution and** elec**tri**c**al visibility of chemical activity. a,** Same-field TEM before, during approximately 0.4-mbar $H_2$ and after withdrawal. Labels denote projected neck width/minimum particle separation; scale bars, 10 nm. **b,** Separate 376-node/578-edge TEM-derived network. (i) Colours show $\log_{10} S_e$, where $S_e =$

$\frac{\partial G_{\mathrm{net}}}{\partial g_e} = (\frac{\Delta V_e}{V})^2$. Open squares denote virtual electrodes, pale grey $S_e \leq 10^{-12}$, and teal the top 29 channel-appearance edges in realization 01; scale bar, 20 nm. (ii) Illustrative circuit and terminal signals for perturbations at two sites. (iii) Top-29 share of the sum of all 578 absolute single-edge effects, independently ranked per case. Blue/orange denote channel appearance/contact rearrangement; filled/open symbols denote realizations 01/02 (fig. S25 and Supplementary Methods S6.4–S6.5). **c,** Two selected simulated cycles. (i) Residual gap shifts. (ii) Counts above $0.005G_0$ over 29.95 dimensionless model-time units per condition. Two of 48 persistent-slow adjacent pairs met both selection criteria; they shared cycle 3 in one trajectory, and one passed the alternative common-fast-state check. All 96 pairs, including 48 rapid-reference pairs, appear in fig. S26 (Supplementary Method S6.11). **d,** Post-minus-pre-redeposition $H_2$–air increment-rate gain at matched set bias (15 comparisons, four devices; AIR-MAD6). Filled circles/open squares denote unchanged/changed current range; orange/blue denote increases/decreases (fig. S29 and Supplementary Methods S4.2–S4.3).

## Discussion

The electrical response of a chemically sensitive material need not be represented solely by changes in conductance level. In Pd nanocluster networks, $H_2$ modulates activity already present under constant bias, and the activity and net conductance representations respond differently to evolving network states. A nearly vanishing full-exposure conductance contrast can accompany pronounced activity recruitment. Recent studies have used conductance changes to read $H_2$ exposure in cluster-assembled Pd films (*39*) and observed temperature-dependent response reversals in nanogranular Pd (*40*). Our results extend this perspective by identifying intrinsic activity as a complementary representation of the same electrical record. A net conductance response summarizes the separation between two levels, whereas an activity rate reports how frequently the intervening trace changes by more than a specified amount. Conductance fluctuations can therefore retain a chemical contrast even when the full-exposure median conductance differs little from its air reference, as observed in E36. Changes in local junction dynamics and their electrical contributions offer possible physical explanations for this behaviour.

Repeated chemical recruitment does not necessarily require an invariant electrical background. Atomistic simulations of supported Au nanoclusters have shown that electrical bias can drive structural evolution through conductive-link growth and Joule-heating-induced rupture (*41*). Reproducing the external measurement conditions therefore need not reproduce the internal network state. In the six-device air-only experiment, bias-dependent activity failed the predefined fixed-state criterion. In a separate repeated-exposure experiment, T15 maintained positive $H_2$ recruitment as its net conductance response reversed sign. Background switching and nonpositive gains under some conditions show that the contrast remains dependent on operating state and environment. The storage experiment establishes renewed activity recruitment in a previously measured device at a different bias; it does not isolate ageing effects or establish calibration-free long-term stability. It is the contrast between $H_2$ and air, rather than a fixed absolute activity rate, that persisted during the repeated-exposure experiment.

The cross-device decoding advantage was already evident in continuous-increment statistics and single-threshold activity. Useful chemical information was therefore accessible even without explicit threshold-based event detection, and adding multiple thresholds provided only a modest further improvement over single-threshold activity. Work on percolating networks has quantified signal complexity (*42*), and chemical-sensing studies have extracted information from transients and response waveforms (*43, 44*). Here, windowed activity features support a common model across fabrication batches. Nested threshold counts couple increment magnitude and activity rate, and the present comparisons do not isolate an independent contribution from fine temporal organization or establish a spike-timing code. Initial-air normalization places heterogeneous recordings on a common reference scale, while held-out batches test its usefulness beyond development networks. This supports shared decoding without requiring identical microscopic dynamics. The different early-warning outcome further shows that useful information depends on the task: stable exposure classification and a continuous alarm impose different background requirements.

Electrical visibility offers a physical interpretation of this state dependence. Graph-based studies have mapped nanowire connectivity (*45*) and related nanoparticle structure to plasmonic response (*46*), while Pd-film studies link hydrogen responses to coverage and gaps (*47*). Our static transport calculations show that the electrical effect of a local conductance change depends strongly on its location within the network. The dynamic model additionally couples local switching to chemical input and structural evolution, allowing both the switching and its electrical visibility to change. The paired simulation shows that chemical recruitment can remain visible during reweighting, but only a small, selected subset of the tested pairs met both criteria. TEM under bias has resolved local restructuring in Au cluster films (*48*). Synchronized imaging and electrical recording under $H_2$ would be needed to connect specific Pd junction changes to terminal increments; the separate TEM specimens and models provide explanatory evidence without that event-by-event correspondence. Electrical reweighting also helps interpret the varied redeposition outcomes: changing a connection can alter both local dynamics and their terminal visibility.

Transfer currently requires each recording’s initial-air reference and has been evaluated with a common exposure/recovery schedule. Timing and recovery history may contribute, so arbitrary gas schedules and universal concentration quantification remain unvalidated (fig. S23). Randomized exposure timing and matched air-only switches would discriminate chemical information from programme-dependent information; the alarm results likewise require prospective online evaluation.

Preliminary Pt observations suggest a possible extension beyond Pd: 53 of 54 channel-exposures had positive gains at $0.005G_0$ and all 54 under initial-air MAD6 (fig. S34). Net conductance responses had both signs, suggesting that the coexistence of activity recruitment and variable conductance response may extend to a second metal. However, the six acquisition-channel series are not six independently verified physical devices. Matched sham exposures would help distinguish hydrogen-associated activity from concurrent environmental changes. Verification of device identities would also be required for an independent cross-device assessment. Extending the principle to another material therefore requires establishing its own activity source, chemical coupling and operating range.

More generally, intrinsic electrical dynamics offer a way to represent chemical exposure beyond changes in conductance level. In disordered nanocluster networks, the modulation of these dynamics can retain useful chemical contrast as the net conductance response changes and can support a common readout across independently fabricated devices.

# Materials and methods

## Nanocluster network fabrication and deposition

Pd networks were assembled on two-terminal PCB devices with interleaved spiral Cu electrodes of approximately 100-μm linewidth and spacing (fig. S1), using a gas-aggregation sputtering source (*49-51*). Conductance monitoring triggered shutter closure and source shutdown at the prescribed target. The four principal records used 7-W sputtering and a 1-V measurement bias; the controller used a 1-s history window and 1.5-s dwell setting. Software target recognition and confirmed termination were logged separately (Fig. 1b; Supplementary Methods S1.1–S1.4).

## Electrical measurements and conductance-activity analysis

Constant-bias measurements used a Keithley 2602B source–measure unit (SMU), with instrument-buffer current, voltage and timestamps and digital filtering disabled. The long-duration record and electrical controls used nominal 20-ms sampling; subsequent SMU protocols generally used 25 ms. Conductance was reconstructed from measured $I/V$ except for the instrument-reported T15 series specified in Supplementary Method S3.5. The operational detector counted unsmoothed increments satisfying $|\Delta G_i| > 0.005\ G_0$; activity rate divided counts by the protocol-specific observation time. Increment boundaries, valid time, episode grouping and sampling sensitivities are defined in Supplementary Methods S2.1–S2.4 and S2.6.

Six independent networks underwent three air-only sessions at least 12 h apart, each with five randomized device-specific bias settings and start/end anchors. Analysis used the final 300 s of each approximately 420-s target record (fig. S5 and Supplementary Method S2.5).

## Chemical exposure and electrical-state protocols

Metered $H_2$ and dried or humidified compressor air entered a mixing vessel upstream of the chamber (fig. S38). Flow ratios defined nominal concentrations, and gas commands defined analysis boundaries. Six networks in three simultaneous pairs received two randomized blocks of nine concentrations with nominal 180-s exposures. Same-record net conductance responses used window medians; activity gains used paired rate differences. Window and increment-boundary definitions vary by protocol. A separate sequential-bias experiment used 0.5, 8 and 0.5 V with five exposures per stage (Fig. 2, figs. S6–S10 and Supplementary Methods S3.1–S3.4).

Further protocols comprised 40 T15 exposures after storage, CO-background and Air–$N_2$–Air switching, and humidity tests (Fig. 3, figs. S11–S16 and Supplementary Methods S3.5–S3.8). Electrical-state mapping, redeposition, *I–V* cycling, $H_2$/sham conditioning, isotope substitution and Pt measurements used experiment-specific detectors, windows and statistical units (Fig. 5d, figs. S27–S34 and Supplementary Methods S4.1–S4.7).

## Digital acquisition and chemical decoding

An ADS1220 measured the voltage across a series sampling resistor. Run-specific calibration and hardware-clock alignment reconstructed conductance on a paired 40-Hz grid (figs. S17 and S18; Supplementary Methods S5.1–S5.2). Each recording supplied a fixed initial-air reference, with scaled MAD defining normalized increment thresholds (*36*). Four linear classifiers compared the same eligible nonoverlapping causal 10-s windows. Development used 24 devices in 12 pairs from three batches, with grouped validation and training-only preprocessing. Feature rules, learned preprocessing, coefficients and the 0.5 decision threshold were fixed for Stage and Final; eligibility used the 100-mA current-QC rule (Supplementary Methods S5.3–S5.7 and Table S5). The 30,066-window training cache includes 1,642 windows outside strict raw-source feature-reproduction coverage, documented in Supplementary Method S5.2 and Table S3. Post-test feature and activity comparisons are identified in Supplementary Methods S5.4 and S5.8.

A separate retrospective early-detection analysis used six alarm models developed on the 18-device, nine-pair subset at a 5-V source setting. Causal 10-s windows updated every second, with model-specific thresholds selected from development initial air and a shared confirmation/hold/release rule. Detection proportions included every evaluation exposure, with pre-existing alarms and misses counted as unsuccessful new detections. Initial-air and recovery-air alarm burdens were evaluated separately (Fig. 4f–h, fig. S24 and Supplementary Methods S5.9–S5.11). Inference was offline; Fig. 4a shows ESP32 deployment as a target architecture.

## Structural characterization and network modelling

Separate specimens were examined by HAADF-STEM and by a 300-kV FEI Titan environmental TEM before, during approximately 0.4-mbar $H_2$ and after withdrawal. Measurements describe projected neck widths and particle separations (Fig. 5a; Supplementary Methods S6.1–S6.3). A separate TEM-derived 376-node/578-edge network supplied static differential sensitivities and finite single-edge perturbations (Fig. 5b, fig. S25 and Supplementary Methods S6.4–S6.5). Distinct qualitative junction-state and finite-rate transport models are specified in Supplementary Methods S6.6–S6.10 (figs. S35–S37). The structural-evolution model carried residual history across cycles and compared full $H_2$ with same-state sham and removal of direct fast-rate modulation. Its topology, observation operator, parameters and pair-selection criteria are specified in Supplementary Method S6.11 (Fig. 5c, fig. S26 and Movie S2).

## Statistical analysis

Paired contrasts were calculated before aggregation: within exposures for chemical gains, within devices at matched bias for redeposition, and through the specified path/gas contrasts for conditioning. Sessions, exposures and windows were repeated observations within devices; simultaneously measured devices also shared gas delivery. Concentration correlations were compared descriptively using six device summaries (Supplementary Method S3.4). Conditioning intervals used device bootstrap resampling, which does not remove shared-pair dependence. Decoder balanced accuracy was calculated per device, averaged within pair and batch, then equally across batches; 95% intervals resampled whole pairs within fixed observed batches without refitting. Alarm burden used monitored device-hours and detection used all device-exposures. Data eligibility followed acquisition-quality criteria. Experiment-specific tests, resampling settings and missing-data rules are given in Supplementary Methods S2.5, S3.4–S3.8, S4.2–S4.7 and S5.7–S5.11.

## Acknowledgments

**Funding:** This work was supported by the Zhejiang Provincial Natural Science Foundation of China under grant no. LD25F020004, the National Natural Science Foundation of China under grant nos. 12574309, 12374256, and 12274213 and the Open Foundation of the National Laboratory of Solid State Microstructures (grant no. M39067).

We thank Prof. Paolo Milani and members of his group at the University of Milan for hosting B.X. during his research visit in 2024 and for stimulating discussions on the neuromorphic behaviour of nanocluster networks, which helped inspire the present study.

**Author contributions:** Conceptualization: B.X. and *P*.M.; Methodology: *P*.M. and M.H.; Formal analysis: B.X. and *P*.M.; Investigation: B.X., M.*C*., M.*P*., W.*C*., *C*.*C*., and *S*.L.; Supervision: B.X. and *P*.M.; Project administration: B.X.; Writing – original draft: B.X.; Writing – review and editing: B.X., *P*.M., and M.H.

**Competing interests:** The authors declare no competing interests.

**Data, code, and materials availability.** The electrical recordings, gas-command logs, microscopy data, figure source data, simulation inputs and outputs, complete frozen training cache, and recovered paired products will be deposited before publication together with the custom code used for conductance-activity analysis, chemical-exposure decoding, retrospective alarm evaluation, and network modelling in Zenodo (https://doi.org/10.5281/zenodo.25079120). The archive includes an index for the figure source data, the frozen decoder and alarm-model specifications, training and quality-control configurations, and instructions for reproducing the analyses. Supplementary Method S5.2 and Table S3 describe the provenance of the training cache. Fabrication and specimen preparation are described in Materials and Methods and the Supplementary Information. [ACCESS TO PHYSICAL SAMPLES TO BE CONFIRMED.]

Supplementary

# ***Chemical sensing through intrinsic collective dynamics in nanocluster networks***

Bo Xie[*,†], Mingxin Chen[†], Meng Peng[†], Wenhui Chen[†], Chengxiang Cui[†], Saibo Li[‡], Min Han[‡], Peng Mao[*, ‡]

[†]College of Chemical Engineering, Zhejiang University of Technology, Zhejiang 310014, P. R. China

[‡]National Laboratory of Solid State Microstructures, Nanjing University, Nanjing 210093, P. R. China

[*] Corresponding author; E-mail: pmao@nju.edu.cn; xiebo@zjut.edu.cn

# Supplementary Information

## Table of Contents:

# Supplementary Figures

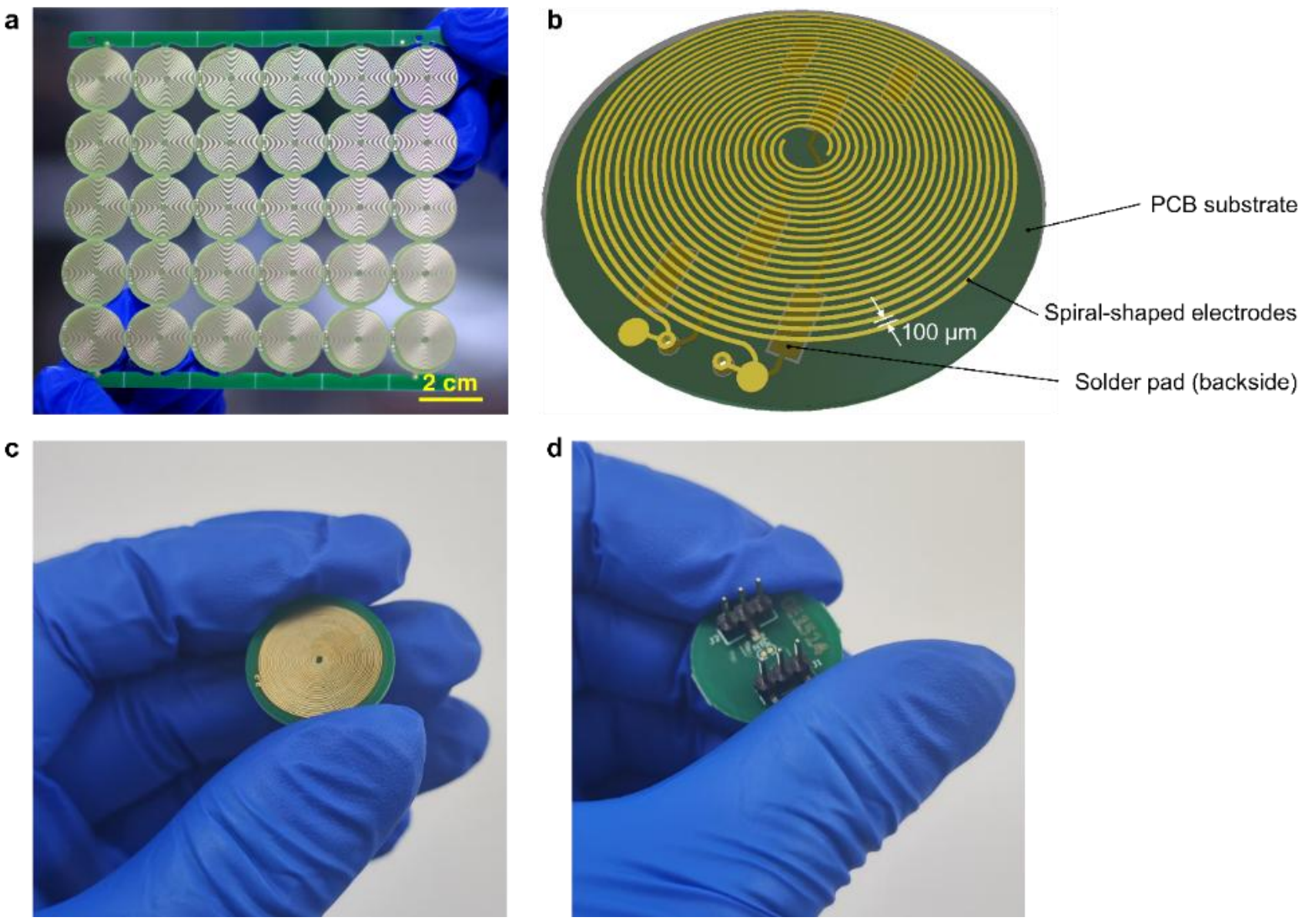

**fig. S1 | Printed circuit board (PCB) electrode platform for conductance-guided assembly of Pd nanocluster networks.**

**a**, Photograph of a 6 × 5 array of PCB electrode substrates used for parallel device preparation, showing the array-based device preparation platform. **b**, Schematic of an individual device. A circular PCB (20 mm in diameter) contains two interleaved spiral Cu electrodes with a linewidth and inter-electrode spacing of approximately 100 μm. Pd nanoclusters are deposited directly onto the electrode region to form a disordered network spanning the electrode gaps. Metallized through-vias connect the front-side electrodes to backside contact pads. **c**, Photograph of the front side of an individual device showing the spiral electrodes. **d**, Photograph of the backside with mounted header pins. Two pins provide electrical connections to the device electrodes, whereas the remaining four provide mechanical support and are electrically inactive. The device therefore operates as a two-terminal element (Supplementary Method S1.1).

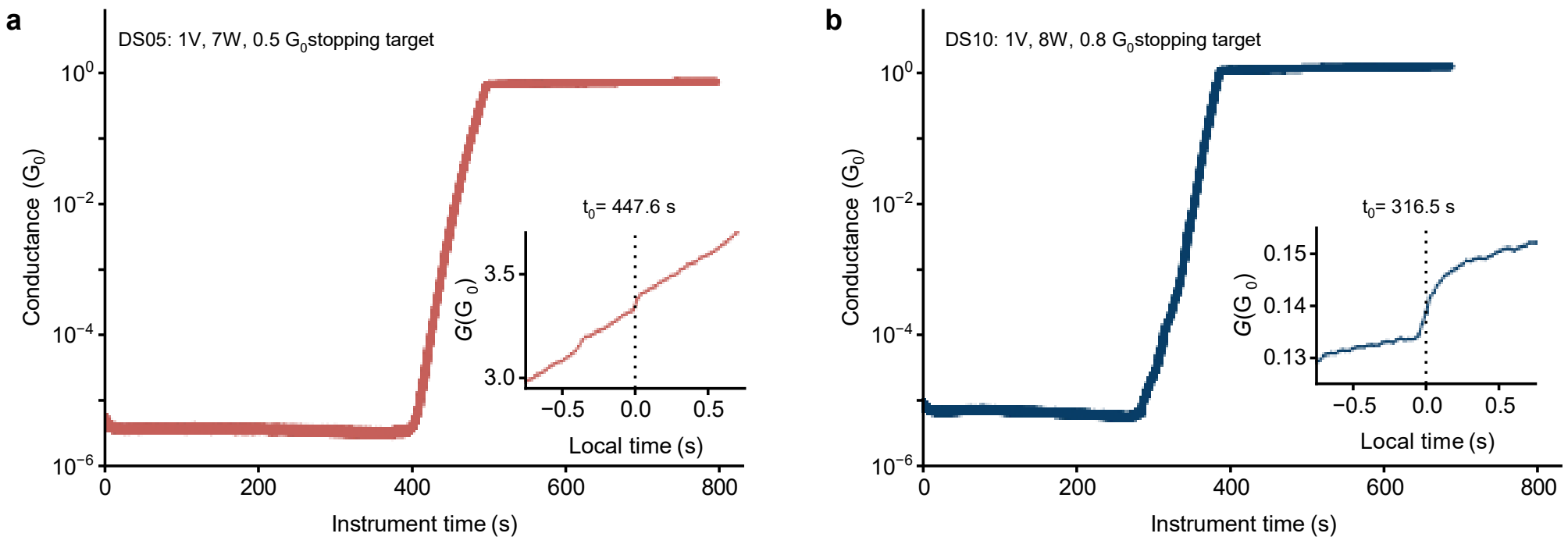

**fig. S2 | Stepwise conductance evolution during Pd nanocluster deposition.**

**a,** Conductance evolution for device DS05, recorded at a measurement bias of 1 V and a sputtering power of 7 W, with a prescribed conductance target of 0.5 $G_0$. The inset shows an enlarged segment around 447.6 s, highlighting an abrupt conductance increment. **b,** Corresponding deposition trace for device DS10, recorded at a measurement bias of 1 V and a sputtering power of 8 W, with a target conductance of 0.8 $G_0$. The inset highlights an abrupt conductance increment around 316.5 s (Supplementary Methods S1.2–S1.4). These independently prepared devices were measured under different stopping targets and sputtering powers. They provide additional examples of stepwise conductance evolution and were not included in the target-reaching-time statistics of the four-device cohort shown in Fig. 1b.

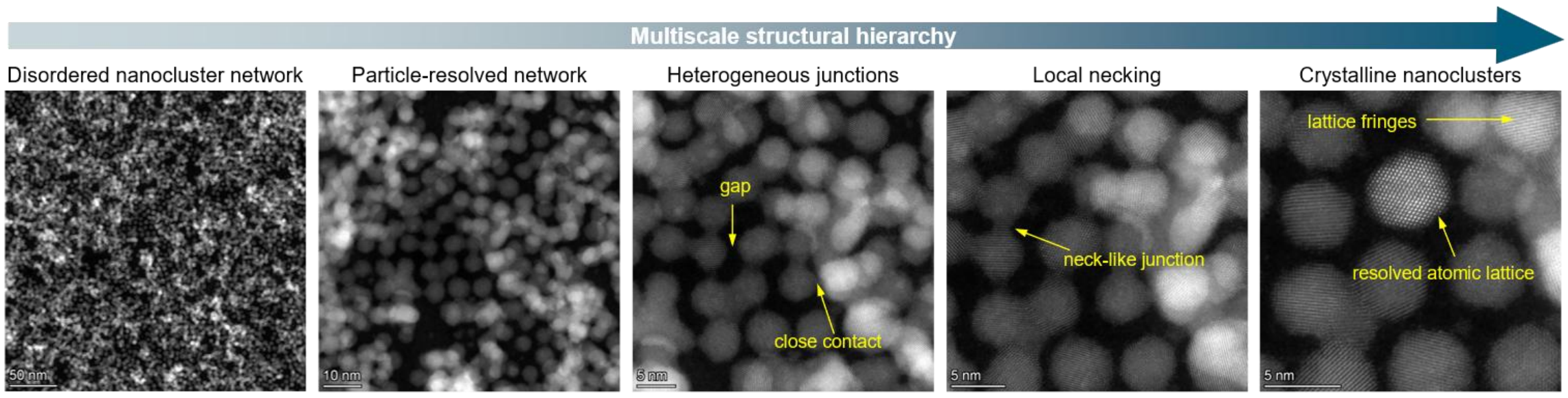

**fig. S3 | Multiscale structure of Pd nanocluster assemblies.**

High-angle annular dark-field scanning transmission electron microscopy (HAADF-STEM) images of separately prepared Pd nanocluster deposits at increasing magnifications (Supplementary Method S6.1). From left to right, the images reveal the disordered network morphology, individual nanoclusters, heterogeneous interparticle gaps and close contacts, local neck-like connections, and crystalline lattice structures within nanoclusters. Yellow arrows highlight representative interparticle gaps and close contacts in the third image, a neck-like contact in the fourth image, and resolved lattice fringes in the fifth image. These images provide structural information on the nanocluster assemblies but do not identify the electrically active junctions in the measured PCB devices.

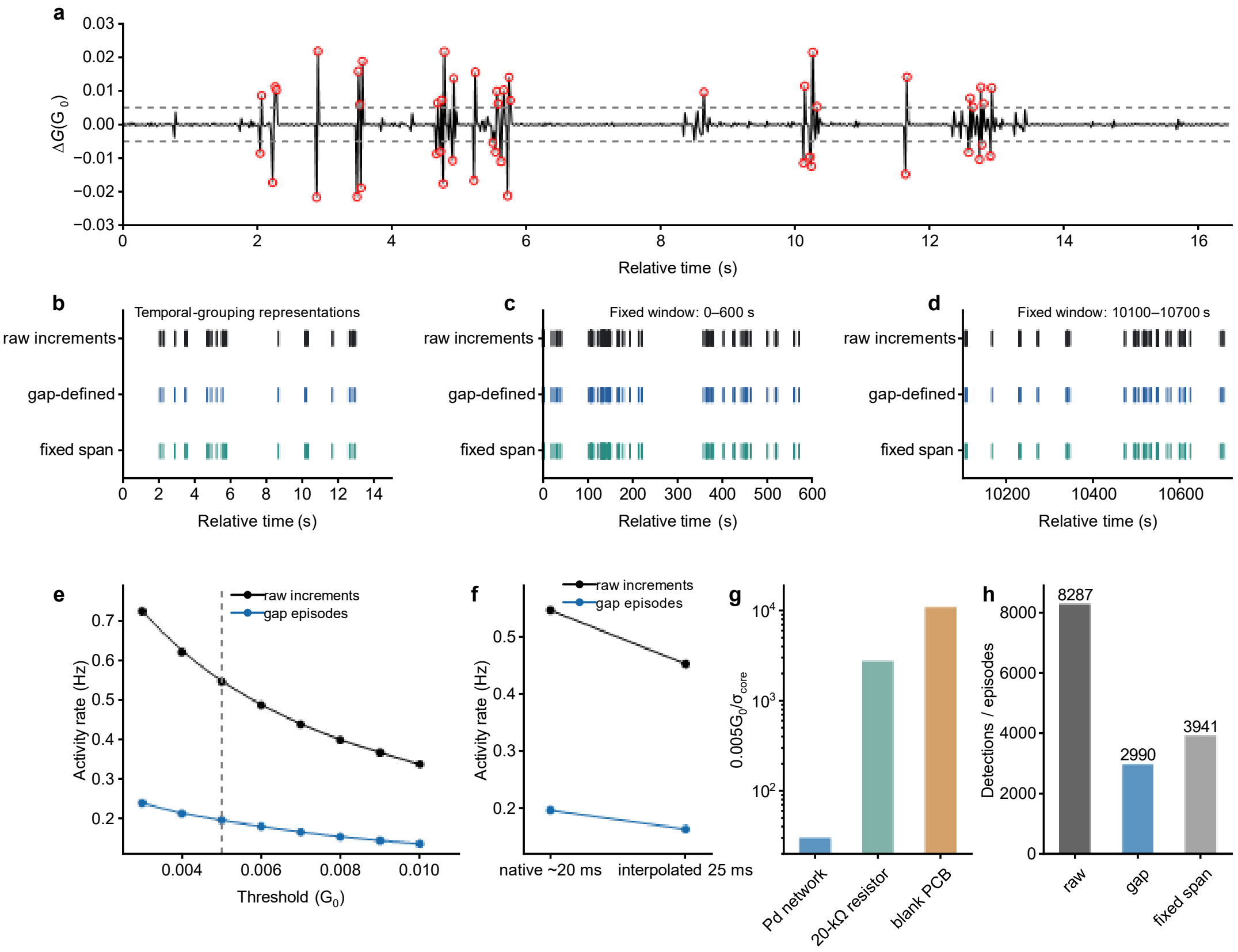

**fig. S4 | Activity representations and detection sensitivity.**

**a,** Unfiltered pointwise conductance increments from a local segment of the representative 10-V Pd nanocluster network recording. Open circles indicate $|\Delta G| > 0.005\ G_0$, and dashed lines mark the symmetric thresholds. **b,** Raw-increment, gap-defined episode and fixed-span episode rasters for the same segment. Episode timestamps correspond to the largest absolute increment within each episode. **c,d,** Corresponding activity rasters over fixed windows of 0–600 s and 10,100–10,700 s. All display windows were extracted from complete-record catalogues without regrouping at window boundaries. **e,** Raw-increment and gap-defined episode rates versus detection threshold (0.003–0.010 $G_0$). Activity remained detectable throughout this range; the dashed line indicates the operational threshold of 0.005 $G_0$. **f,** Activity rates from the native approximately 20-ms record and its resampled 25-ms representation, evaluated over the same 15,151.22-s duration. Resampling reduced the raw-increment rate from 0.547 to 0.453 Hz and the gap-defined episode rate from 0.197 to 0.164 Hz. The 25-ms representation was not an independent acquisition. **g,** Ratio of the 0.005 $G_0$ threshold to the robust within-record increment-core scale for the Pd network (30.7), 20-$k\Omega$ resistor (2,751) and blank PCB (10,960). The increment-core scale includes potential material fluctuations and is not an independently measured instrumental-noise floor. **h,** Full-record counts of raw suprathreshold increments (8,287), gap-defined episodes (2,990) and fixed-span episodes (3,941). Gap-defined episodes merge successive detections separated by no more than 75 ms, whereas each fixed-span episode begins with the first unassigned detection and includes subsequent detections within a 75-ms span. The three representations describe the same electrical recording; their counts depend on the grouping convention and do not represent independently resolved microscopic switching events. Definitions and corresponding rates are provided in Supplementary Methods S2.3–S2.4 and S2.6, and Table S1.

**Table S1 Activity representations in the representative 10-V record**

(Supplementary Methods S2.3–S2.4)

| Representation | Rule | Count<br>(10-V record) | Rate<br>(Hz) |
| --- | --- | --- | --- |
| raw suprathreshold increment | strict $\lvert\Delta G\rvert > 0.005G_0$; one mark per increment | 8,287 | 0.547 |
| gap-defined activity episode | increments separated by ≤ 75 ms merged into one episode | 2,990 | 0.197 |
| fixed-span 75 ms episode | each first unassigned increment opens a 75-ms span; later increments are included only within that span | 3,941 | 0.260 |

All counts and rates were calculated over the same 15,151.22-s recording. The three representations reflect different grouping conventions applied to the same set of suprathreshold increments

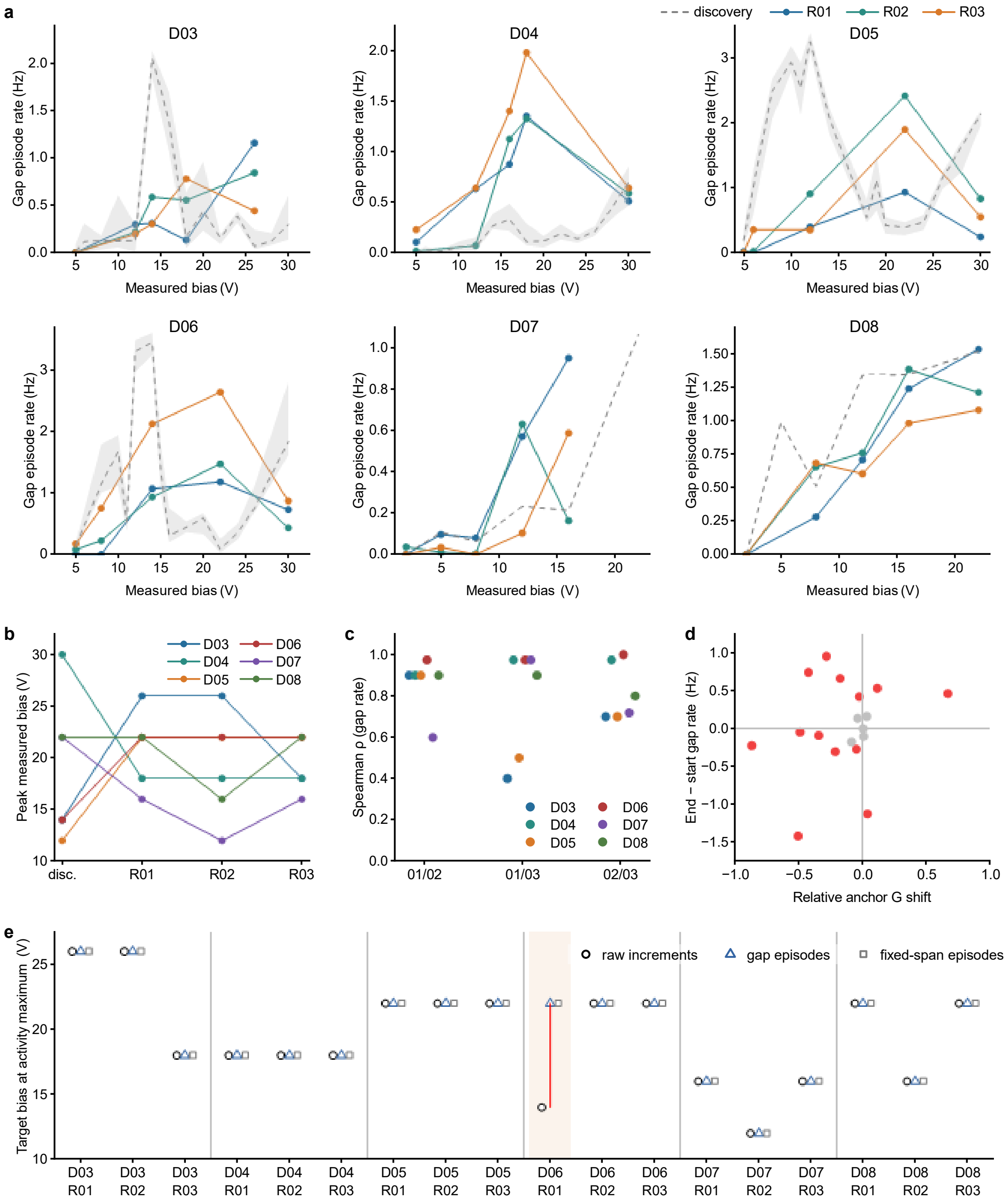

**fig. S5 | Session dependence and representation robustness of bias-dependent activity.**

**a**, Discovery gap-defined episode rates (grey) and three confirmation sessions (coloured) for D03–D08, ordered by measured bias. Discovery summaries use ten technical repeats per bias for D03–D06 and one record for D07/D08; discovery and confirmation protocols differ. Open red triangles mark near-clamp diagnostics; these records remain included. **b**, Measured bias at the largest gap-defined episode rate in discovery and sessions R01–R03. Maxima are restricted to tested settings, not critical voltages. **c**, Between-session Spearman correlations across five common target settings; each device's median pairwise correlation is at least 0.7. **d**, Start-to-end anchor changes over 300-s windows; red marks indicate the prespecified drift diagnostic. **e**, Target bias at maximum raw-increment, gap-defined and fixed-span rates in all 18 device–session profiles. All representations agree in 17 profiles; D06/R01 has competing raw-rate maxima differing by approximately 1.4%. Panel e uses target bias, whereas b uses measured bias. Six independently prepared devices each received three air-only sessions at least 12 h apart, with five randomized target biases per session. None met the prespecified fixed-state criterion. Within-session agreement between representations does not establish a reproducible activity state across sessions. Sessions and technical repeats are within-device observations, not independent devices (Methods S2.4–S2.5). Original fixed-state/dynamic-range decisions and acquisition diagnostics are provided in the Source Data.

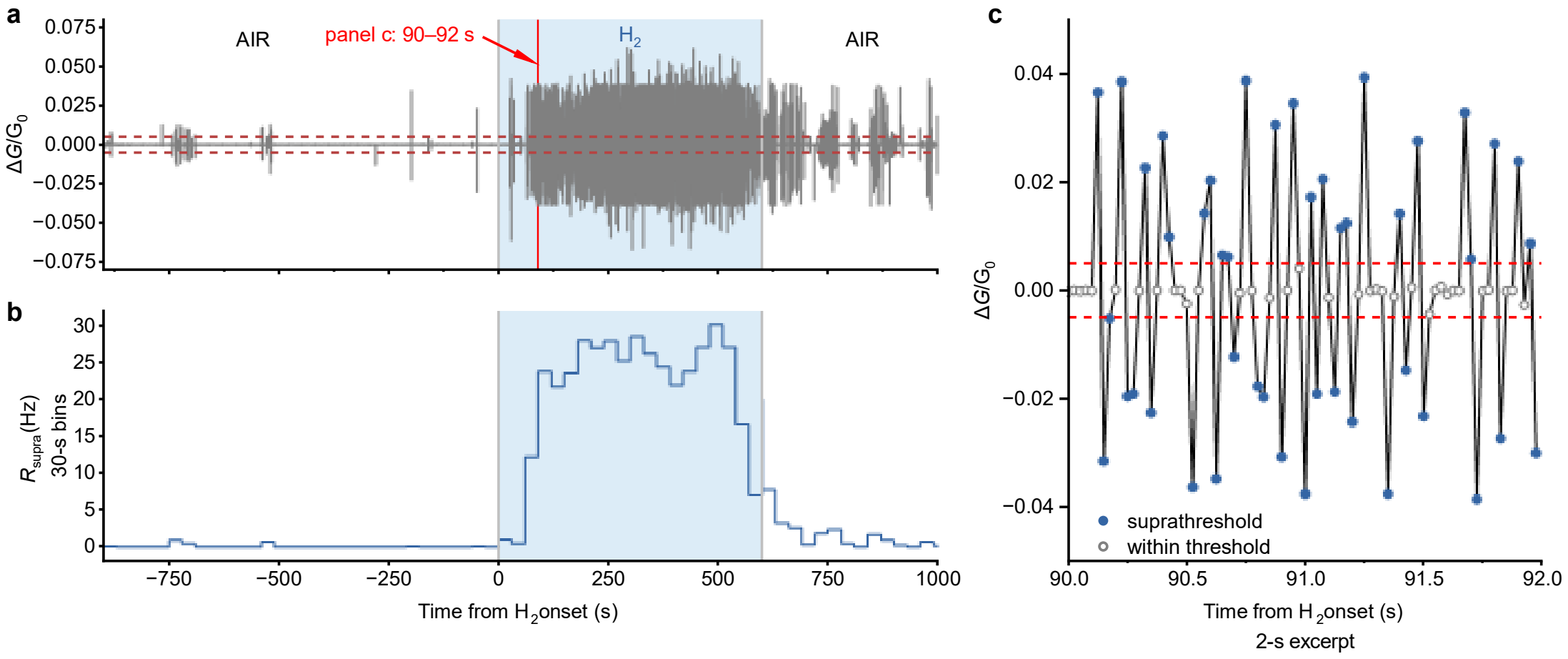

**fig. S6 | Increment detection and time-resolved activity during hydrogen exposure.**

**a,** Unsmoothed, phase-local conductance increments from the D04 recording at 14 V and 6,245 ppm $H_2$, shown over their full amplitude range. Dashed lines indicate $\pm 0.005G_0$; the orange marker locates the excerpt in **c**. **b,** Ungrouped suprathreshold-increment rates in phase-local 30-s bins, with terminal bins normalized by their actual durations (Supplementary Method S3.2). Panels **a** and **b** share a time axis spanning approximately 900 s of pre-exposure air, 600 s of $H_2$ exposure and 400 s of recovery; time zero marks the $H_2$ ON command. **c,** A 2-s excerpt at 90–92 s after the $H_2$ command showing all 80 sampled increments. Filled blue markers identify 45 suprathreshold increments (24 positive and 21 negative), whereas open grey markers identify the remaining 35 increments. The excerpt was selected post hoc to illustrate threshold decisions, without smoothing or episode grouping.

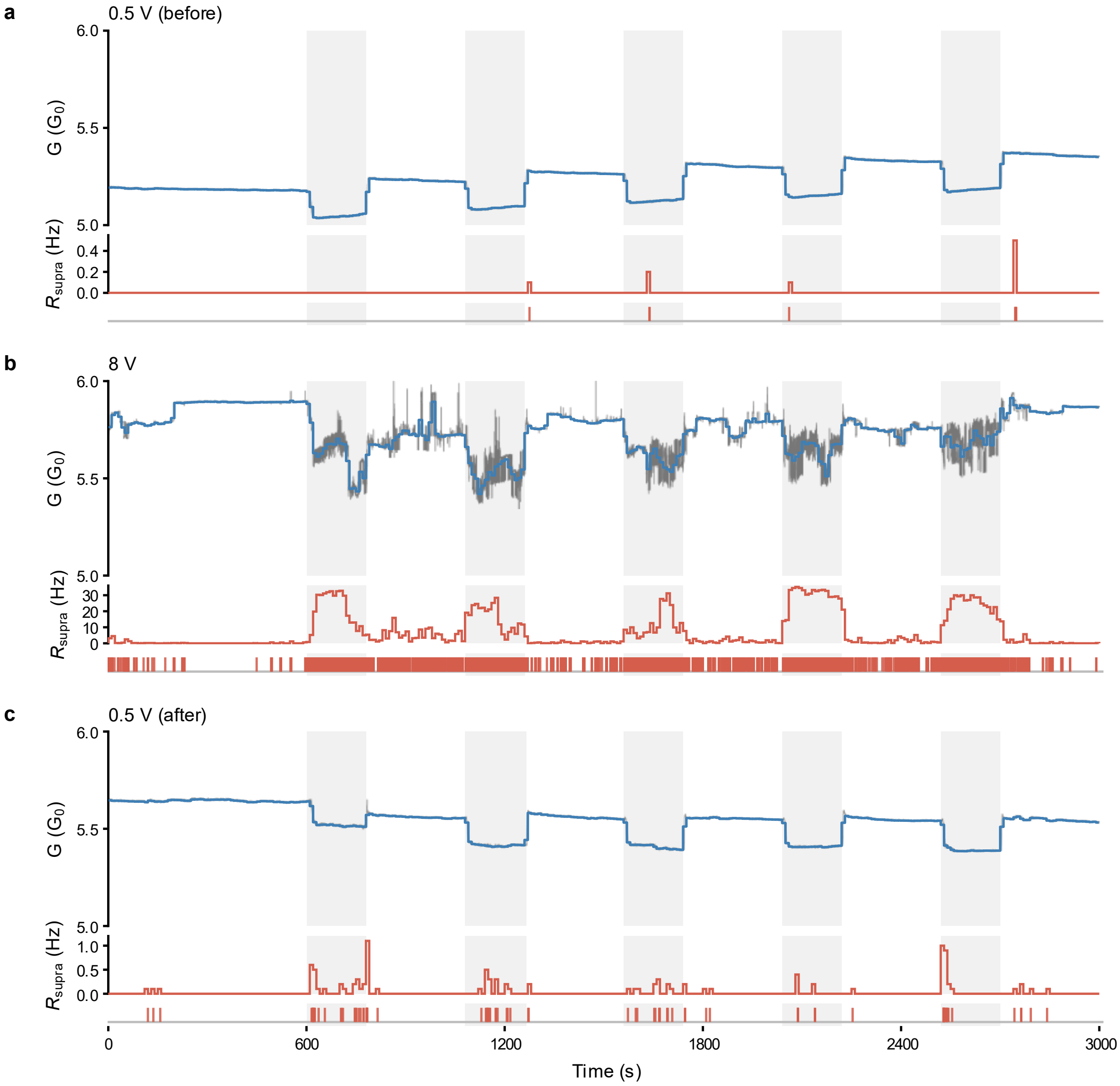

**fig. S7 | Complete conductance and spiking records under sequential-bias hydrogen exposure.**

Full electrical recordings of the same Pd nanocluster network at the initial 0.5 V (**a**), 8 V (**b**) and after returning to 0.5 V (**c**), with five exposures to 10,000 ppm $H_2$ at each stage. Grey traces show the raw conductance $G(t)$, blue curves the 10-s mean conductance and red curves the suprathreshold-increment rate in non-overlapping 10-s windows. The lower rasters display all increments satisfying $|\Delta G| > 0.005\ G_0$, detected from consecutive raw samples without smoothing or grouping. Shaded regions indicate recorded $H_2$ exposure commands (Supplementary Method S3.3). The three stages were acquired sequentially in separate recordings, each with its own time origin. Activity-rate axes have different scales.

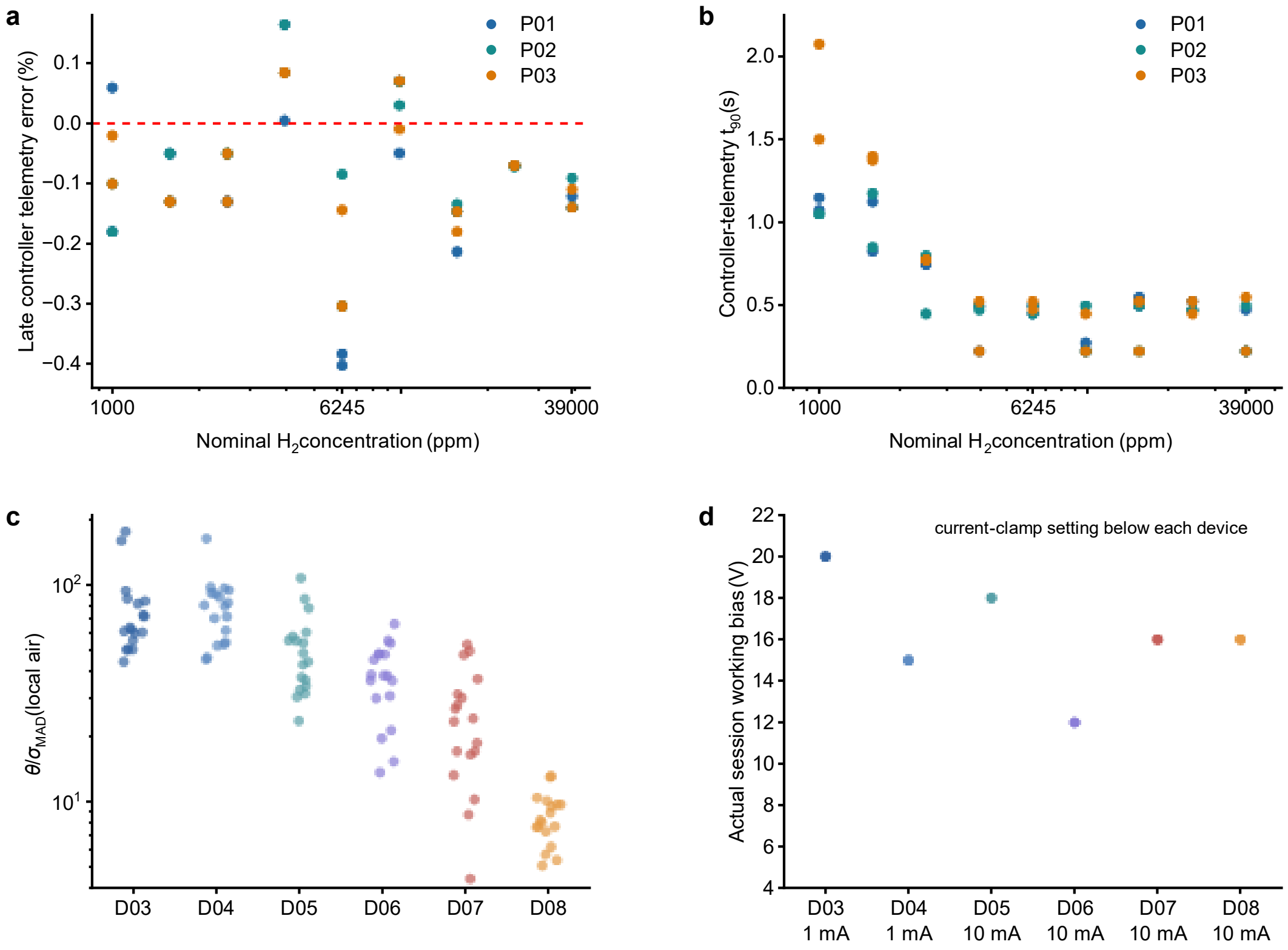

**fig. S8 | Acquisition quality and actual working points of the nine-concentration experiment.**

**a,** Relative deviation of the late-exposure $H_2$ concentration reported by the gas controller from the programmed concentration. **b,** Controller- derived $t_{90}$ after each concentration switch. The quantities in **a** and **b** describe gas-delivery control. **c,** Ratio of the detection threshold to the robust scale of local conductance increments in pre-exposure air, $\theta/\sigma_{MAD}$. This scale includes fluctuations of the network. **d,** Session working biases and current-clamp settings. Biases were 20, 15, 18, 12, 16 and 16 V for D03–D08, respectively. Colours identify device pairs in a and b and individual devices in c and d. All six runs and 12 channel records met the predefined acquisition-quality criteria (Supplementary Method S3.4). Acquisition metadata and gas-controller telemetry are provided in the Source Data.

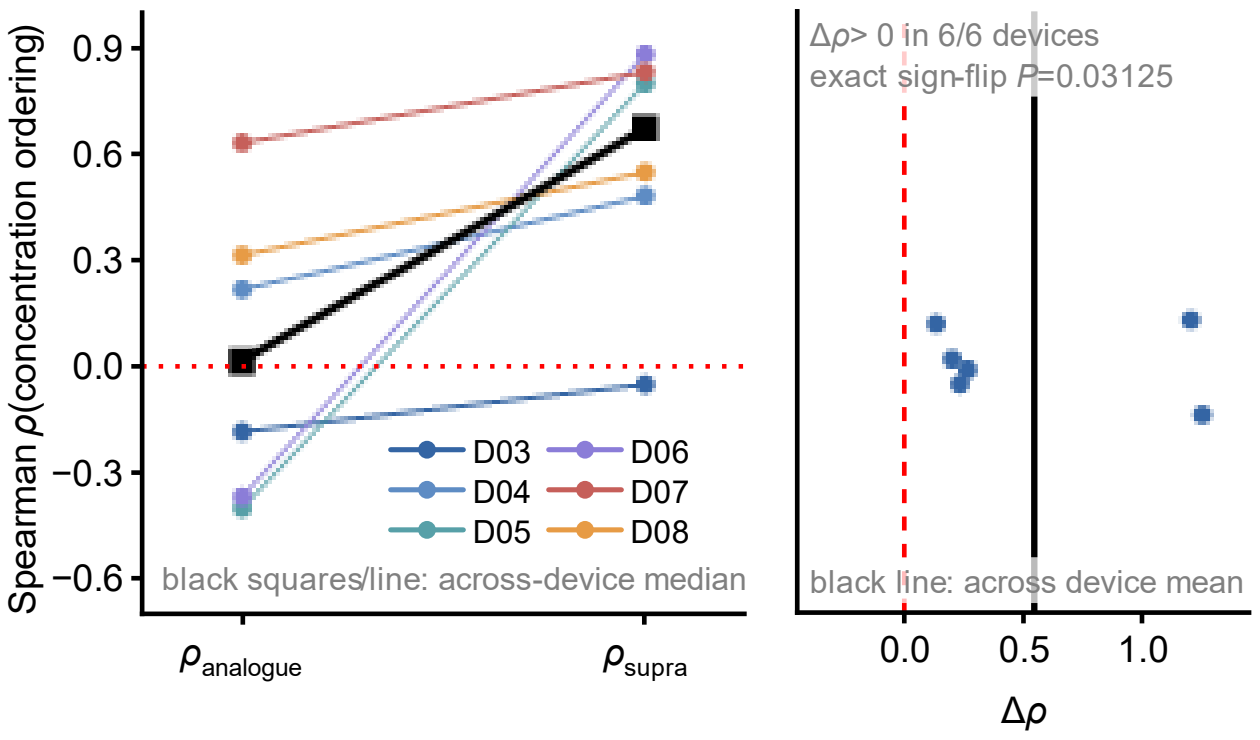

**fig. S9 | Concentration associations of analogue conductance and spiking responses.**

Left, signed Spearman correlations with $H_2$ concentration for the relative analogue conductance response and the paired change in suprathreshold-increment rate, calculated separately for each device. The analogue response was $(G_{\mathrm{ON180}} - G_{\mathrm{AIR60}})/G_{\mathrm{AIR60}}$, where $G_{\mathrm{ON180}}$ and $G_{\mathrm{AIR60}}$ are the median conductances during the full 180-s $H_2$ exposure and the final 60 s of the preceding air interval, respectively. Responses from the two blocks were combined for each device and concentration. Black squares and the connecting line indicate the across-device medians. Right, within-device differences in signed correlations, $\Delta\rho = \rho_{\mathrm{supra}} - \rho_{\mathrm{analogue}}$. All six differences were positive. The black vertical line marks the mean difference of 0.547 (device-bootstrap 95% confidence interval, 0.200–0.906; two-sided exact sign-flip test, $P = 0.03125$). In an exploratory comparison of absolute correlations, $(|\rho_{\mathrm{supra}}| - |\rho_{\mathrm{analogue}}|)$ was positive in five of six devices (two-sided exact sign-flip test, $P = 0.0625$; Supplementary Method S3.4).

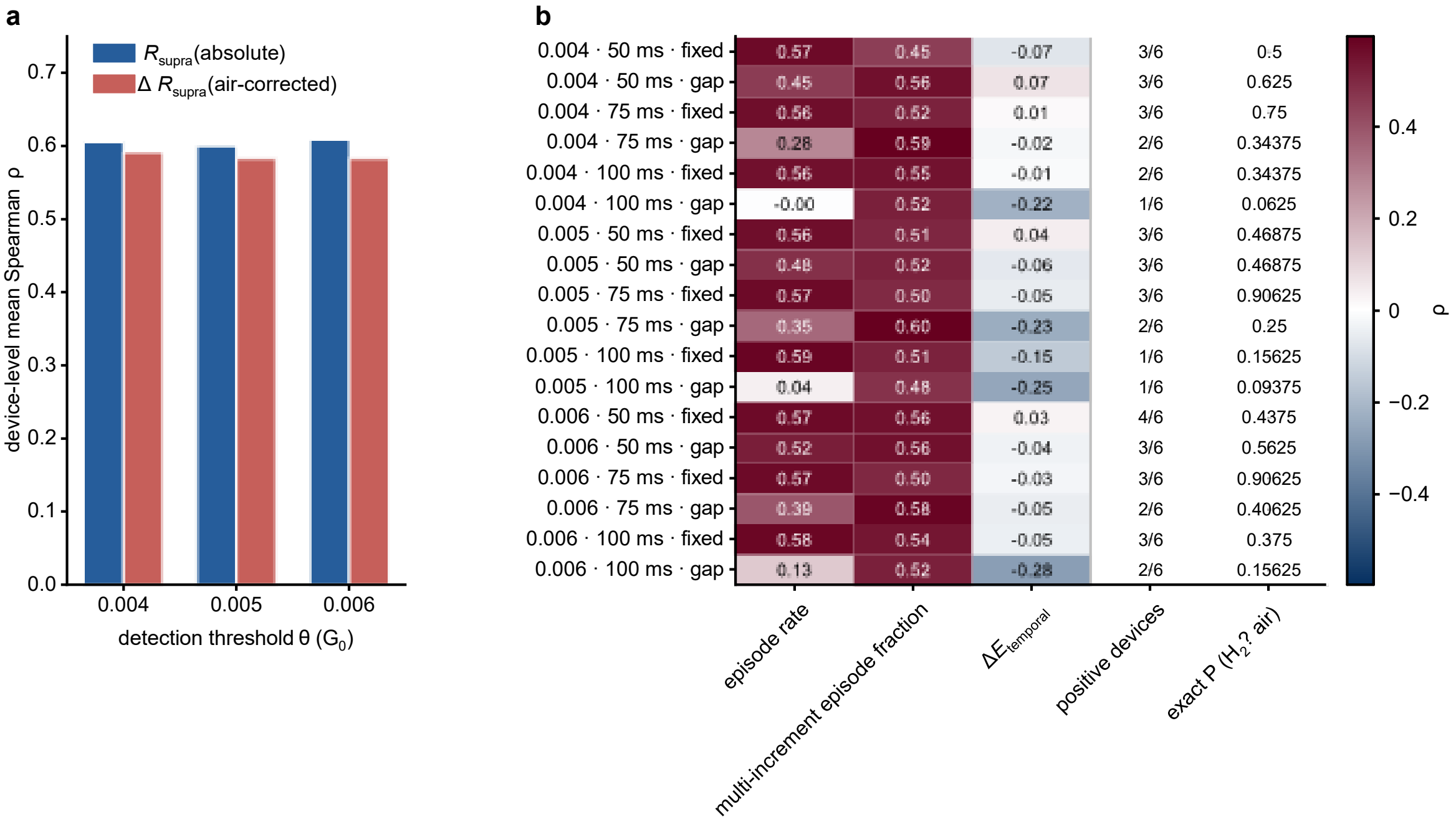

**fig. S10 | Sensitivity of activity–concentration associations to detection and grouping.**

**a**, Across-device means of Spearman correlations with $H_2$ concentration for ungrouped suprathreshold-increment rate and paired $H_2$-Air rate change at thresholds of 0.004, 0.005 and 0.006 $G_0$. **b**, Across-device mean concentration correlations for paired episode-rate change, multi-increment episode fraction during $H_2$, and paired temporal excess ($\Delta E_{\text{temporal}}$). Rows show all 18 combinations of threshold, grouping span (50, 75 or 100 ms) and rule (gap-defined or fixed-span). Temporal excess, $E_{\text{temporal}}$, is the observed fraction of episodes containing at least three suprathreshold increments minus its mean under a timing null that preserves increment counts within each 10-s bin. Its chemical contrast is $\Delta E_{\text{temporal}} = E_{\text{temporal,}}H_2 - E_{\text{temporal,Air}}$. Side labels give the number of devices with positive median paired temporal excess and its exact two-sided sign-flip $P$ value (six devices). The $H_2$-Air temporal contrast compares full 180-s $H_2$ windows with preceding 60-s Air windows; it is not duration matched. These descriptive sensitivity results do not establish an additional positive chemical timing effect (Method S3.4).

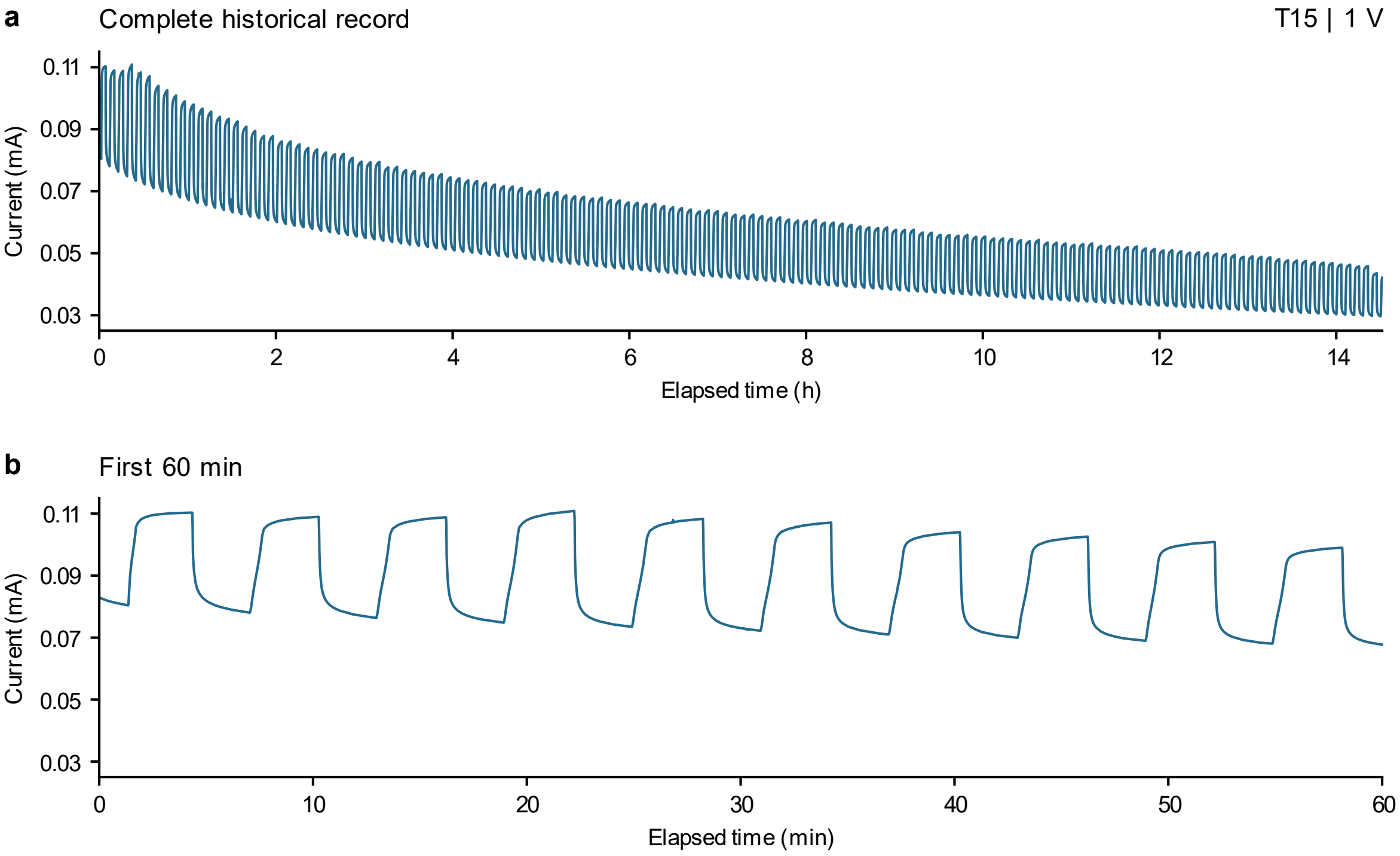

**fig. S11 | Historical analogue hydrogen response of the Pd nanocluster network T15.**

**a,** Complete current recording acquired at a constant bias of 1 V during repeated exposures to nominally 1% $H_2$, approximately six years before the 2026 measurements. The recording spans approximately 14.5 h. **b,** The first 60 min of the same record, showing repeated current increases and subsequent decreases. Both panels show the recorded current without smoothing (Supplementary Method S3.5). The historical 1-V and present 8-V measurements used different operating conditions and do not provide a controlled comparison of ageing effects.

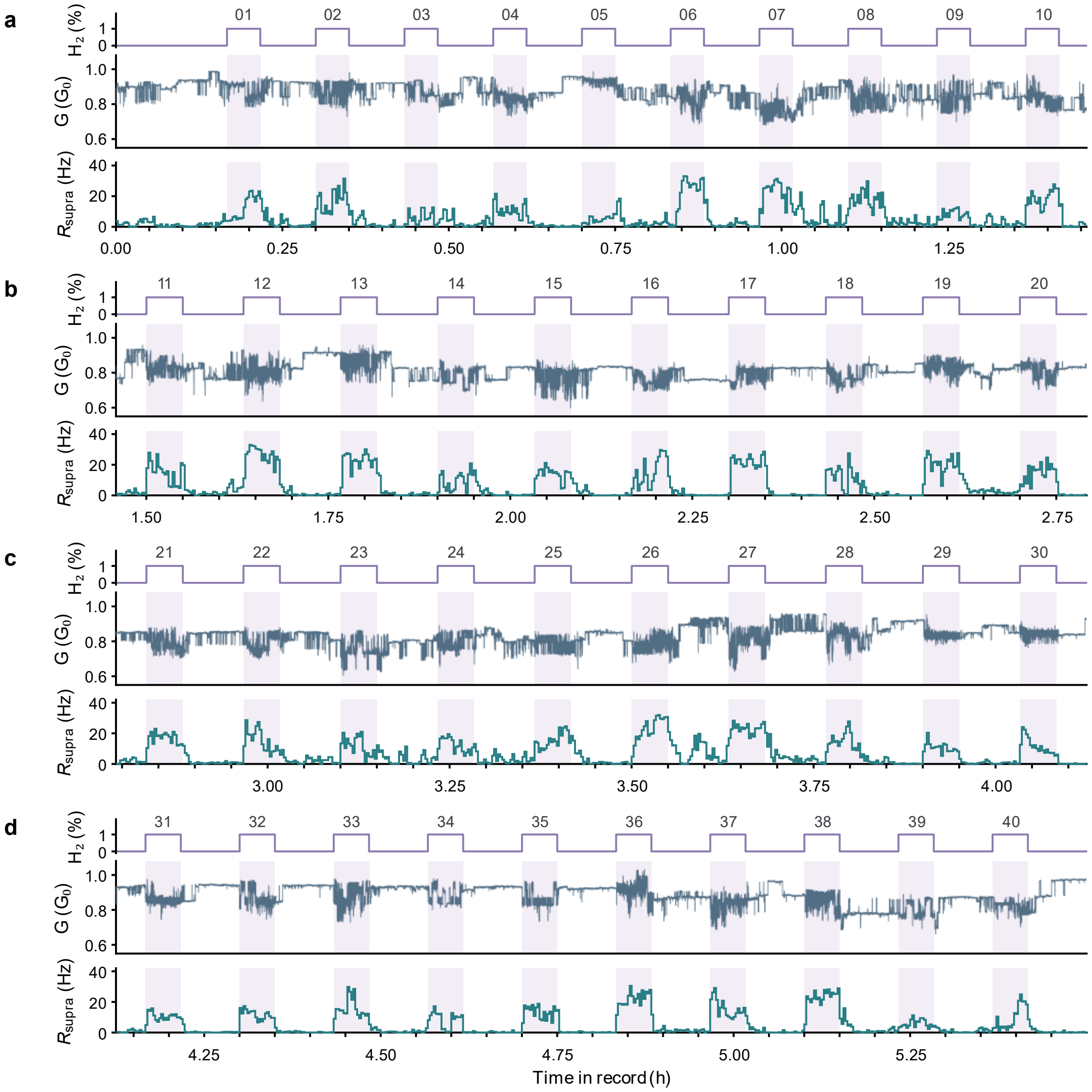

**fig. S12 | Complete T15 recording during repeated $H_2$ exposure.**

**a–d**, Successive sections of a single approximately 5.5-h recording at an 8-V bias, showing exposures 1–10, 11–20, 21–30 and 31–40, respectively. In each section, the upper trace shows the nominal $H_2$ command, the middle trace shows the unsmoothed conductance, and the lower trace shows the suprathreshold-increment rate, $R_{\text{supra}}$, in fixed 10-s bins. Exposure numbers appear above the command trace. $H_2$ was nominally 1%, and shaded intervals mark the logged $H_2$ ON periods. Command times do not establish gas arrival at the device. All 40 exposures and the intervening air records are retained, with common conductance and activity-rate scales across sections. The time axes give elapsed time from the start of the same recording; section breaks are display divisions in air intervals, not acquisition restarts. Activity rates count individual unsmoothed increments satisfying $|\Delta G_i| > 0.005G_0$, divided by the valid observation time in each bin. The 10-s grid starts at the beginning of the recording and is not reset at gas switches; a bin spanning a switch can include both phases. The last bin is clipped to the end of the recording. These display bins do not replace the full-ON versus preceding-60-s-air windows used for the paired gains in Fig. 3a (Supplementary Method S3.5). Cycles are repeated measurements of one device in one session.

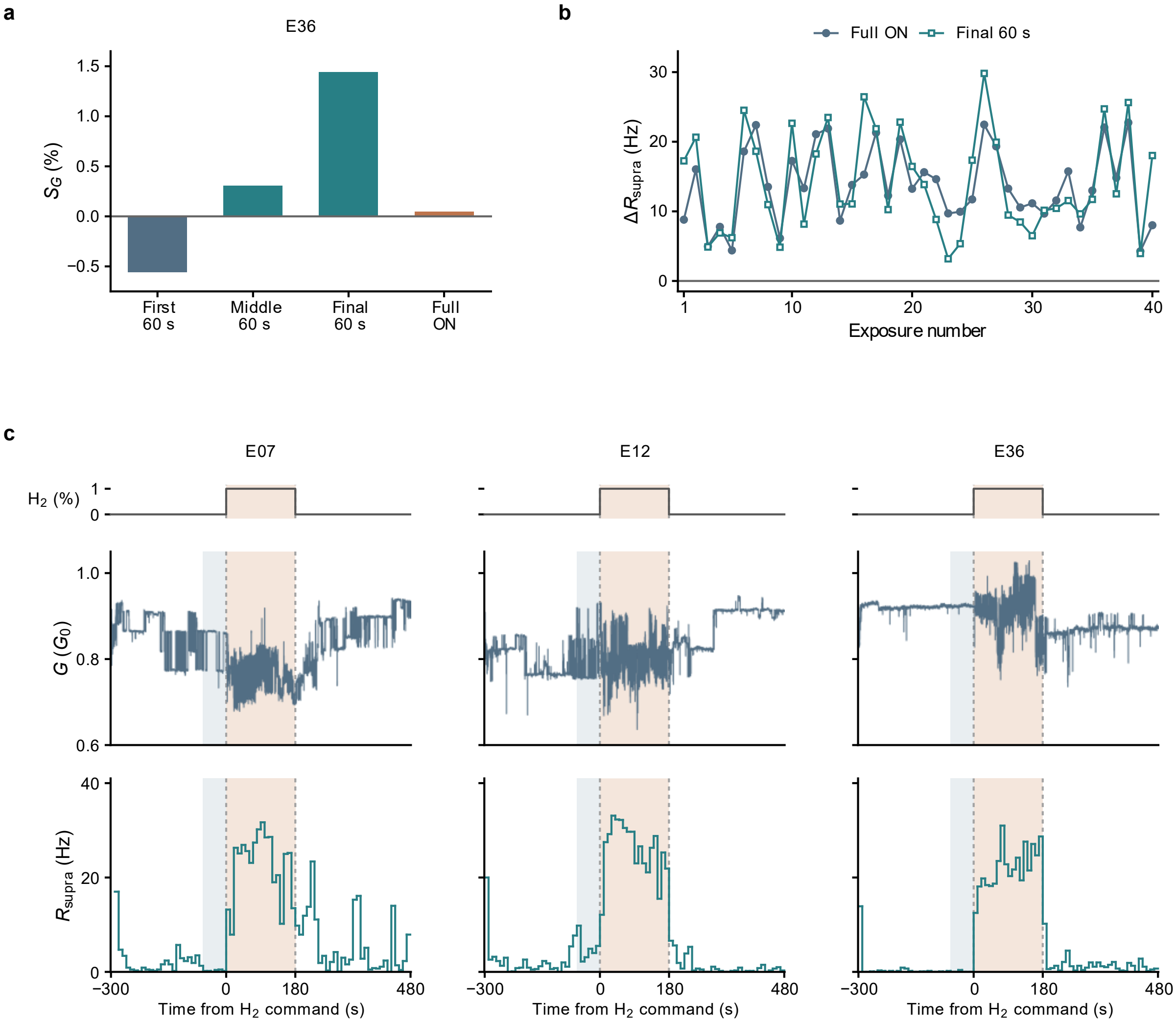

**fig. S13 | Window dependence of net conductance response and persistence of activity recruitment in T15.**

**a,** Signed net conductance responses in E36 calculated over the first 60 s, middle 60 s, final 60 s and full $H_2$ ON interval, relative to the same preceding 60-s air reference. Responses were −0.560%, +0.304%, +1.443% and +0.048%, respectively. The actual ON duration was 179.885 s, giving a 0.115-s overlap between the middle and final windows. Subwindow median responses are not additive. **b,** Paired activity gains across all 40 exposures, calculated using either the full ON interval or its final 60 s and the same preceding 60-s air reference. Both definitions yielded positive gains in every exposure. Lines connect successive measurements. **c,** Gas commands, unsmoothed conductance records and activity rates for E07, E12 and E36, shown with common axis scales. Blue-grey and pale orange shading identify the air reference and full ON interval, respectively. Activity rates use the frozen 10-s display bins and the fixed absolute-increment threshold of 0.005 $G_0$. For E07, E12 and E36, full-window net responses were −10.876%, +7.193% and +0.048%, and paired activity gains were +22.40, +21.08 and +22.05 Hz, respectively. All measurements are repeated exposures within one T15 session at 8 V and nominally 1% $H_2$. Full ON remains the primary endpoint (Supplementary Method S3.5). A near-zero full-window net contrast does not imply an absence of time-dependent conductance responses.

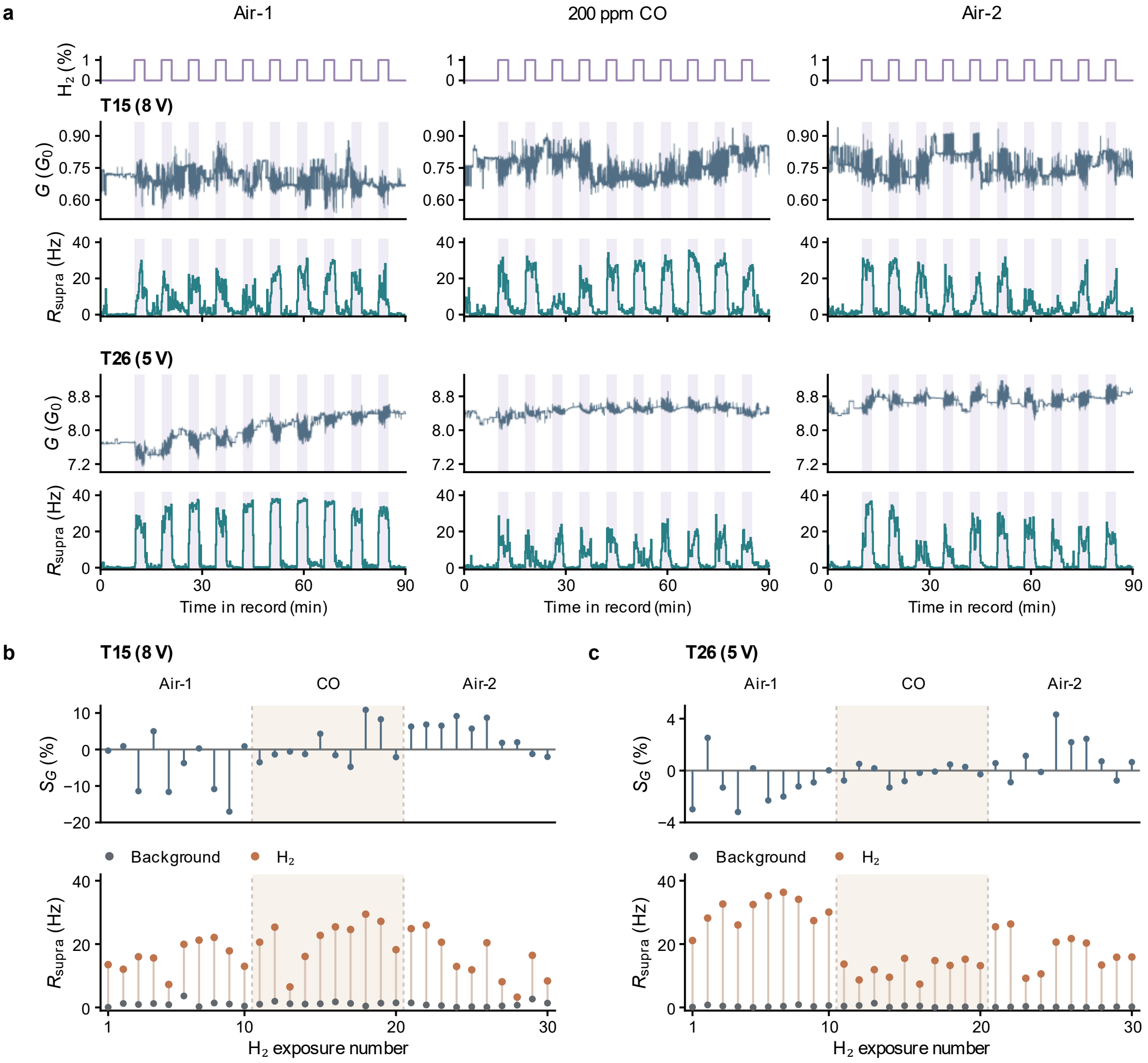

**fig. S14 | Complete carbon monoxide (CO) exposure-sequence records and paired conductance readouts.**

**a,** Gas commands, conductance and activity rates during three sequential acquisition records, Air-1, nominal 200 ppm CO and Air-2. T15 and T26 were measured simultaneously at 8 and 5 V, respectively. Each record contained ten nominal 1% $H_2$ exposures. Columns show separate acquisitions with time measured from the start of each record. Purple shading marks commanded $H_2$ ON intervals. Conductance traces retain the first, last, minimum and maximum measured samples within each 1-s display interval. Activity rates use fixed 10-s bins. The display reduction does not alter the unsmoothed increment analysis. Conductance scales are shared across stages within each device, and activity-rate scales are shared across both devices. **b,c,** All 30 exposures in T15 (**b**) and T26 (**c**). Upper plots show the signed net conductance response, $S_G$. Lower plots show paired $R_{supra}$ values in the preceding background interval (grey) and during $H_2$ exposure (orange). Each vertical segment joins the two rates for one exposure, with the signed vertical change from grey to orange equal to the paired gain, $\Delta R_{supra}$. Beige shading identifies the CO stage. Responses compare the full commanded ON interval with the preceding 60-s local background, using the fixed increment threshold of $0.005G_0$ (Supplementary Method S3.6). All 60 device-exposures were retained. Repeated exposures are nested within two devices sharing the gas programme. CO was introduced using a CO/$N_2$ premix. The carrier contribution and fixed acquisition order limit attribution of the changes to CO alone, while the different biases limit comparisons between devices.

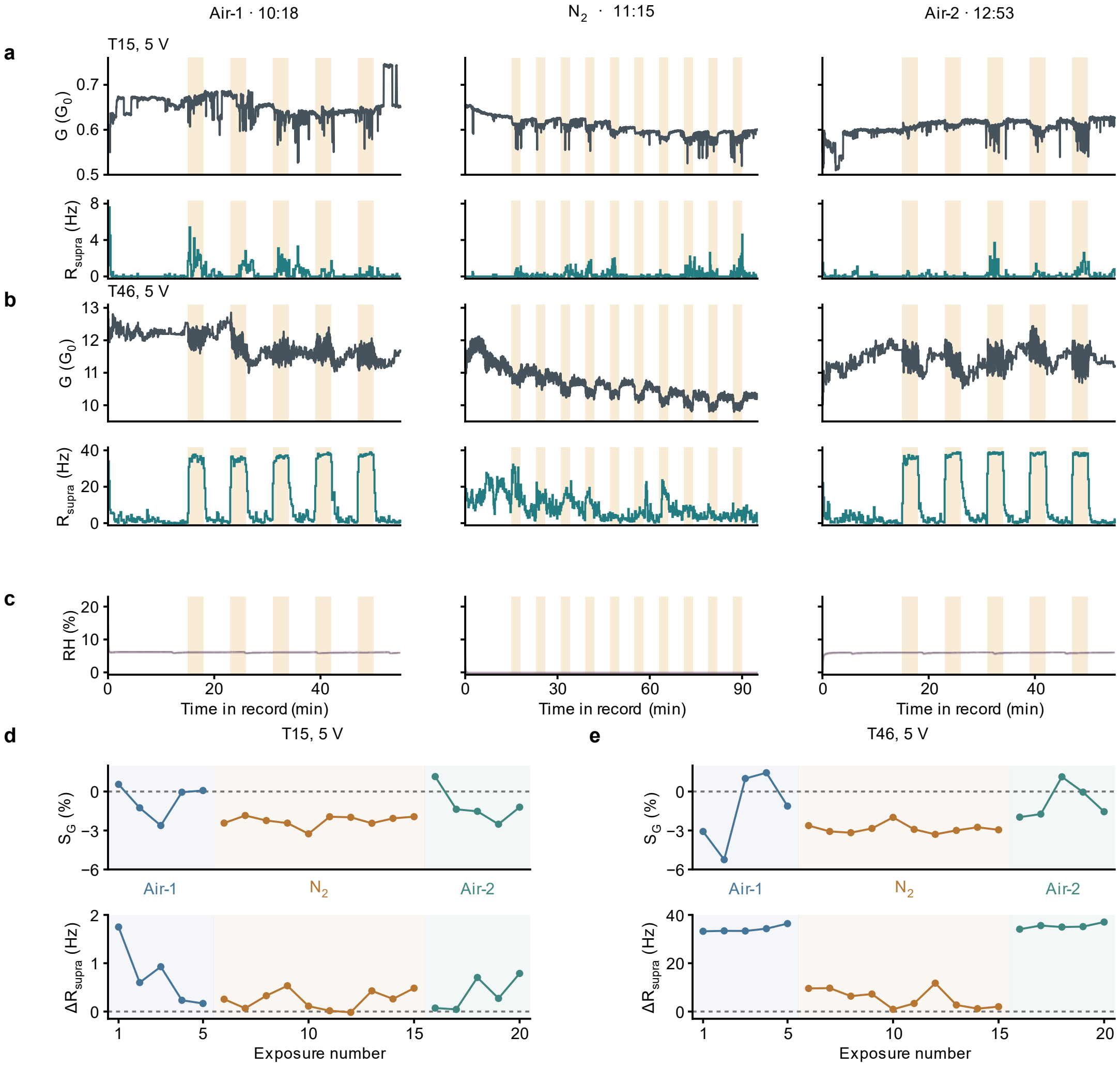

**fig. S15 | Conductance and activity responses during sequential Air–$N_2$–Air measurements.**

**a,b,** Complete conductance and activity-rate records for T15 (**a**) and T46 (**b**), both measured at a constant bias of 5 V. Columns show three separate acquisitions in Air-1, $N_2$ and Air-2, with five, ten and five $H_2$ exposures, respectively. Clock times indicate acquisition starts. Shading marks nominal 1% $H_2$ commands, with nominal 180-s ON and 300-s recovery intervals, rather than measured gas arrival. Conductance traces retain the first, last, minimum and maximum measured samples within each 5-s display bin, ordered by time, without smoothing. Activity rates count individual increments satisfying $|\Delta G_i| > 0.005G_0$ per unit valid observation time in fixed 10-s bins. Rate scales differ between devices. **c,** Logged relative humidity (RH), aligned to the electrical records by acquisition timestamps. Within each column, **a–c** share the elapsed-time axis shown in **c**. Records are not joined across acquisition gaps. **d,e,** Signed net conductance response $S_G$ and paired activity gain $\Delta R_{\text{supra}}$ for all 20 exposures in T15 (**d**) and T46 (**e**). Each full $H_2$ ON window is compared with its immediately preceding 60-s background window. $S_G$ compares conductance medians; $\Delta R_{\text{supra}}$ is the difference in activity rates (Supplementary Method S3.7). Lines connect observations only within each acquisition. Dashed lines indicate zero. The nonpositive T15 gain in $N_2$ is retained. Nominal 25-ms sampling imposes an approximately 40-Hz increment-count ceiling. Exposures are repeated measurements within two devices sharing the gas programme. Background, humidity, elapsed history and acquisition restarts covary, preventing attribution to an individual gas component.

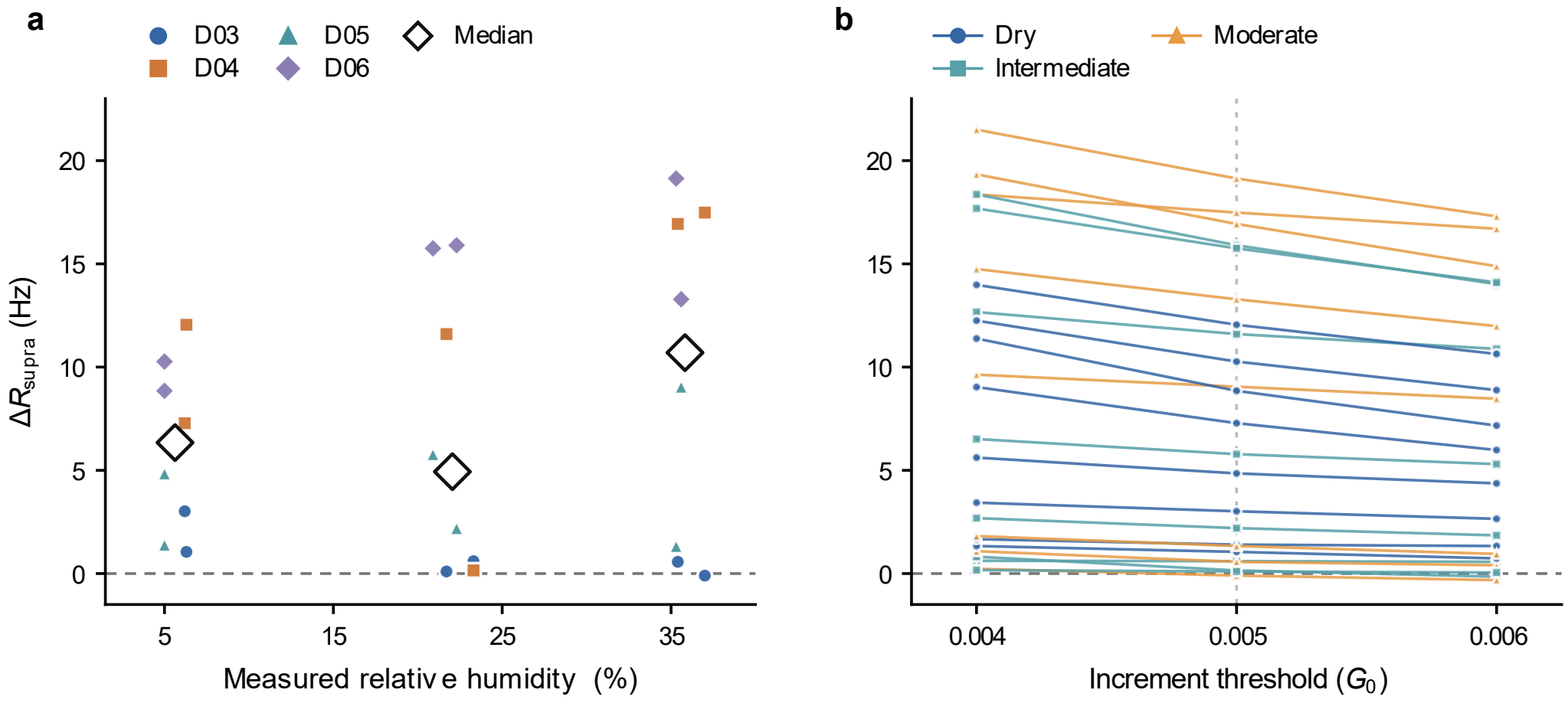

**fig. S16 | Activity recruitment across measured humidity conditions and increment thresholds.**

**a,** Paired activity gains at the fixed increment threshold of $0.005G_0$, plotted against measured relative humidity (*RH*). Each coloured point represents one $H_2$ exposure. Four Pd networks each underwent two exposures to nominally 6,245 ppm $H_2$ at each of three humidity conditions, giving 24 device-exposures. Colours and filled symbols identify devices. Open black diamonds show condition medians, obtained by taking the median of the two repeats within each device and then the median across four devices. Their *RH* coordinates use the same two-stage summary. D03 and D04 were measured at 12 V, D05 at 22 V and D06 at 8 V. The horizontal coordinate is the logged *RH* median during the final 60 s of $H_2$ exposure. These medians ranged from 5.0–6.3% (dry), 20.9–23.3% (intermediate) and 35.3–37.0% (moderate). **b,** Threshold sensitivity for the same 24 exposures. Each line connects the gains for one device-exposure at increment thresholds of 0.004, 0.005 and $0.006G_0$; colours and symbols identify humidity conditions. The vertical dotted line marks the primary threshold. In both panels, $\Delta R_{supra}$ compares the final 60 s of $H_2$ exposure with the final 60 s of its preceding air interval (Supplementary Method S3.8). Activity rates count individual unsmoothed increments whose absolute amplitude exceeds the selected threshold. Horizontal dashed lines indicate zero gain. Gains were positive in 24/24, 23/24 and 22/24 exposures at the three thresholds, respectively. All exposures are retained, including the −0.10-Hz gain at the primary threshold. Repeats are nested within four devices; simultaneously recorded device pairs shared gas delivery.

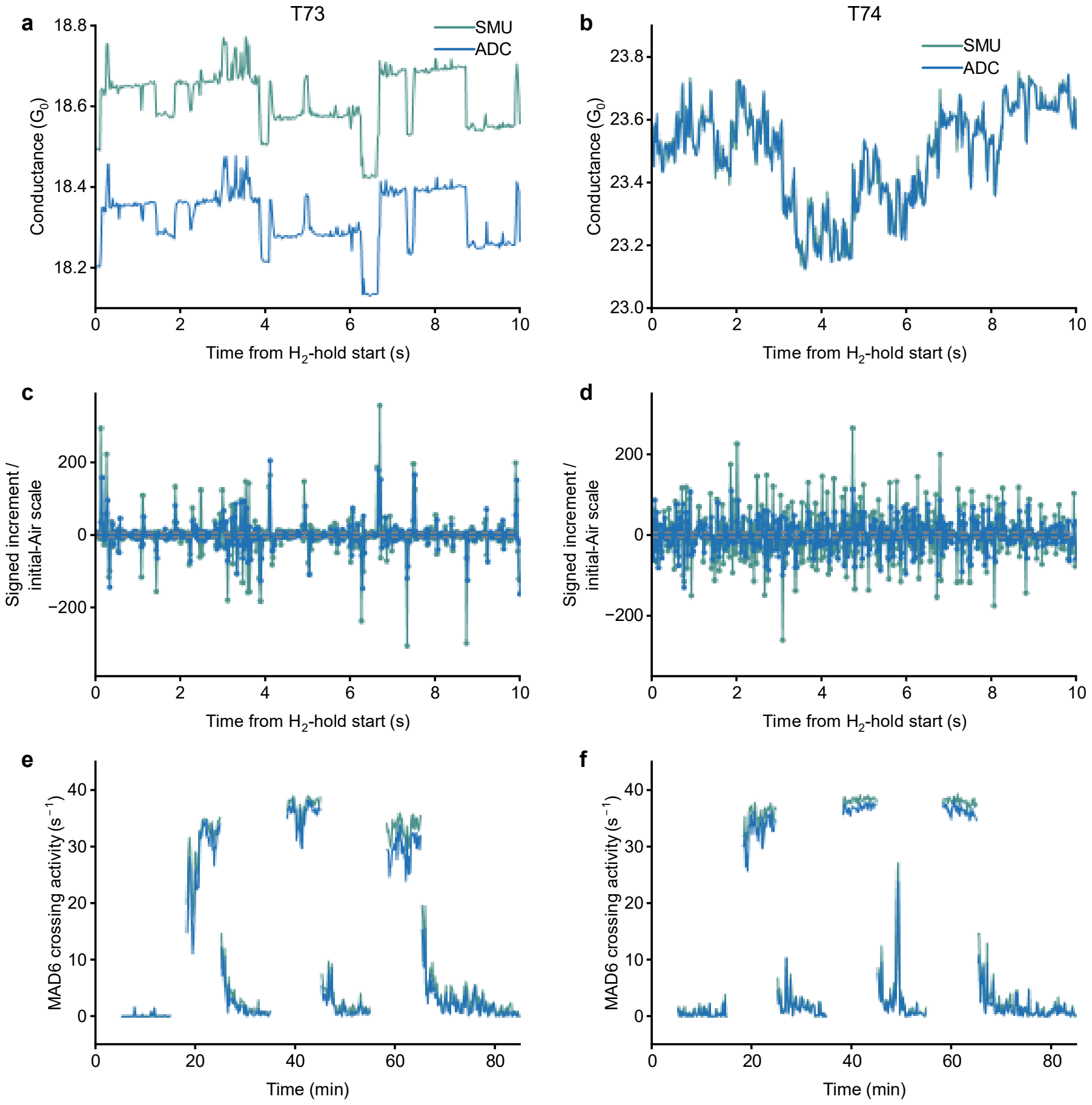

**fig. S17 | Simultaneous conductance and activity measurements by a source–measure unit and an analogue-to-digital converter.**

**a,b,** Conductance measured simultaneously by the source measure unit (SMU, grey) and analogue-to-digital converter (ADC, blue) for T73 and T74, respectively. Both columns show run R1 of one device pair measured under a shared gas programme. The excerpts cover the first 10 s of the first $H_2$-hold segment, [1,080, 1,090) s, fixed by the protocol rather than selected by waveform appearance. Conductance reconstruction retains the registered series-resistance voltage drop and each measurement chain’s current conversion (Supplementary Methods S5.1–S5.2). The measured offsets are retained without additional calibration or vertical alignment. **c,d,** Signed adjacent-bin conductance increments from the same excerpts, centred on the initial-air increment median and normalized by each chain’s own initial-air scaled median absolute deviation (MAD). Dashed lines indicate ±6; dots mark increments with absolute normalized values greater than 6. **e,f,** MAD6 crossing rates in eligible, non-overlapping 10-s windows throughout R1, plotted at window ends (Supplementary Methods S5.3–S5.5). Missing and excluded transition windows remain gaps. All displayed samples and eligible windows are retained without smoothing or interpolation. These sampled increments and aggregate rates do not establish one-to-one identification of microscopic switching events. The two networks are devices from one shared-program pair in one fabrication batch; windows are repeated observations within those devices.

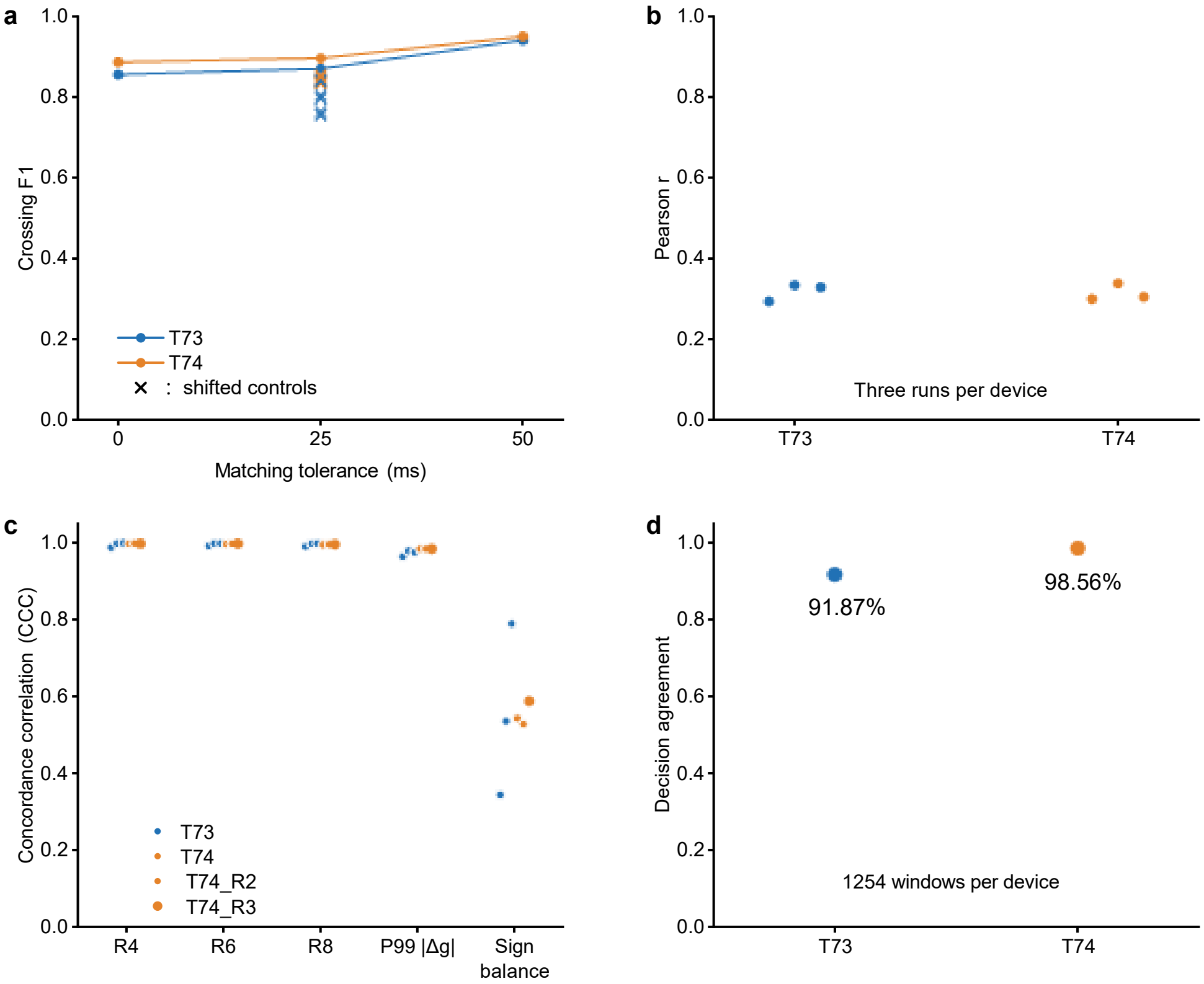

**fig. S18 | Agreement between measurement chains at the increment, feature and decision levels.**

Simultaneous source-measure unit (SMU) and analogue-to-digital converter (ADC) recordings from T73 and T74, with three runs per device. **a,** F1 scores for matching suprathreshold increments at $k = 6$, using time tolerances of 0, 25 and 50 ms. Matching was chronological, one-to-one and based on timing alone (Supplementary Method S5.2). Solid lines pool counts across runs within each device. Crosses at 25 ms show controls obtained by circularly shifting one increment sequence by 1, 2 or 5 s within each run. These controls are descriptive and do not provide a chance-corrected F1 score. **b,** Pearson correlations between simultaneous signed conductance increments. Each point represents one device–run record; horizontal offsets separate technical repeats. **c,** Concordance correlation coefficients for features calculated in 10-s windows, including crossing rates ($R_4$), ($R_6$) and ($R_8$), the 99th percentile of absolute increments and signed-count balance. **d,** Agreement between binary decisions obtained by supplying each chain’s features to the same frozen multithreshold decoder at a decision threshold of 0.5. Each device contributes 1,254 eligible windows pooled across the three runs. SMU-derived features were substituted into the ADC-trained decoder without refitting (Supplementary Methods S5.4 and S5.7). The comparison assesses increment-, feature- and decision-level agreement using three repeated recordings of each of two devices from the same fabrication batch. Feature- and decision-level agreement does not establish one-to-one correspondence between microscopic switching events or complete measurement-chain interchangeability.

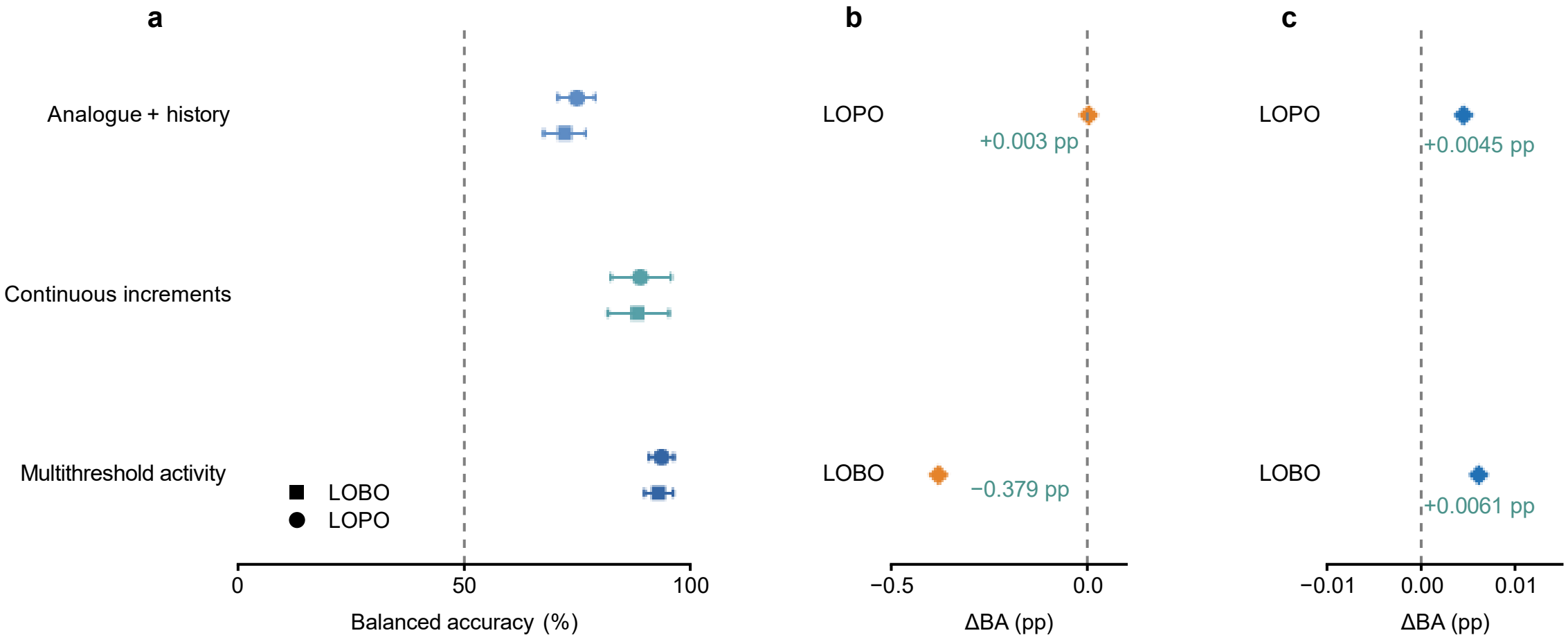

**fig. S19 | Grouped development validation and sensitivity to the feature representation.**

**a,** Balanced accuracy of decoders using analogue conductance with history, continuous increments or multithreshold activity under leave-one-pair-out (LOPO; circles) and leave-one-batch-out (LOBO; squares) validation. The development dataset contains 24 devices in 12 pairs from three fabrication batches. Device pairs were kept together during model selection, and all displayed endpoints use a decision threshold of 0.5 (Supplementary Methods S5.6–S5.7). Error bars show 95% whole-pair bootstrap intervals calculated from the saved out-of-fold predictions without refitting, using 2,000 resamples within the observed batches. These intervals are conditional on the observed batches and fitted predictions. **b,** Change in balanced accuracy after adding increment-magnitude summaries to the seven-input multithreshold representation. The summaries describe sampled suprathreshold increments rather than individually resolved physical-spike heights. **c,** Change in balanced accuracy after removing the duplicate ($k = 6$) total-rate input, expressed as the six-unique-input result minus the seven-input result. This exploratory analysis was conducted after the Final blind-test evaluation using development data only and the same grouped nested-validation procedure (Supplementary Method S5.4). Panels **b** and **c** show descriptive paired differences in percentage points, without additional inferential intervals; their horizontal scales differ. No Stage or Final records were used for these sensitivity fits, and none of the frozen primary decoders was replaced.

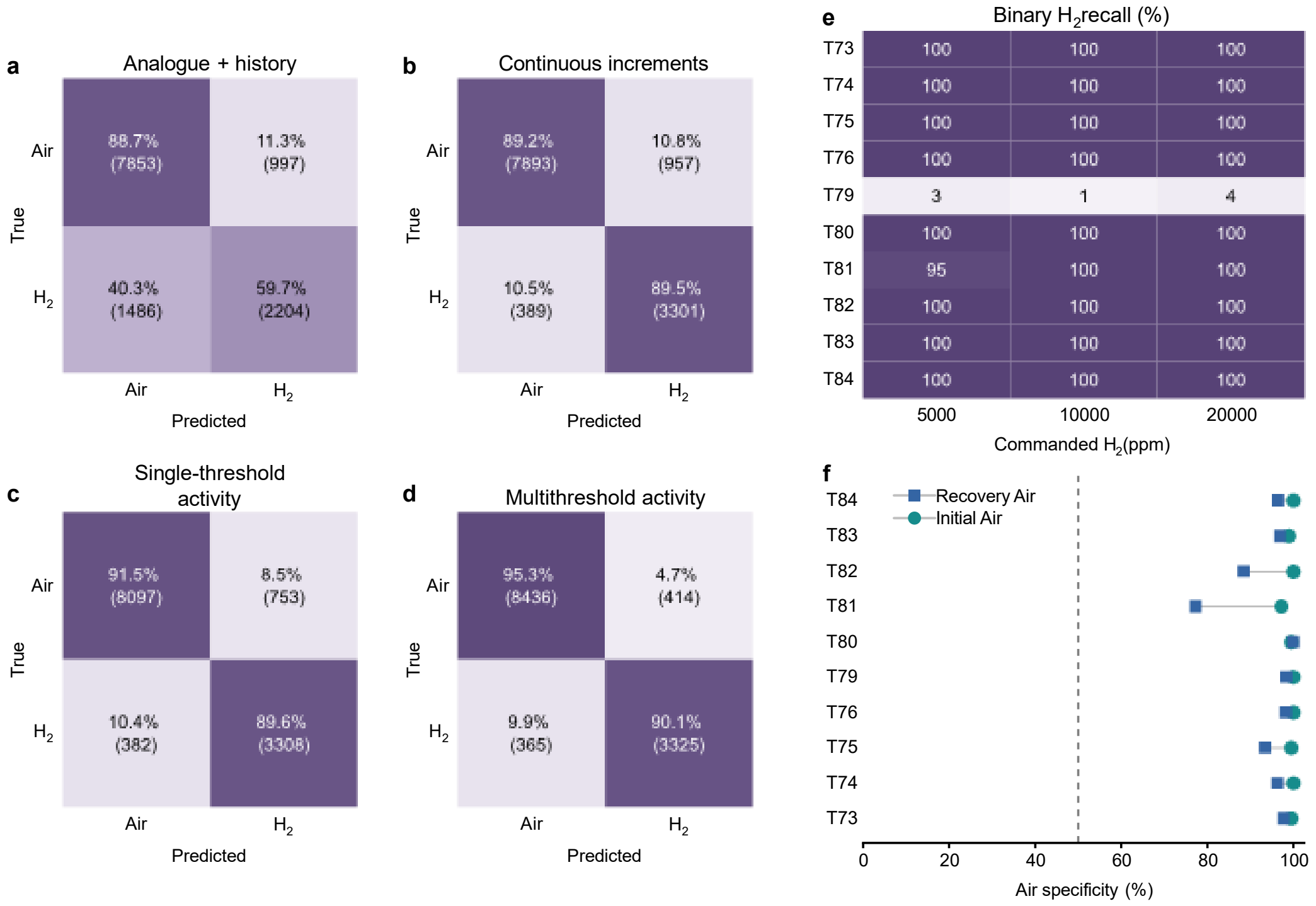

**fig. S20 | Classification errors in the Stage validation set.**

**a–d,** Confusion matrices for decoders using analogue conductance with history (**a**), continuous increments (**b**), single-threshold activity (**c**) and multithreshold activity (**d**). All four decoders were evaluated on the same 12,540 eligible windows from ten devices in five pairs from fabrication batch B2026_07, comprising 8,850 Air and 3,690 $H_2$ windows. Rows indicate commanded classes and columns indicate predictions. Colours show percentages within each true class on a common 0–100% scale, and annotations give percentages and raw counts. The decision threshold was fixed at 0.5. **e,** $H_2$ recall of the multithreshold decoder for each device and commanded concentration, pooled across three runs. Each device contributes 123 $H_2$ windows per concentration. These are concentration-stratified recalls of a binary Air/$H_2$ decoder, rather than concentration estimates. **f,** Initial-air and recovery-air specificity of the multithreshold decoder. Circles and squares denote initial air and recovery air, respectively; lines connect the two measures for each device. Air denotes a zero-$H_2$ command and does not imply complete chamber clearance or device recovery. All ten devices are retained. The fifth pair, T83/T84, was a prelisted reserve measured during the same Stage campaign. Its inclusion and the history of interim result inspection are documented in Supplementary Method S5.7 and Table S4. Repeated windows and runs are nested within devices.

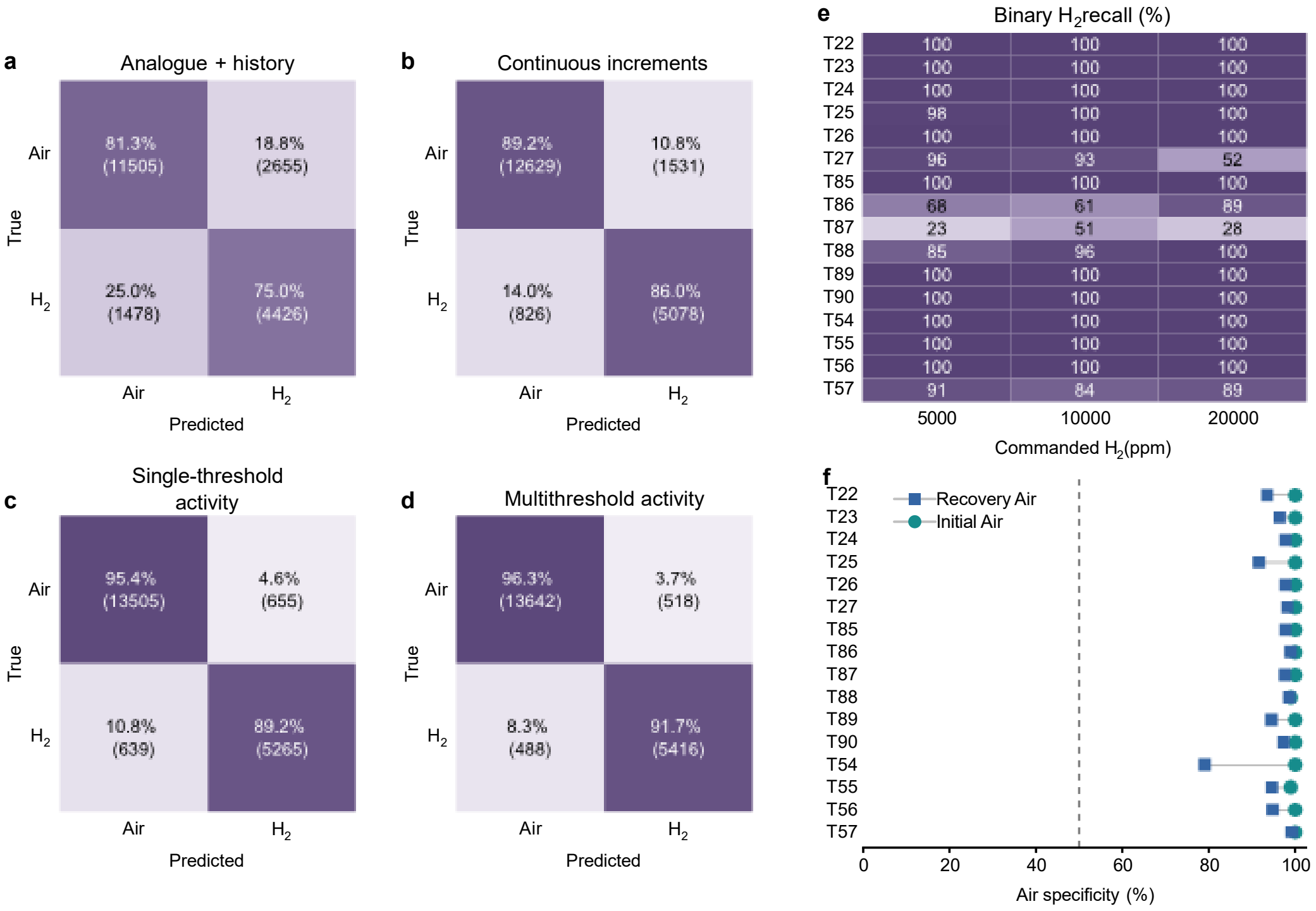

**fig. S21 | Classification errors in the independent final blind test.**

**a–d,** Confusion matrices for the frozen decoders using analogue conductance with history (**a**), continuous increments (**b**), single-threshold activity (**c**) and multithreshold activity (**d**). All four decoders were evaluated on the same 20,064 eligible windows from 16 devices in eight pairs from three fabrication batches held out from development. The dataset contains 14,160 Air and 5,904 $H_2$ windows. Rows indicate commanded classes and columns indicate predictions. Colours show percentages within each true class on a common 0–100% scale, and annotations give percentages and raw counts. Preprocessing, model coefficients and the decision threshold of 0.5 remained frozen (Supplementary Methods S5.5 and S5.7). **e,** $H_2$ recall of the multithreshold decoder for each device and commanded concentration, using 123 $H_2$ windows per device and concentration pooled across three runs. These values describe binary exposure recognition and do not measure concentration-classification accuracy. **f,** Initial-air and recovery-air specificity of the multithreshold decoder. Circles and squares denote initial air and recovery air, respectively; lines connect phase-specific measures within each device. Air denotes a zero-$H_2$ command rather than verified chamber clearance or device recovery. All 16 devices are retained. Final blind-test results were not used for refitting or threshold adjustment. Repeated windows and runs are nested within devices.

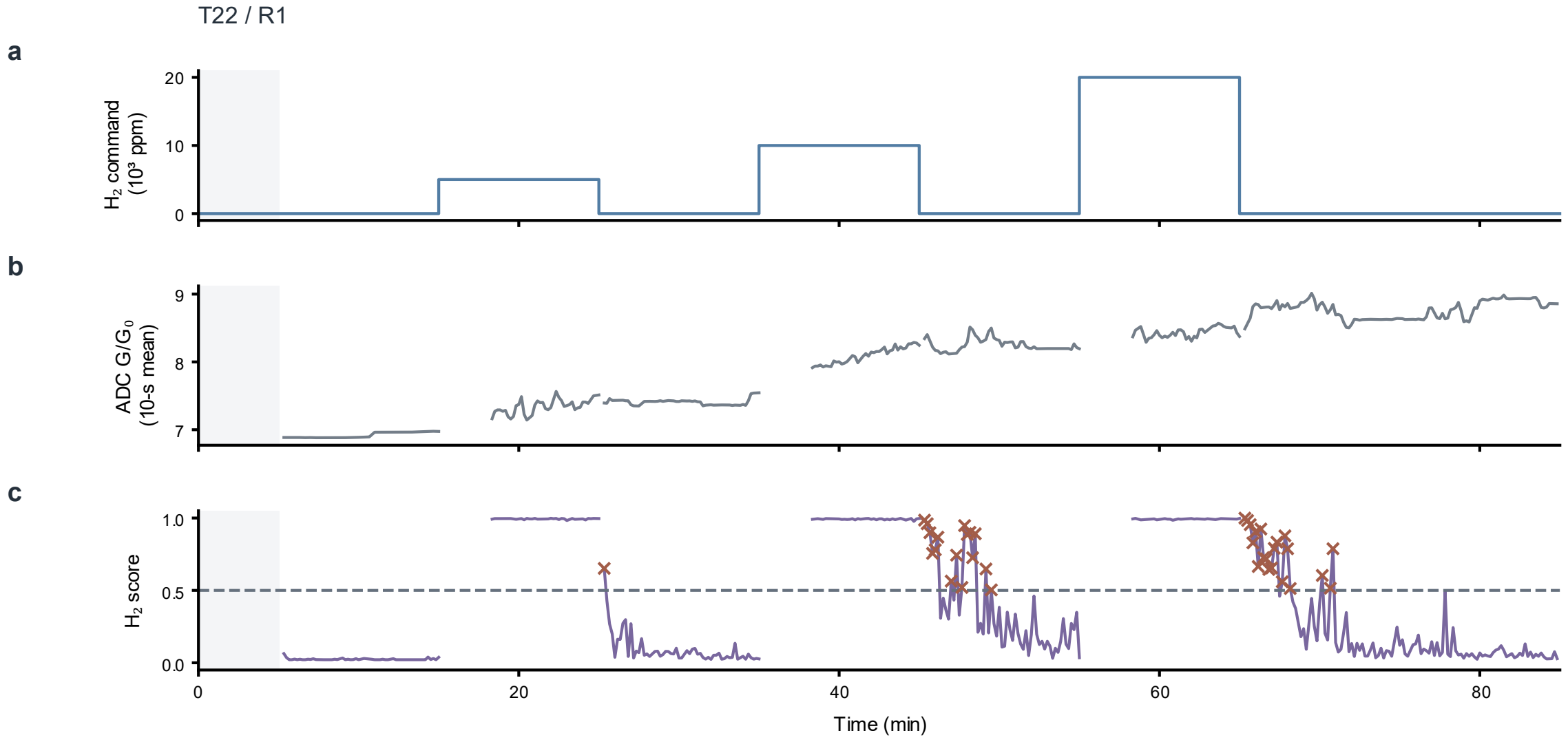

**fig. S22 | Example of frozen Air/$H_2$ classification over time.**

**a–c,** Commanded $H_2$ concentration (**a**), 10-s mean conductance acquired by the analogue-to-digital converter (**b**), and the frozen logistic-regression $H_2$ score (**c**) for T22/R1. Outputs are plotted at causal 10-s window ends with a 10-s stride (Supplementary Methods S5.5 and S5.7). The dashed line marks the 0.5 classification threshold. Crosses identify all 37 errors among eligible windows, each a prediction of $H_2$ during recovery air. Grey shading indicates the initial-air reference. Gaps denote transition or ineligible intervals and are not interpolated. This example belongs to the original classification study developed on 24 devices. It is separate from the retrospective alarm models developed on 18 devices and updated every second (fig. S24). Times are referenced to the gas programme and do not measure intrinsic sensor response time.

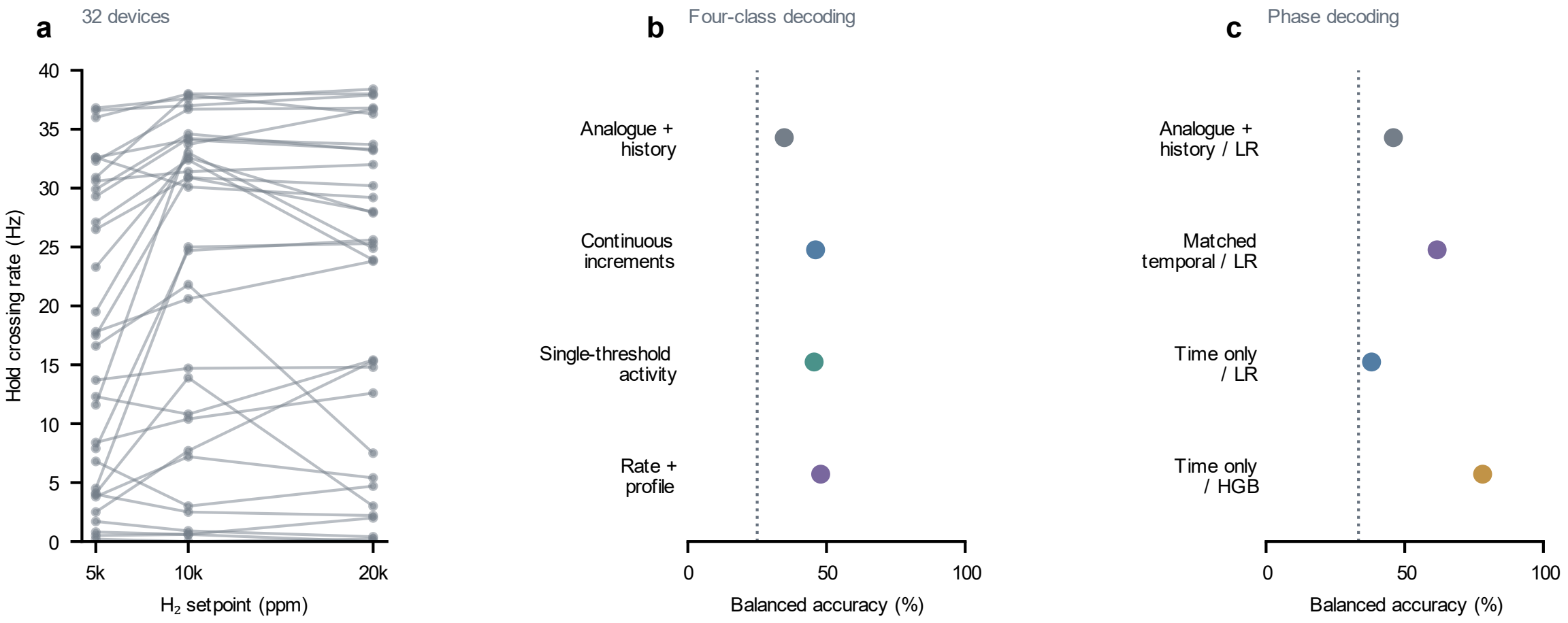

**fig. S23 | Limits of historical concentration and protocol-phase decoding.**

**a,** Crossing-rate trajectories for all 32 devices in the historical development diagnostic. Each line connects one device’s median exposure-hold rate across runs R1–R3 at each commanded $H_2$ concentration. Sixteen devices had a lower rate at 20,000 ppm than at 10,000 ppm. All devices are retained, and the decrease does not establish physical saturation. **b,** Batch-equally weighted balanced accuracy of historical four-class concentration decoders evaluated by leave-one-batch-out validation. All four representations use logistic regression. **c,** Leave-one-batch-out decoding of three nonbaseline protocol phases in a separate historical cohort of 16 devices. The analogue-and-history and matched temporal representations use logistic regression, whereas the time-only controls use logistic regression or histogram-based gradient boosting. Dashed lines mark chance levels of 25% (b) and 33.3% (c). LR, logistic regression. HGB, histogram-based gradient boosting. The cohorts and classification targets in b and c differ from those of the current frozen Air/$H_2$ decoder (Supplementary Method S5.7). Time-only performance shows that the phase labels contain schedule information. It does not establish software leakage or recognition of an intrinsic physical state by the current decoder.

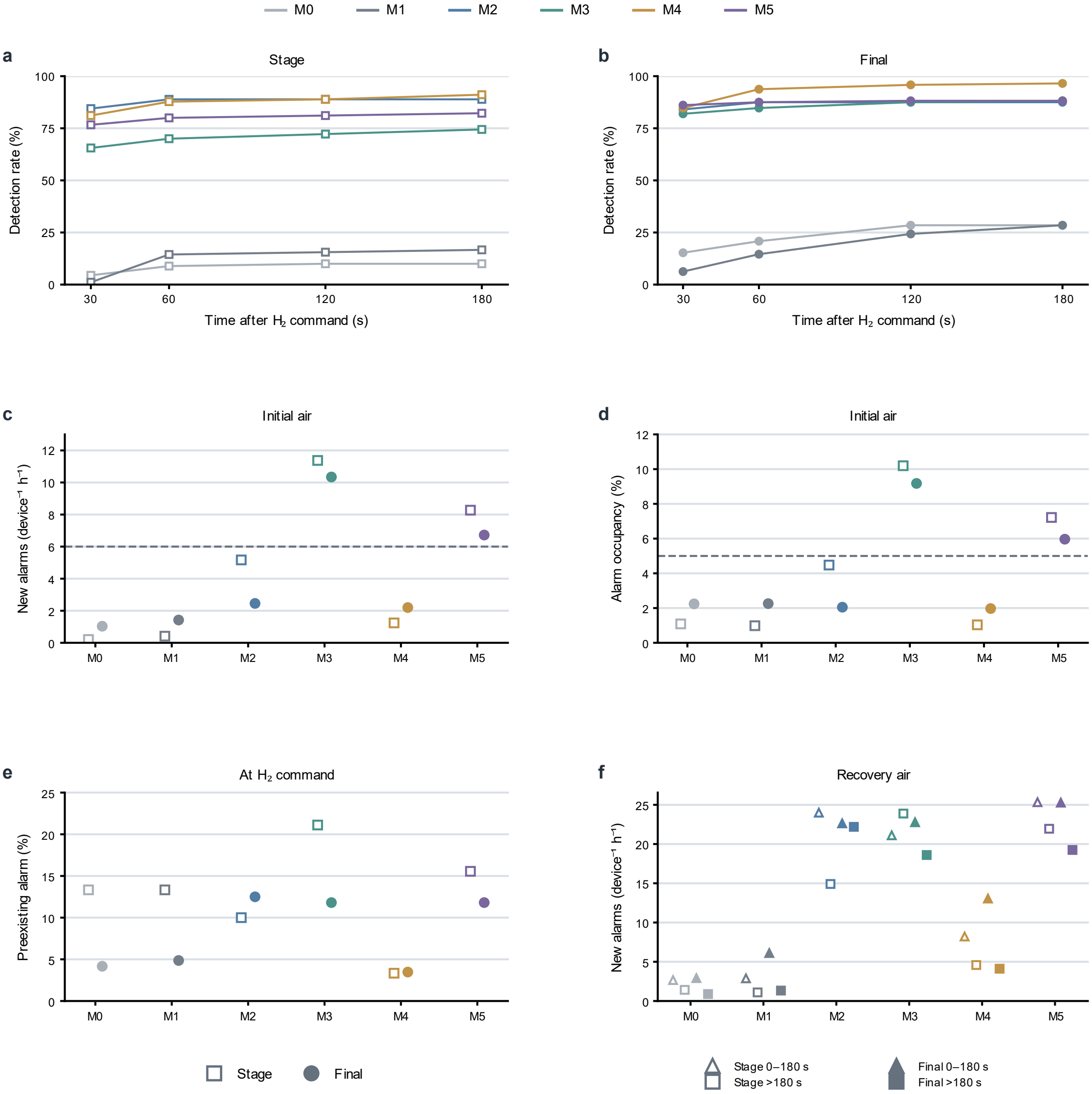

**fig. S24 | Complete retrospective early-detection evaluation.**

**a,b,** Proportions of device-exposures with a new detection within 30, 60, 120 and 180 s of the $H_2$ command in Stage (five pairs, ten devices, 90 device-exposures) and Final (eight pairs, 16 devices, 144 device-exposures). Lines connect the four evaluated deadlines as visual guides. Colours identify six fixed models. M0 uses basic analogue conductance, M1 low-frequency conductance, M2 continuous increment statistics, M3 single-threshold activity, M4 conductance combined with single-threshold activity, and M5 multithreshold activity (Supplementary Method S5.9). **c,d,** Initial-air new-alarm rate and alarm occupancy. Dashed lines mark the prespecified cohort-level limits of six new alarms per device-hour and 5% time in alarm. **e,** Proportion of exposures with an alarm already active immediately before the $H_2$ command. All exposures, including those with pre-existing alarms or no new detection, remain in the denominators of a and b. Pre-existing alarms do not count as new detections. Open squares and filled circles denote Stage and Final in **c–e**. Horizontal offsets separate overlapping symbols. **f,** Recovery-air new-alarm rates during the first 180 s after the $H_2$ OFF command (triangles) and the later interval (squares). Open and filled symbols denote Stage and Final, respectively.

Recovery air denotes a zero-$H_2$ command and does not establish complete gas clearance or device reset. Initial-air limits are not applied to recovery (Supplementary Method S5.11). Models and model-specific operating points were fixed using development records from 18 devices in nine pairs at a 5-V source setting. All models used causal 10-s windows updated every second and a shared confirmation, hold and release rule (Supplementary Method S5.10). Inference was performed offline. These retrospective evaluations are distinct from the original classification blind test. Repeated exposures are nested within devices and are not independent device replicates.

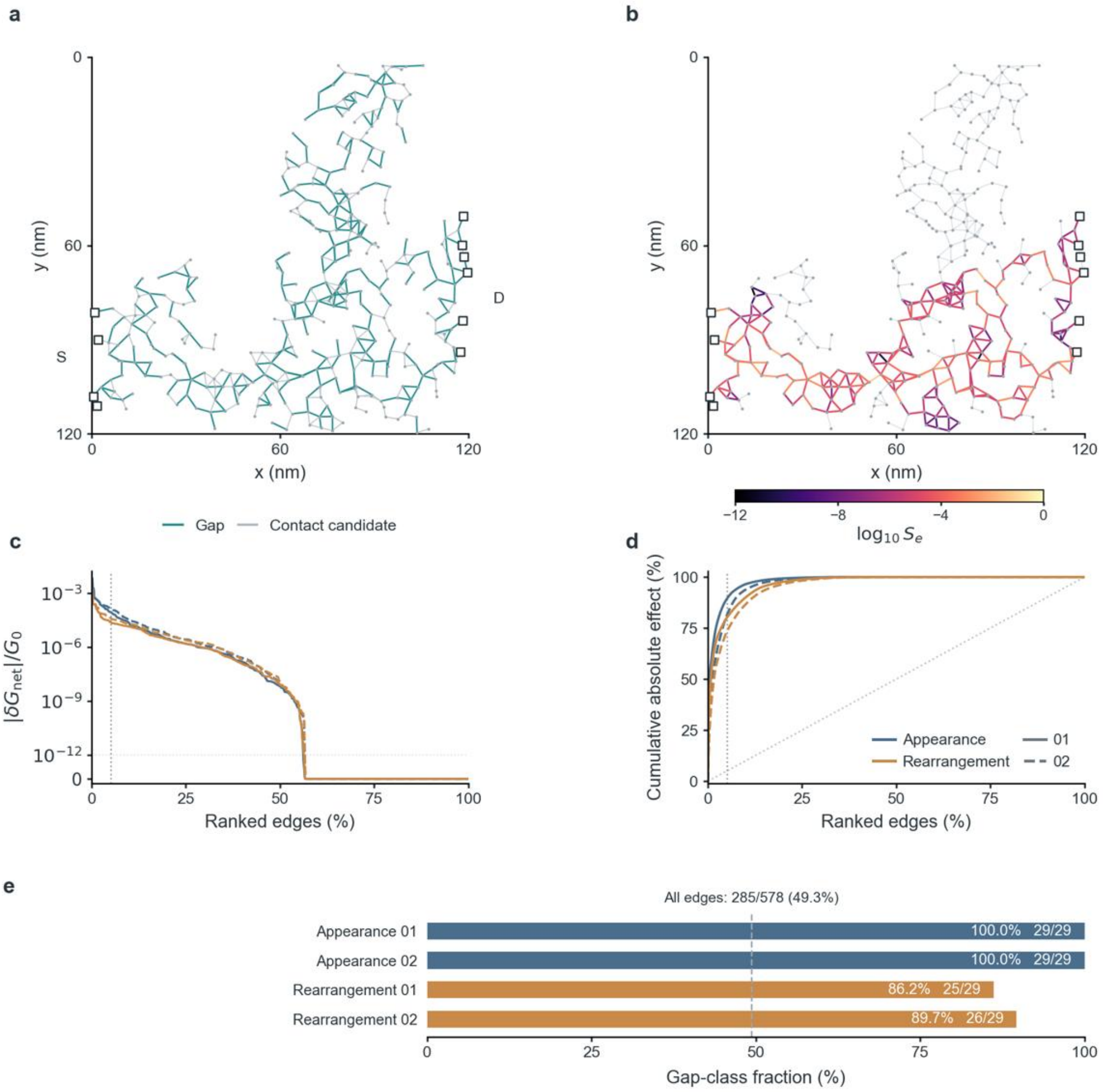

**fig. S25 | Static network geometry and single-edge transport effects.**

**a,** Projected topology from the 120 × 120 nm TEM region used for Fig. 5b, comprising 376 nodes and 578 candidate edges (285 gap-class and 293 contact-candidate edges under the frozen model rules) (Supplementary Method S6.4). Node sizes are schematic. Open squares mark four virtual source nodes (*S*) and six drain nodes (D). **b,** Differential sensitivity in realization 01. Realizations 01 and 02 share the same network topology but differ in their disorder assignments. Edge colour shows $\log_{10} S_e$, where $S_e = \frac{\partial G_{\text{net}}}{\partial g_e} = (\frac{\Delta V_e}{V})^2$ at fixed terminal bias $V$. Pale grey denotes 251 edges with $S_e \leq 10^{-12}$. c, Absolute terminal-conductance changes after finite single-edge channel-appearance or contact-rearrangement perturbations, independently ranked in each case. Colours identify perturbation type; solid/dashed lines identify realizations 01/02. The vertical scale is logarithmic above $10^{-12}$ $G_0$ and linear below it, retaining all 578 effects, including zeros. **d,** Cumulative effects normalized by the sum of all 578 absolute single-edge effects in each case. The diagonal marks equal contributions. Vertical dotted lines in **c** and **d** mark the top 29 edges (5.02%), accounting for 73.2–89.3% of the respective sums (Supplementary Method S6.5). These sums combine separate perturbations, not simultaneous changes or fractions of total network conductance. e, Gap-class fractions by edge count among the independently ranked top 29 are 29/29, 29/29, 25/29 and 26/29; the dashed reference is the all-edge count fraction, 285/578 (49.3%), not an effect-weighted share. In a and b, display y runs from 0 at the top to 120 nm at the bottom, matching main Fig. 5b(i); source coordinates are unchanged. This local network is separate from the in situ TEM field in Fig. 5a. The realizations are model settings, not independent devices. The calculation does not identify junctions responsible for individual measured conductance increments.

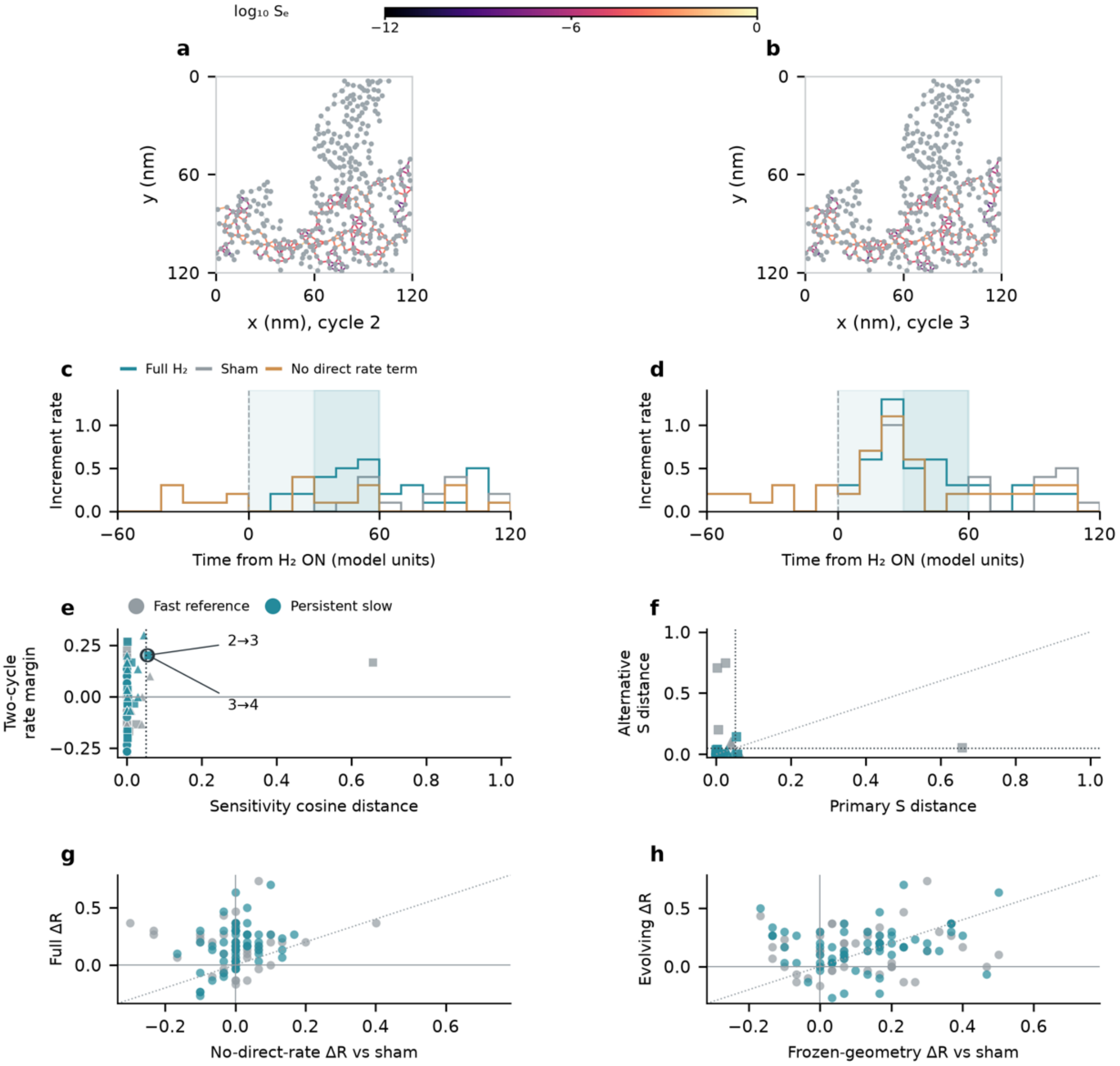

**fig. S26 | Electrical reweighting and chemical activity across evolving model states.**

**a,b,** Differential sensitivities at model time 105 in cycles 2 and 3, with one common fast-state vector and cycle-specific slow geometries. Colours share a scale. These are states of one local TEM topology, not separate imaged devices. **c,d,** Ten-unit activity-rate traces for full $H_2$, same-state sham and $H_2$ without direct rate modulation. The preceding-Air segment is common. Shading marks commanded ON (0–60 after onset); darker shading marks stable ON (30.05–60). Counts for full/sham/no-direct are 15/5/5 and 14/8/8; preceding-Air counts are four and six. Counterfactual forks are not sequential stages. **e,** All 96 adjacent evolving pairs: 48 fast-reference and 48 persistent-slow. The ordinate is the minimum of the four ON-minus-Air/ON-minus-sham margins across each pair. The vertical line marks the primary sensitivity-cosine-distance gate of 0.05. Colour denotes structural profile; circles, squares and triangles denote neck, nonmandatory-gap and bottleneck conditions. Positive, zero and negative outcomes are retained. The labelled 2→3 and 3→4 pairs are the only two persistent-slow pairs meeting the primary gate (0.0529 and 0.0561) while retaining activity in both cycles. They belong to one trajectory and share cycle 3; only one qualifies under the alternative fast-state check. **f,** Primary versus alternative common-fast-state distances for all 96 pairs. **g,** Full-$H_2$ versus no-direct-rate activity gains relative to their same-state sham, for all 120 evolving-cycle states. **h,** Evolving versus early-frozen geometry gains for the 120 matched states, each with its own sham. Rates use model-time units; sensitivity distances are dimensionless. Complete state tables and fixed-event replays accompany Method S6.11.

Supplementary note to fig. S26. Frozen geometry has no structural reweighting by design. No persistent-slow pair both passes the primary gate and loses readout; below-gate failures therefore do not establish failure caused by strong reweighting. This selected example supports conditional model compatibility, not universal robustness or a quantitative device reconstruction. Slow time scales and saturation rules are bounded assumptions, not fits to multicycle TEM measurements.

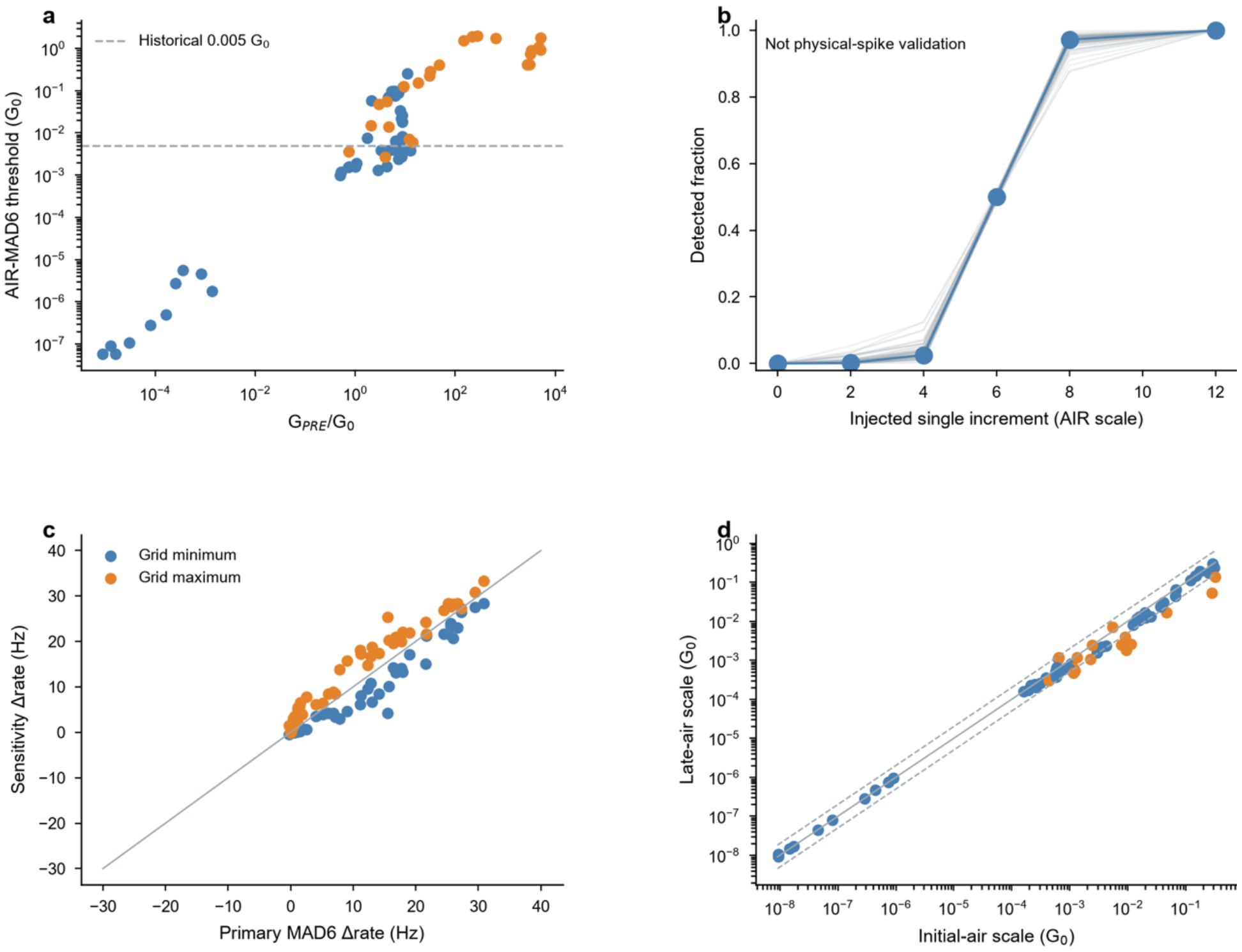

**fig. S27 | Background-referenced increment detection and sensitivity analysis.**

**a,** Record-specific AIR-MAD6 thresholds versus preceding-air conductance, $G_{\mathrm{PRE}}$, for 70 records from 12 Pd networks. Blue and orange denote initial and post-redeposition measurements, respectively. The dashed line marks the fixed absolute threshold of $0.005G_0$ used in Figs. 1–3 (Supplementary Method S4.1). **b,** Detection of synthetic single-sample increments introduced into measured air backgrounds. Injection amplitudes are expressed in units of the record-specific initial-air robust scale. Thin lines show individual records and the thick line their median. Detection fractions are conditional on samples being below threshold before injection. This analysis assesses sampled-increment detection, rather than physical spike recovery or measurement bandwidth. **c,** Minimum and maximum $H_2$-minus-air increment-rate differences across 16 reference-calibration and threshold settings, plotted against the primary AIR-MAD6 estimate. The grey line denotes equality. Records with insufficient paired coverage are retained for sensitivity assessment but do not constitute accepted full-coverage contrasts. **d,** Robust increment scales from the initial-air and late-air intervals. The solid line denotes equality and dashed lines indicate twofold differences. Orange points identify records with any air-reference warning, including warnings unrelated to scale drift. Flagged records are retained. Records represent repeated measurements within devices.

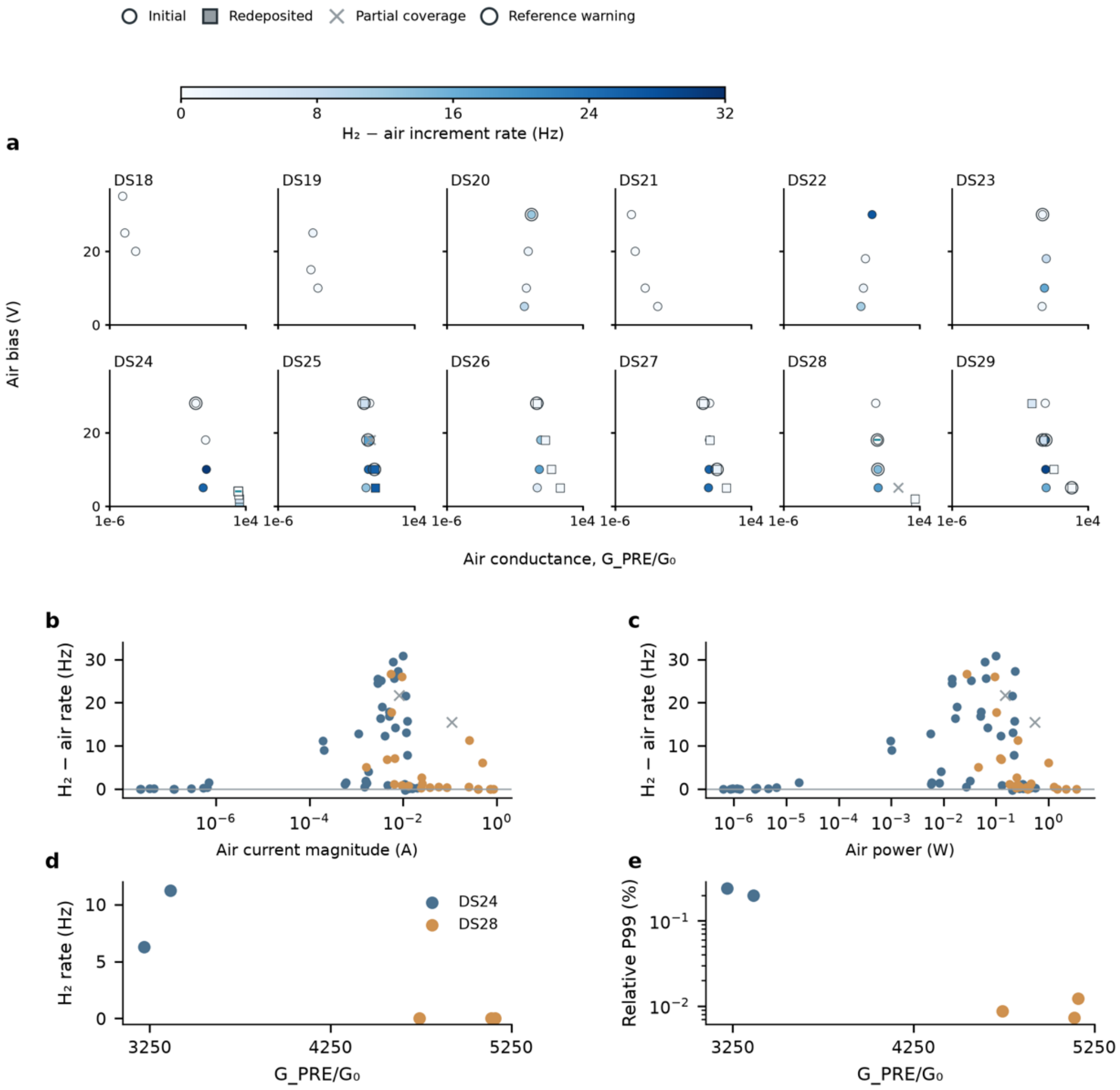

**fig. S28 | Electrical operating points and contrasting low-bias activity.**

**a**, All 70 electrical-state records from 12 networks, grouped by device. Coordinates are measured preceding-air conductance and bias; colour denotes non-negative AIR-MAD6 $H_2$-minus-air increment-rate differences on a common 0–32-Hz scale. Circles/squares denote initial/redeposited states; teal dashes mark two weak negative differences. Grey crosses retain two partial-coverage records and outer rings identify air-reference warnings. Of 68 coverage-eligible records, 61 gains are positive, five zero and two negative. Unmeasured states are not interpolated. b,c, The same records projected against measured preceding-air current magnitude (b) and electrical power (c). Blue/orange denote initial/redeposited records; grey crosses retain partial-coverage estimates. These projections do not isolate Joule heating. **d,** $H_2$ increment rate versus preceding-air conductance, $G_{\mathrm{PRE}}$, for all five available post-redeposition records from DS24 and DS28 at source settings of 1–2 V. **e,** Threshold-free increment amplitude for the same records, expressed as the 99th percentile of absolute conductance increments during $H_2$ exposure divided by the median absolute conductance in that phase, multiplied by 100%. This statistic includes all valid $H_2$ increments, rather than only detected threshold crossings (Supplementary Method S4.1). The observations show contrasting activity at overlapping conductance levels and do not establish a universal activity–conductance relationship. Current-limited intervals retain information about the actual operating point but are not treated as valid measurements at the requested fixed bias. Records are repeated measurements within devices.

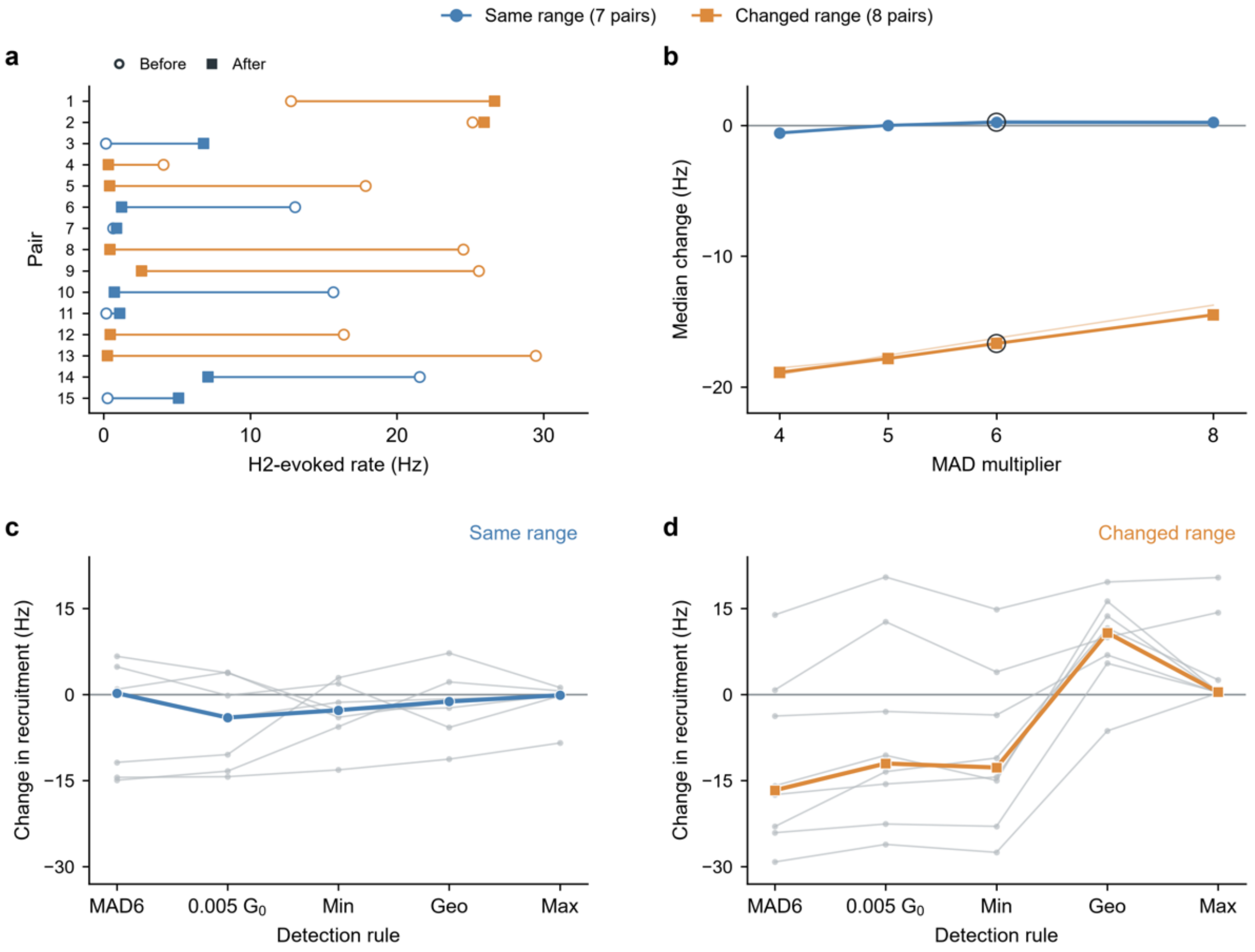

**fig. S29 | Current-range and detection-rule sensitivity of paired redeposition comparisons.**

**a**, Before/after $H_2$-evoked AIR-MAD6 increment rates for all 15 within-device matched-set-bias comparisons across four Pd networks. Open circles/filled squares denote before/after redeposition, joined within pair. Blue/orange identify unchanged/changed current ranges. Recruitment is the full-ON rate minus the final 300-s preceding-air rate (Supplementary Method S4.2). Pair IDs map to device, bias and source runs in the source data. **b,** Group medians across four MAD multipliers and four initial-air calibration intervals (20–300, 30–300, 60–300 and 20–180 s after acquisition began). Thick lines use the primary 20–300-s reference, and thin lines show the alternatives. Black rings mark the primary AIR-MAD6 estimates. **c,d,** Detection-rule sensitivity for unchanged-range (**c**, seven pairs) and changed-range (**d**, eight pairs) comparisons. Grey lines connect estimates for individual pairs and coloured lines show group medians. MAD6 uses record-specific thresholds. The fixed absolute rule counts increments satisfying $|\Delta G_i| > 0.005G_0$. Min, Geo and Max use a common amplitude cutoff for both records in each pair, set to the smaller, geometric mean or larger of their original MAD6 thresholds, while retaining each record’s initial-air increment centre. Connecting lines indicate comparisons across rules, not temporal trajectories. All rules retain the same valid increments and analysis windows (Supplementary Method S4.3). Pairs are repeated measurements within four devices. The unchanged-range pairs used 18/28 V and changed-range pairs 5/10 V. The analysis is descriptive and does not separate deposition effects from current range, set bias or measurement history.

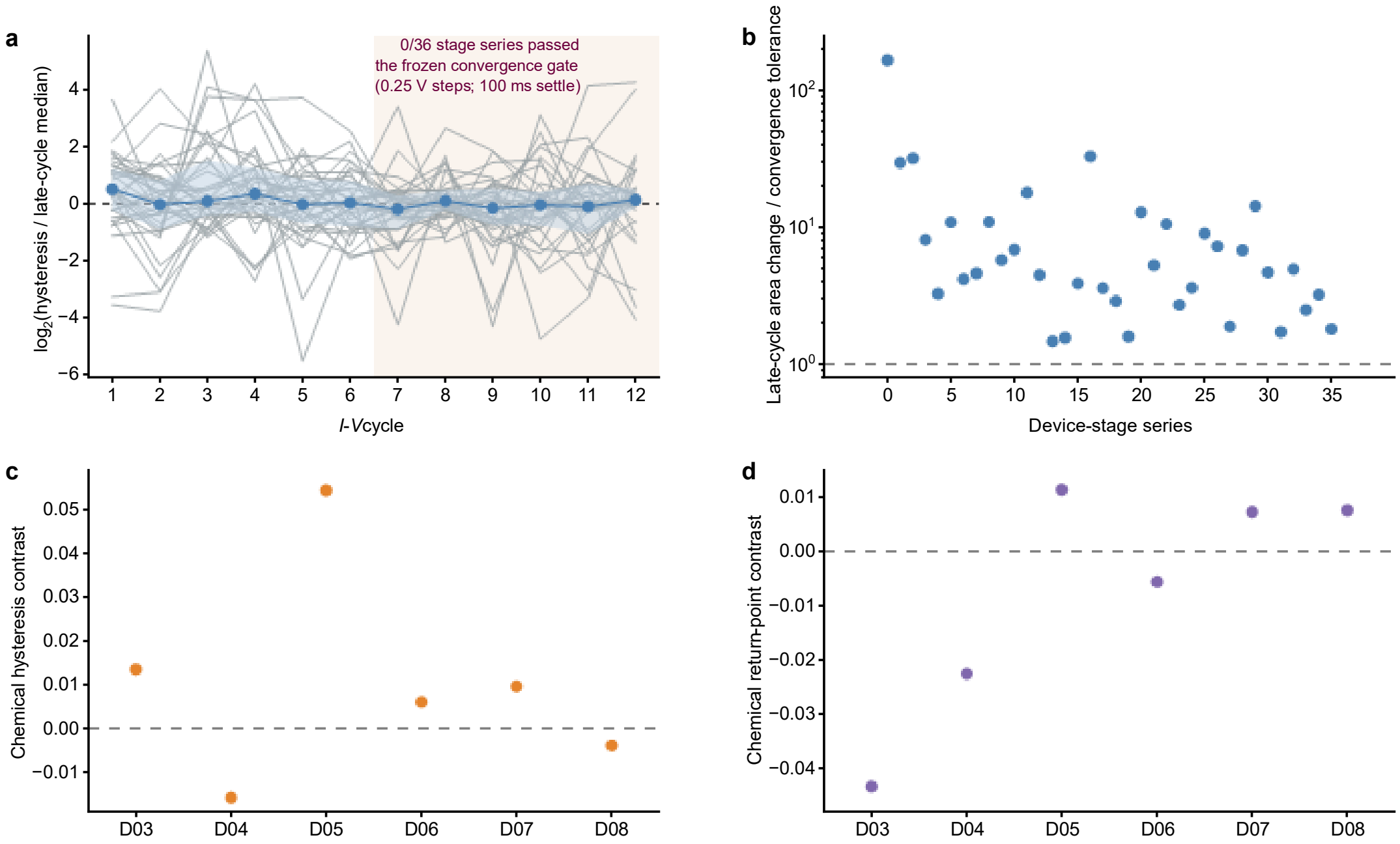

**fig. S30 | Repeated *I–V* cycling and device-level chemical contrasts.**

**a,** Hysteresis area over 12 cycles in 36 device–run–stage series from six Pd networks. Each thin line is normalized to its own median over cycles 7–12 and expressed in $\log_2$ units. The blue line and shaded band show the pointwise median and 25th–75th percentiles, respectively. **b,** Late-cycle area change divided by the prespecified 10% convergence tolerance. The dashed line marks unity. All 36 series exceed this limit. **c,d,** Device-level $H_2$-minus-sham changes in normalized hysteresis area (**c**) and return-point residual (**d**). Each point represents one device. These dimensionless contrasts first subtract each run’s initial-air stage (Supplementary Method S4.4). The shaded band in **a** describes the spread of repeated series and is not a confidence interval. Scans used 0.25-V recorded steps, 100-ms settling, NPLC = 1 and current autoranging. All 18 dual-channel stage bundles incorrectly recorded a 0.005-V metadata step. Range-transition records and scan plans are provided in the Source Data. Gas assignments follow stage-folder records because synchronized gas and flow logs were unavailable (Method S4.4).

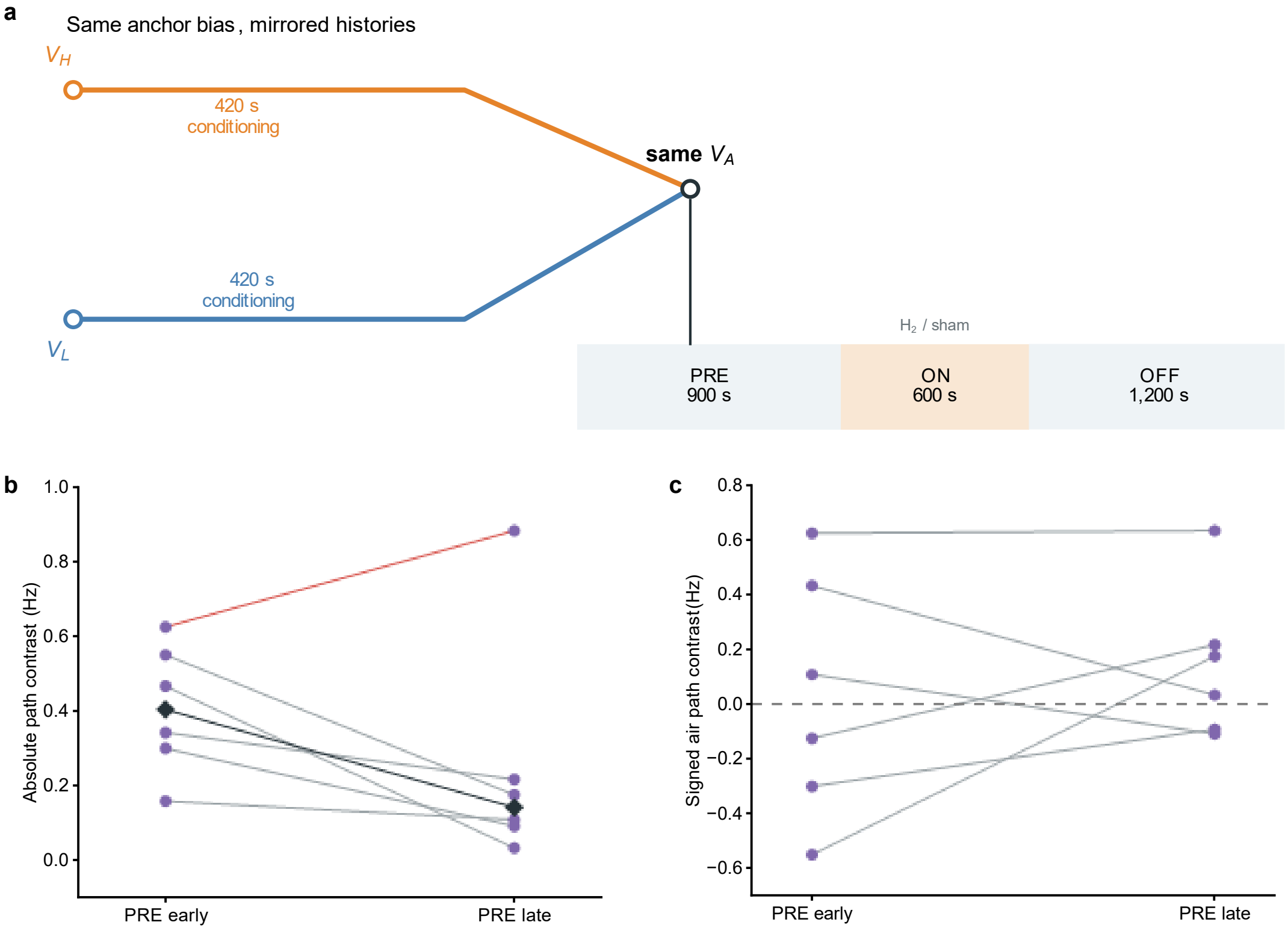

**fig. S31 | Conditioning paths and relaxation of the preceding-air path imprint.**

**a,** Low- and high-bias conditioning paths converge on the same device-specific anchor bias and are repeated under $H_2$ and matched sham exposures. Conditioning lasts 420 s, followed by 900 s at the anchor before exposure (PRE), 600 s of exposure and 1,200 s of recovery (Supplementary Method S4.5). **b,** Mean absolute air path contrast during early PRE (1–61 s) and the final 60 s of PRE. Thin lines represent six devices and the black diamond line shows their median. Grey and red lines indicate decreasing and increasing contrasts, respectively. Five devices show a decrease. **c,** Signed path contrasts averaged across gas assignments. In **b**, absolute contrasts are calculated separately for each gas assignment before averaging. Panel **b** is therefore not the absolute value of the signed mean in **c**. Lines connect measurements within devices and do not add independent replicates.

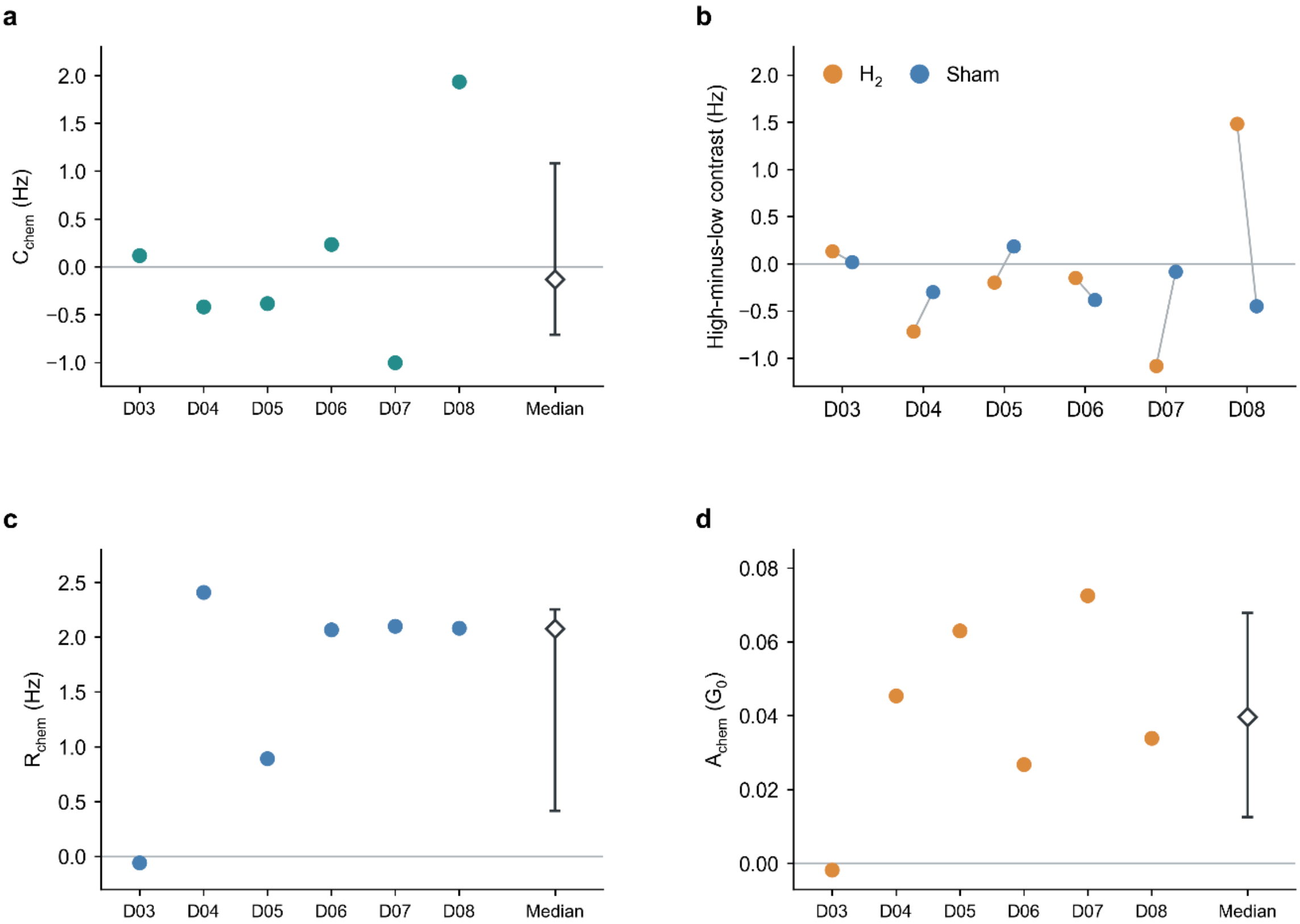

**fig. S32 | Prespecified chemical-by-history contrast and endpoint decomposition.**

**a,** Prespecified chemical-by-history contrast, $C_{chem}$, for six Pd networks. This is the $H_2$-minus-sham difference between high- and low-conditioning-path contrasts. Three devices have positive values and three have negative values. The open diamond and whisker show the median and percentile device-bootstrap 95% interval, −0.1333 Hz and −0.7083 to +1.0833 Hz. The exact two-sided sign-flip test gives $P = 0.8125$. **b,** High-minus-low path contrasts under $H_2$ and matched sham. Thin lines connect gas assignments within each device. **c,d,** Post hoc path-averaged chemical recruitment, $R_{chem}$ (**c**), and chemical change in the 99th percentile of all valid absolute conductance increments, $A_{chem}$ (**d**). Open diamonds and whiskers show medians and percentile device-bootstrap 95% intervals. Rate endpoints use the strict 0.005 $G_0$ increment threshold, 75-ms gap clustering and final-60-s exposure and PRE windows. Clustered-event rates differ from the ungrouped increment rates used elsewhere (Supplementary Method S4.5). Panels c,d support endpoint interpretation and do not replace the prespecified contrast. Devices were measured in shared gas-delivery pairs.

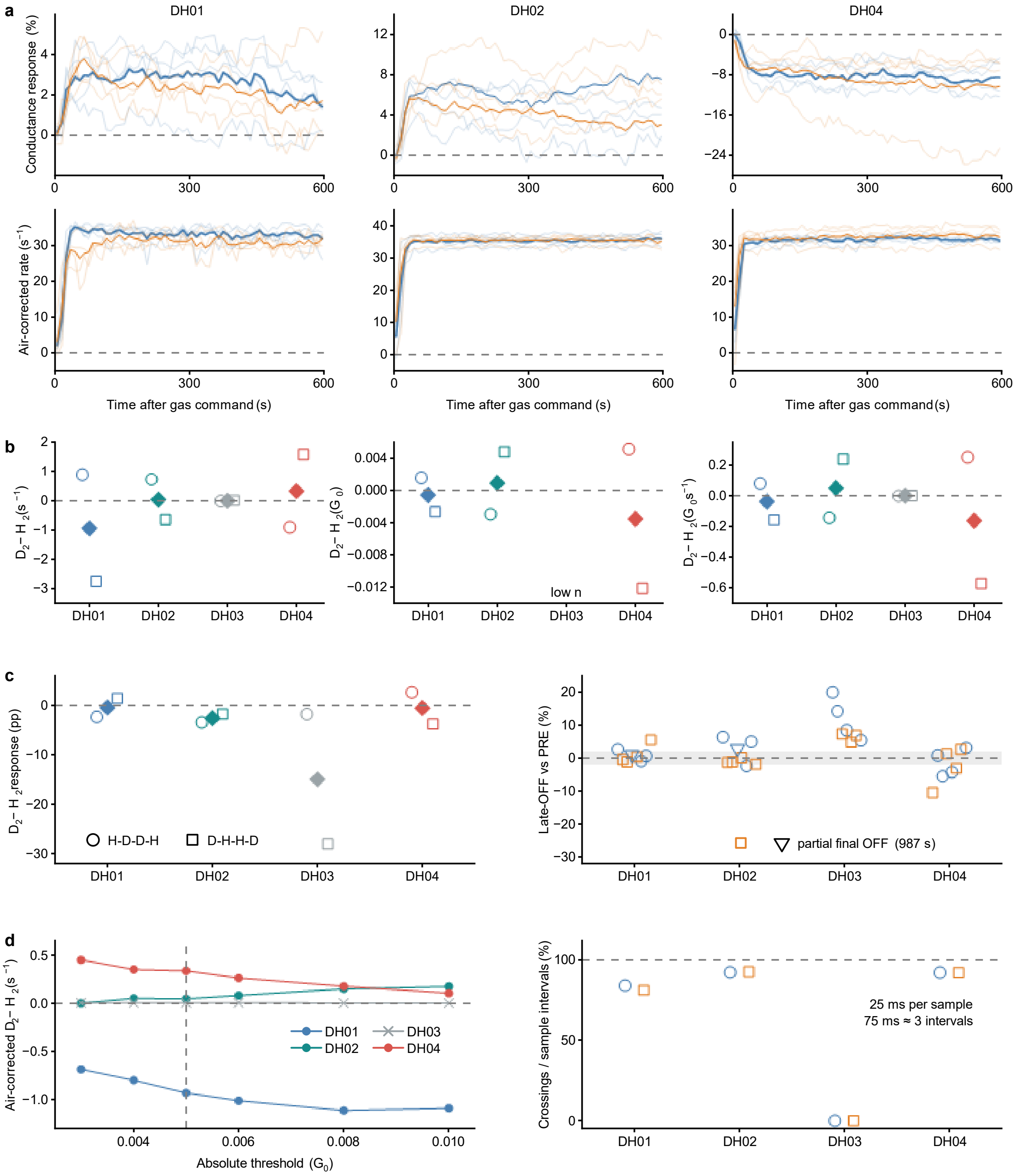

**fig. S33 | Counterbalanced $H_2$/$D_2$ substitution and acquisition limits.**

Four networks in two shared gas-delivery pairs received counterbalanced H–D–D–H and D–H–H–D sequences (600-s exposures, nominally 6,245 ppm, 25-ms sampling). **a,** Ten-second conductance responses (top) and air-corrected crossing rates (bottom) for DH01, DH02 and DH04. $H_2$ and $D_2$ are blue/solid and orange/dashed. Thin/thick curves show exposures/equal-weight means. Zero marks the gas command. DH03 remains in **b–d**. **b,** Sequence-specific and device-mean $D_2$-minus-$H_2$ contrasts in crossing rate, median detected-increment magnitude and activity $J$. Crossings exceed $0.005G_0$ without gap clustering. $J$ sums detected absolute increments per valid second. Comparisons use full ON and preceding 600-s air (Supplementary Method S4.6). Open symbols denote sequences and filled diamonds device means. Unavailable DH03 amplitudes remain missing. **c,** Signed conductance-response contrasts and recovery residuals. Triangles mark two partial final-OFF records. The ±2% band is one component of the recovery criterion. **d,** Absolute-threshold sensitivity and crossings per valid sample interval. Occupancy approaches 81–92.5% in active devices, limiting rate discrimination. Separate gas lines and unverified specimen composition limit isotope attribution. No significance or equivalence test is shown.

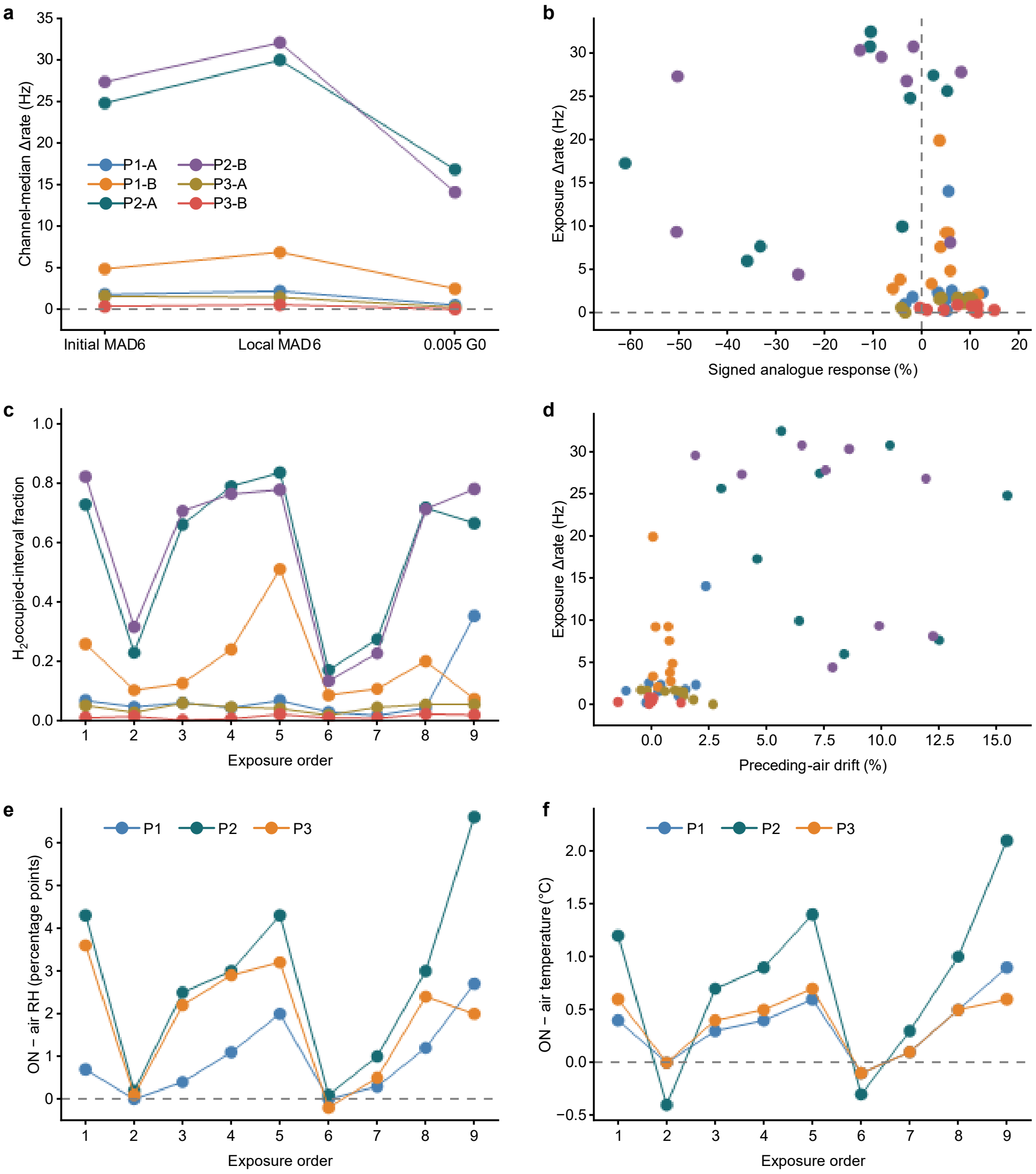

**fig. S34 | Exploratory Pt activity responses and detector and environmental sensitivity.**

**a,** Median activity gains for six acquisition-channel series under initial-air MAD6, local preceding-air MAD6 and the fixed absolute threshold of 0.005 $G_0$. **b,** All 54 exposures in the nine-concentration series, plotted against signed net conductance response. Filled and open points show fixed-threshold and initial-air-MAD6 gains, respectively. Thin vertical lines connect the two estimates for each exposure. Gains are positive in 53 of 54 exposures under the fixed threshold and all 54 under initial-air MAD6. Net conductance responses have both signs. **c,** Fraction of valid $H_2$ sample intervals exceeding initial-air MAD6, shown in acquisition order. **d,** Initial-air-MAD6 gain versus preceding-air conductance drift. Colours in a–d identify acquisition-channel series P1-A/P1-B through P3-A/P3-B. Physical-device identities are incompletely resolved, so these are not six verified independent devices. **e,f,** $H_2$-minus-preceding-air changes in median relative humidity (**e**) and temperature (**f**), using the final 60 s of each phase. Colours identify three paired gas-delivery runs. Environmental records are counted once per shared exposure, giving 27 observations without channel duplication (Supplementary Method S4.7). Activity modulation was associated with $H_2$ exposure, although the absence of matched sham exposures prevents contributions from concurrent humidity and temperature changes from being excluded. Gas arrival at the specimen was not independently measured.

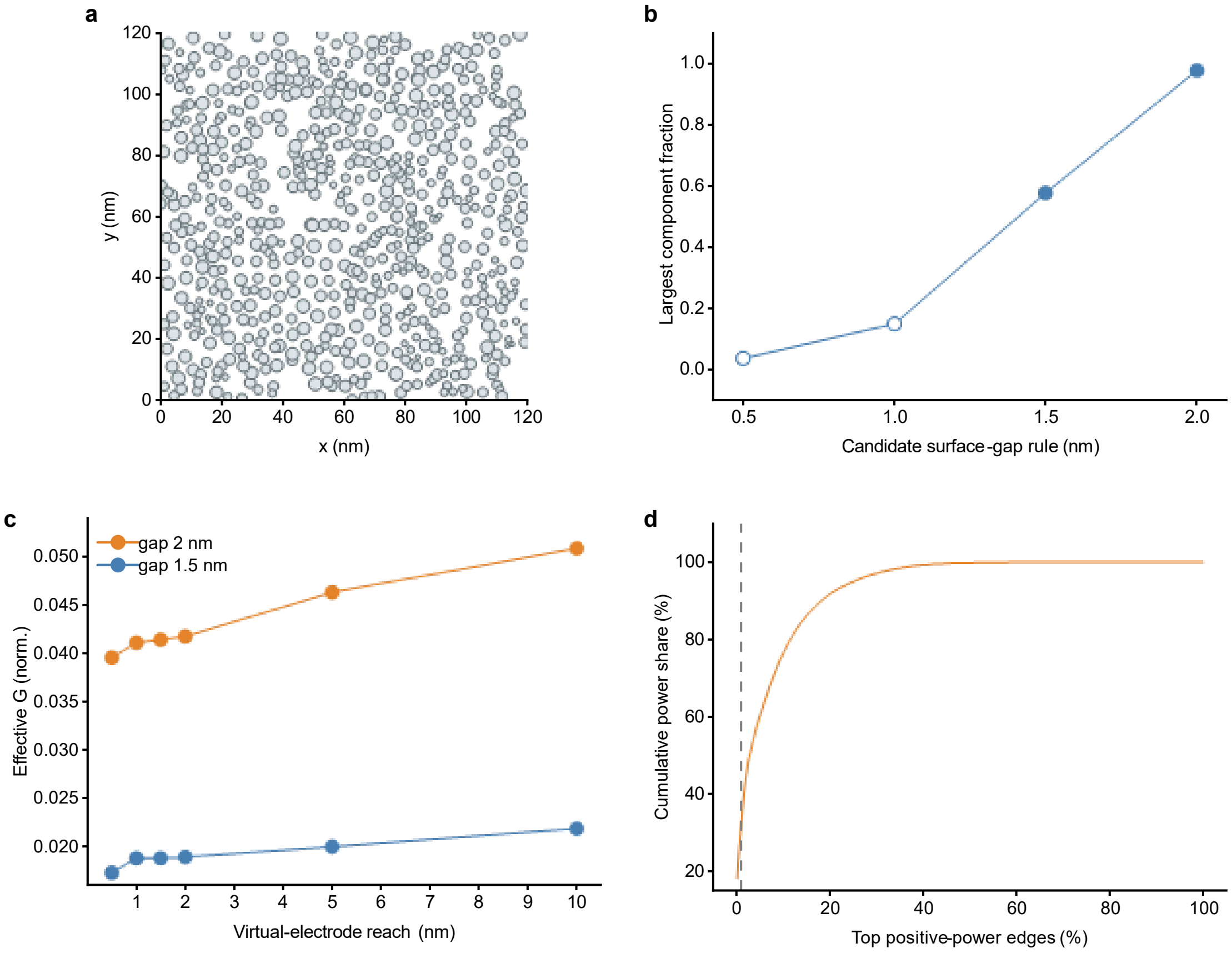

**fig. S35 | Geometry and boundary assumptions of the qualitative dynamic network.**

**a,** Central 120 × 120 nm TEM crop represented by 651 unique projected particles. Diameter-dependent marker areas aid visualization and do not establish physical contact boundaries. **b,** Largest-component fraction versus candidate surface-gap cutoff, normalized by all particles. Filled symbols identify left-to-right spanning networks. **c,** Normalized conductance versus virtual-electrode reach for 1.5- and 2.0-nm gap rules. **d,** Cumulative power share among 486 numerically positive-power edges, ranked by power. The top five edges, approximately 1%, account for about 32.5% of total calculated power. This denominator differs from the 327 edges classified as current-carrying using $|I_{\mathrm{edge}}| > 10^{-12}$ in model units. Numerical positivity may include negligible floating-point residuals. Gap admission, relative conductances and virtual boundaries are model assumptions. This geometry supports the qualitative dynamics in fig. S36. The 376-node, 578-edge spanning topology is also used in fig. S25, with a separate finite-transmission conductance assignment (Supplementary Methods S6.4 and S6.6). Calculated power is not calibrated to local device temperature.

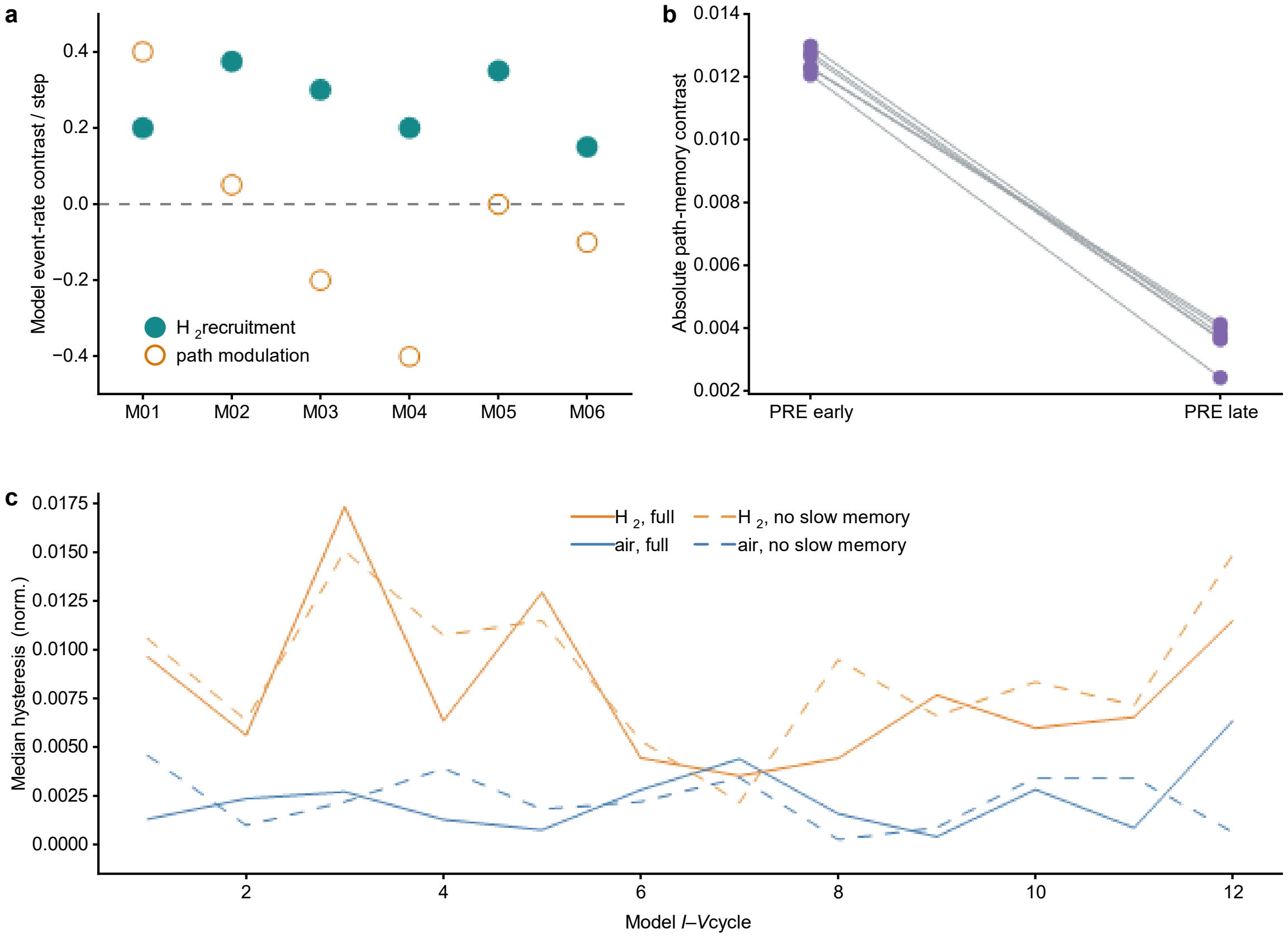

**fig. S36 | Behaviour of a qualitative stateful-network model.**

**a,** Chemical recruitment and signed chemical-by-history contrasts in six virtual realizations. Rates count local junction transitions per dimensionless model step and are not experimental increments per second. **b,** Early-to-late absolute conditioning-path contrast in the internal slow-state variable. Each line represents one virtual realization. This latent variable is distinct from the measured PRE activity-rate imprint. **c,** Median normalized hysteresis over 12 model cycles for air and simulated $H_2$ drive, with and without slow memory (Supplementary Methods S6.6–S6.9). The model illustrates one compatible route to activity recruitment and a decaying conditioning imprint. It does not identify the microscopic origin of measured increments or fit their timing. Random-seed and parameter sensitivities, together with a separate transport-model mismatch assessment, are shown in fig. S37.

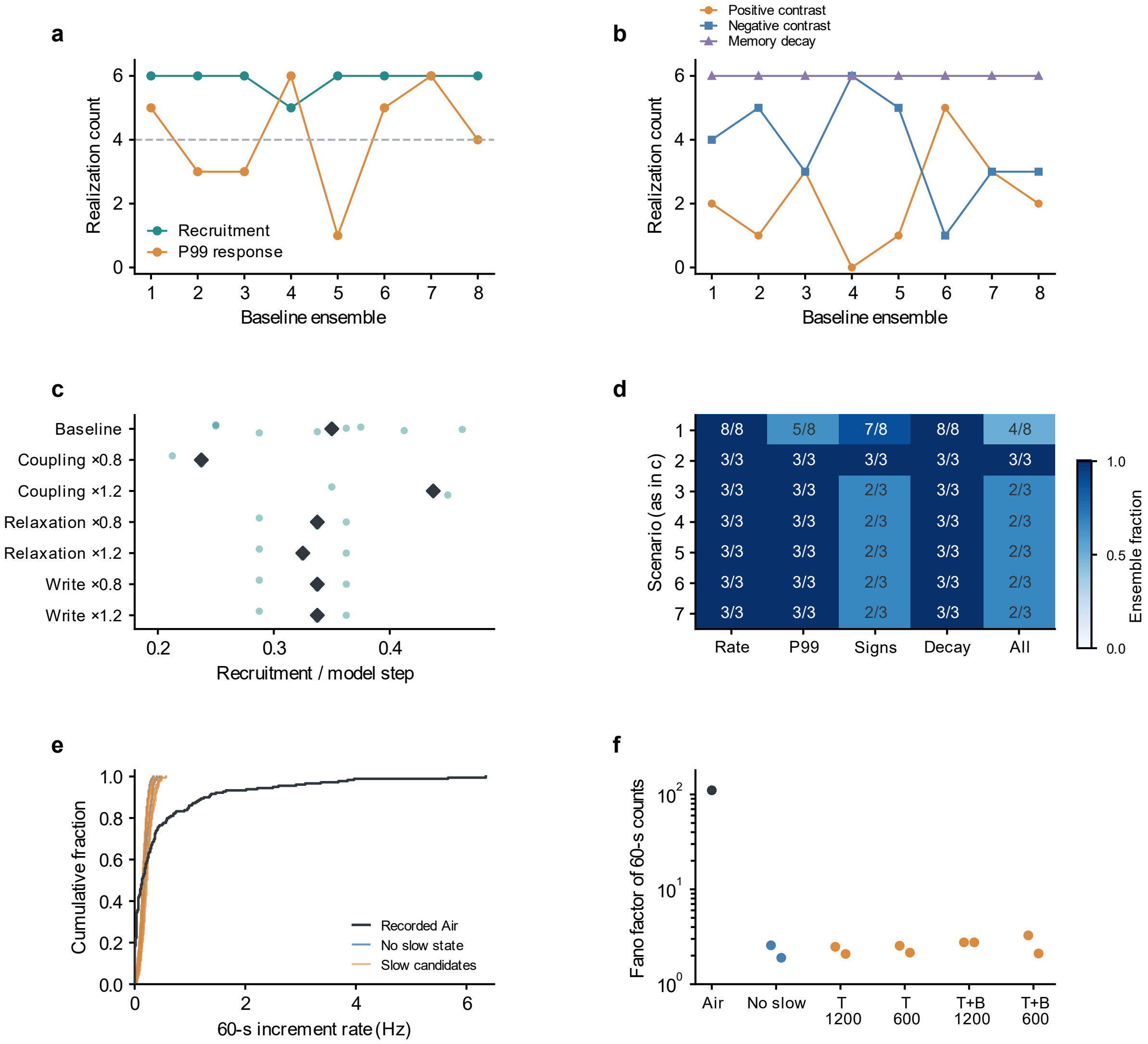

**fig. S37 | Model sensitivity and limits in reproducing recorded air activity.**

**a,** Numbers of realizations with positive chemical recruitment or $P_{99}$ response in eight baseline ensembles of the qualitative model in fig. S36 (Supplementary Methods S6.6–S6.9). Each ensemble contains six virtual realizations. The dashed line marks four of six. **b,** Counts of positive and negative chemical-by-history contrasts and realizations showing slow-state contrast decay. Zero contrasts are included in neither sign count. **c,** Recruitment for eight baseline ensembles and three ensembles per one-at-a-time parameter perturbation. Coupling, slow-state relaxation time and event write are varied by factors of 0.8 or 1.2. Small points show ensemble medians and black diamonds their scenario median. **d,** Fractions of ensembles meeting each qualitative gate and all four gates jointly. Four of eight baseline ensembles meet all gates. Cell labels give passing/total ensembles, with eight at baseline and three per perturbation. **e,f,** A separate finite-rate transport-model assessment against one recorded Air trace (Supplementary Method S6.10). Cumulative distributions of rates in 179 nonoverlapping 60-s windows (**e**) and Fano factors of 60-s crossing counts (**f**) compare the recording with two no-slow-state realizations and four slow-state candidates, each evaluated with two frozen disorder seeds. *T* denotes transport-only coupling and *T*+B adds local-barrier coupling. Labels 600 and 1200 denote model relaxation times in seconds. Model observations use a 20-ms aperture and 20-ms sampling. These candidates do not reproduce the recorded high-activity tail. Panels **a–d** and **e**,**f** concern distinct model implementations and do not constitute experimental replication.

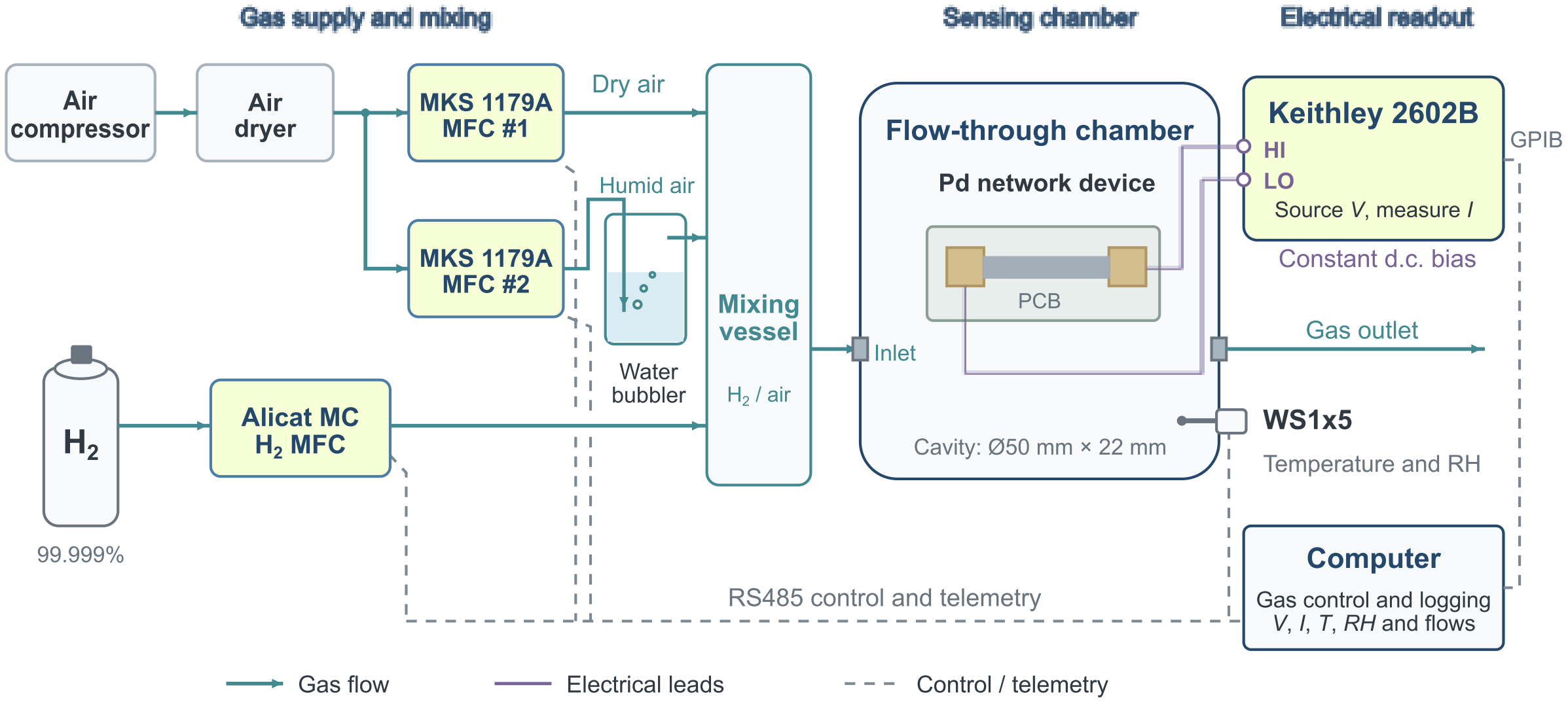

**fig. S38 | Gas-delivery and electrical-measurement setup.**

Compressor-derived air was dried and divided into two branches metered by MKS 1179A mass-flow controllers (MFCs). The humid-air branch passed through a water bubbler downstream of its flow controller, while the dry-air branch entered the mixing vessel directly. Hydrogen (99.999%) was metered separately by an Alicat MC-series controller. The gas streams were combined before entering the flow-through sensing chamber (Supplementary Method S3.1). A sidewall WS1x5 probe monitored temperature and relative humidity. The schematic shows one representative Pd nanocluster-network device connected to a Keithley 2602B source-measure unit under constant d.c. bias; paired-device experiments used its two measurement channels (Supplementary Method S2.1). GPIB denotes the General Purpose Interface Bus. Gas concentrations were defined from nominal flow ratios. The schematic is not to scale.

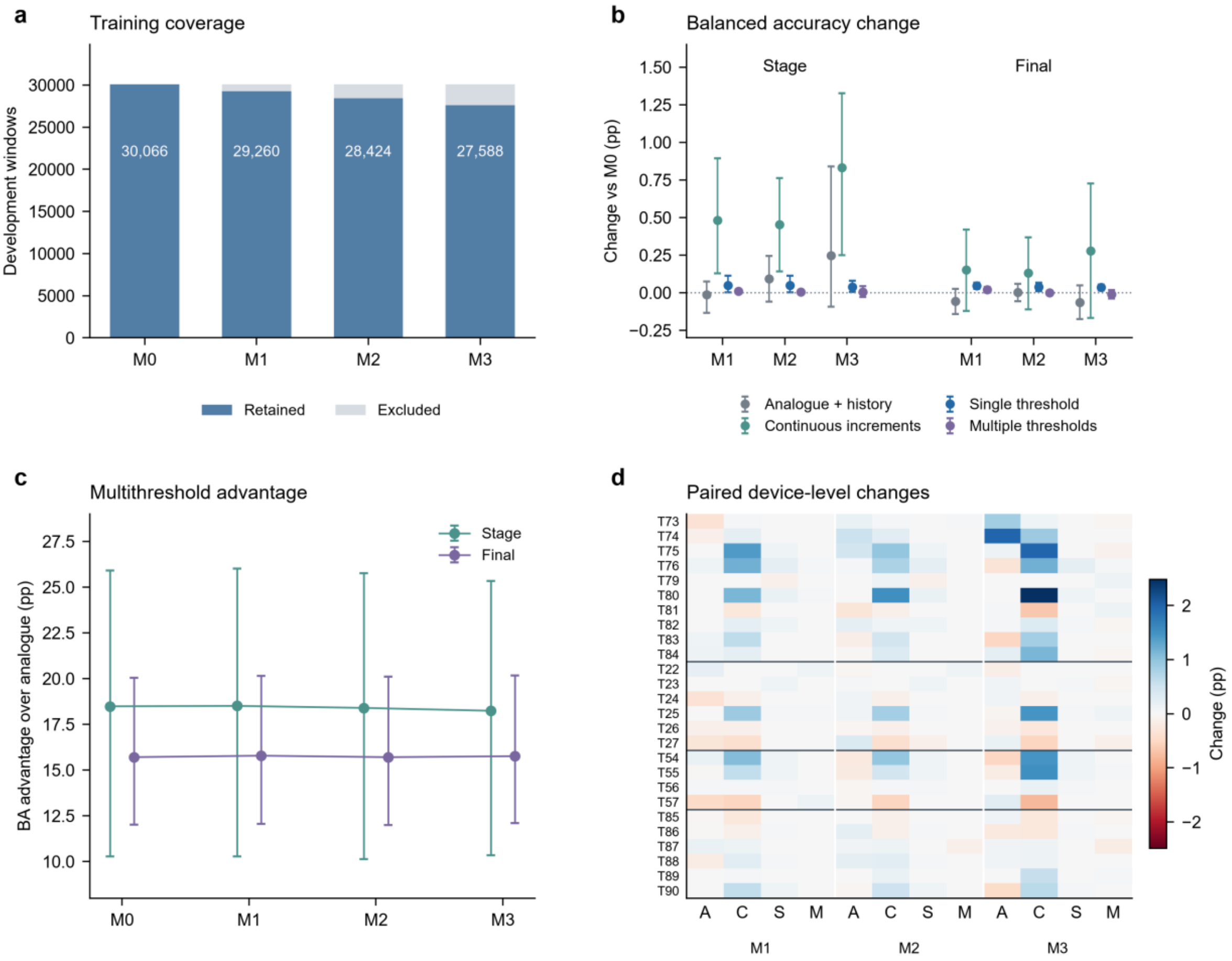

**fig. S39 | Sensitivity of frozen decoding results to the exclusion of training records with incomplete provenance verification.**

a, Retained and excluded development windows. M0 uses the original models fitted on all 30,066 windows. M1 excludes T65/T66 R2, M2 excludes both R1 and R2, and M3 excludes all records from the pair. b, Change in mean balanced accuracy relative to M0 for each representation in Stage and Final. Points are batch-equal pair averages and error bars give paired 95% whole-pair bootstrap intervals within the observed batches. c, Multithreshold minus analogue-with-history balanced accuracy, with corresponding paired 95% intervals. d, Within-device changes relative to M0 for all Stage and Final devices. Horizontal lines separate fabrication batches. A, analogue plus history. C, continuous increments. S, single threshold. M, multiple thresholds. Stage comprises 10 devices in five pairs from one batch. Final comprises 16 devices in eight pairs from three batches. Both cohorts use the existing 100 mA rule. pp, percentage points.

# Supplementary Movies

### Movie S1 | Measurement-interface recording during hydrogen exposure.

Screen recording of the acquisition software during H2 exposure of Pd nanocluster networks in a separate acquisition displaying a 5-V source setting. The interface displays gas-flow and flow-derived concentration telemetry together with measured current and conductance for the two acquisition channels (Supplementary Methods S2.1–S2.3 and S3.1–S3.2). The video provides a qualitative view of the measurement. Quantitative analyses use the timestamped electrical records; display refresh is distinct from the underlying sampling interval.

### Movie S2 | Intrinsic network activity supports transferable chemical readout.

The opening schematic shows how equal changes at different junctions can produce unequal conductance increments at the terminals. Two successive cycles from one simulation illustrate how $H_2$-induced activity can remain visible as the electrical contributions of junctions change. The final segment shows two experimental records from held-out fabrication batches. The same frozen decoder classifies air and $H_2$ exposure windows using each recording’s initial air reference. Misclassified and unscored windows are retained.

# Supplementary Methods

## Method S1 | Device fabrication and conductance-guided deposition

### Method S1.1 | Electrode platform and device preparation

Pd nanocluster networks were deposited onto custom printed-circuit-board (PCB) substrates fabricated from FR-4 laminate. Each circular substrate was approximately 20 mm in diameter and contained interleaved spiral Cu electrodes with approximately 100-μm linewidth and inter-electrode spacing. Metallized through-vias connected the electrodes to two electrically active backside pins. Four additional pins provided mechanical stabilization and were electrically inactive. The deposited network was accessed as a two-terminal element (fig. S1). Electrical devices and separately prepared electron-microscopy specimens retained distinct identities. A conductance-defined preparation endpoint was a macroscopic electrical descriptor, not a calibrated measure of contact number or percolation distance.

## Method S1.2 | Gas-phase nanocluster beam deposition

Pd nanoclusters were generated using a gas-aggregation sputtering source described previously (*1-3*). A commercial Pd target of greater than 99.99% purity, 1 inch diameter and 2 mm thickness was sputtered with a d.c. supply. Two independently controlled high-purity Ar streams (99.9999%), each at 50 sccm, supplied the target region and aggregation chamber. The aggregation pressure was approximately 130 Pa, the aggregation length approximately 8 cm and the Laval-nozzle throat diameter 2.7 mm. Typical discharge currents were 20–25 mA at approximately 335–350 V, corresponding to approximately 6–8 W. Source settings were retained by batch. The four principal deposition-monitoring records used 7 W; examples with other powers or stopping targets were not pooled into that cohort. A mechanical shutter controlled beam access to the substrate. These Pd settings were not assigned to the Pt experiments in Method S4.7.

## Method S1.3 | In situ conductance monitoring and deposition termination

Device conductance was monitored during assembly using the measured current and voltage. The principal four-device cohort (Fig. 1b) used 1 V, an integration setting of one power-line cycle (NPLC = 1), automatic current ranging and 1-mA compliance, with digital filtering disabled. Raw records retained range changes and invalid readings. Conductance units and reconstruction are defined in Method S2.2.

The deposition controller compared the last finite conductance with the prescribed target using a 1-s history window and a 1.5-s dwell setting. A below-target or invalid decision sample reset the dwell. An independent deadline initiated shutdown without waiting for another host buffer retrieval. This was a time-based dwell implementation, not a requirement for ten consecutive samples. Software target recognition, stop requests, shutter confirmation and the combined shutter/power-off confirmation were separate logged events. Times in Fig. 1b use the first logged target-recognition event. They are not physical shutter-closure times.

### Method S1.4 | Deposition growth and reproducibility analysis

The principal cohort comprised four valid monitoring records, DS13–DS16. Device DS16 in Fig. 1b corresponds to raw acquisition DS17 (experiment 20260907_110546). Raw acquisition DS16 (experiment 20260907_105015) was excluded after a retrospectively reported measurement-lead connection fault; its original files were retained. This denominator describes valid monitoring rather than a fabrication-success probability. The DS05 and DS10 traces in fig. S2 were separate examples with different stopping targets and sputtering powers, not additional members of the four-device cohort.

Quantitative calculations used original samples. The enlarged conductance-step examples in Fig. 1b and fig. S2 use the original sampling resolution without smoothing or interpolation.

Conductance normalized by $G_0$ is an electrical measurement and does not by itself establish quantized terminal transport.

## Method S2 | Electrical measurements and intrinsic conductance activity

### Method S2.1 | Constant-bias electrical measurements and controls

Electrical measurements were performed at room temperature with a Keithley 2602B source–measure unit and custom acquisition software. A constant d.c. bias was maintained throughout each record, without programmed stimulation pulses, a separate spike-generation stage or external feedback circuitry. Instrument-side trigger timing controlled acquisition; current, voltage, timestamps and available status metadata were retrieved from internal buffers. At the laboratory mains frequency of 50 Hz, NPLC = 1 gives a nominal 20-ms integration setting. Digital filtering was disabled. The representative 10-V long-duration record and its fixed-resistor and blank-PCB controls used nominal 20-ms intervals (Fig. 1 and fig. S4). Other SMU experiments generally used nominal 25-ms intervals, with actual timing and range settings checked separately for each protocol.

A nominal 20-$k\Omega$ resistor and a blank PCB were measured as electrical controls (Fig. 1d and fig. S4g). Each condition supplied one long recording. Acquisition settings and durations were checked separately; these controls do not cover every bias, current range or gas-switching condition.

## Method S2.2 | Conductance reconstruction and data-quality control

Offline numerical analyses used NumPy and SciPy (*4, 5*). Conductance was calculated from measured current and voltage, except where a frozen protocol retained the instrument-reported conductance and used $I/V$ only as a rounding check. Conductance was expressed in siemens or normalized by the conductance quantum:

$$G_0 = \frac{2e^2}{h} = 7.748091729 \times 10^{-5}\ \mathrm{S}$$

$$G_i = \frac{I_i}{V_i}, \quad \frac{G_i}{G_0} = \frac{I_i}{V_i G_0}$$

Acquisition timestamps, sample indices, finite values, actual bias, current range, compliance and available status flags determined electrical eligibility. Missing intervals were not bridged by interpolation. Integration time, nominal sample interval and actual intersample interval were distinguished. A software near-limit warning was not automatically equated with hardware compliance; experiment-specific eligibility criteria are given in Methods S2.5, S3 and S4. ADC reconstruction uses the separate calibration and voltage-division rules in Method S5.1.

Each protocol retained its original window and increment-boundary convention. Some continuous-grid analyses selected an increment by its right endpoint even when its predecessor lay just outside the window. Phase-local analyses required both endpoints within the same phase. Each dataset used its specified convention. Rates used the physical window duration or accumulated valid adjacent-sample time as specified for the dataset. A valid interval with no detected increments had zero activity, whereas unavailable observations remained missing.

## Method S2.3 | Conductance increments and suprathreshold detection

For consecutive eligible measurements, the unsmoothed conductance increment was

$$\Delta G_i = G(t_i) - G(t_{i-1})$$

The fixed detector used the strict absolute threshold $|\Delta G_i| > 0.005\ G_0$. Equality did not qualify. Every qualifying sampled increment was counted, including adjacent qualifying increments. Detections were not merged unless a separately identified episode rule was applied. The operational suprathreshold-increment rate was

$$R_{\text{supra}} = \frac{N_{\text{supra}}}{T}$$

where $T$ is the observation-time denominator specified for the protocol. This sampled-increment count is not a count of independently resolved atomic switches. Its upper observable rate depends on sampling, approximately 50 Hz at 20 ms and 40 Hz at 25 ms when every eligible interval crosses threshold. The 0.005 $G_0$ criterion was retained across the primary Fig. 1–3 analyses rather than selected to maximize a chemical response.

## Method S2.4 | Activity representations and episode grouping

Raw increments, gap-defined episodes and fixed-span episodes were separate representations of the same electrical samples (fig. S4 and Table S1). Under the gap-defined rule, successive detections separated by no more than 75 ms belonged to the same episode. Chaining could produce episodes longer than 75 ms. Under the fixed-span rule, the first unassigned detection opened a 75-ms span; subsequent detections within that span joined it, and the next unassigned detection opened another span. Fixed-span grouping was not globally aligned binning.

For the intrinsic-activity analysis, each episode was timestamped by the member with the largest absolute increment, with the earliest member chosen for a tie. Episode duration was last-member minus first-member time, and multiplicity was the number of members. Whole-record catalogues were formed before selecting display windows, so grouping was not restarted at display boundaries. Grouping did not cross independent recording boundaries.

Grouping conventions did not alter the primary raw-increment rate.

## Method S2.5 | Randomized-bias measurements and repeated sessions

Six independently prepared devices, D03–D08, underwent three independently initiated air-only sessions, R01–R03, separated by at least 12 h (Fig. 1e and fig. S5). Each session contained five randomized target-bias recordings and start/end anchor recordings. The protocol specified 5,000 sccm dry air, 1,800-s output-off conditioning before the first anchor and at least 600-s recovery between stages. These pauses did not prove restoration of the same microscopic state. Each record lasted approximately 420 s, with nominal 25-ms sampling; the predefined analysis window was [120,420) s. Target orders were recorded before measurement, and displayed profiles were subsequently sorted by measured bias (Table S2).

**Table S2 | Device-specific target-bias grids and anchor settings for randomized air-only sessions.**

Values are in volts. A denotes the start/end anchor; L and H denote the predeclared comparison settings (Supplementary Method S2.5).

| Device | Five target biases (V) | L (V) | A (V) | H (V) |
| --- | --- | --- | --- | --- |
| D03 | 5, 12, 14, 18, 26 | 5 | 14 | 18 |
| D04 | 5, 12, 16, 18, 30 | 5 | 16 | 18 |
| D05 | 5, 6, 12, 22, 30 | 5 | 12 | 22 |
| D06 | 5, 8, 14, 22, 30 | 5 | 14 | 22 |
| D07 | 2, 5, 8, 12, 16 | 2 | 12 | 16 |
| D08 | 2, 8, 12, 16, 22 | 2 | 16 | 22 |

The labels L, A and H identify the predeclared comparison, not proven physical states. H was not necessarily the largest grid voltage. Both anchors used A. Ninety target and 36 anchor channel records were within-device repeated observations; the independent device denominator was six. The target-grid peak was descriptive and restricted to measured settings. Within each device, Spearman rank correlations were calculated between pairs of sessions using gap-defined episode rates at the five common target-bias settings (fig. S5c). The three activity representations were compared within the same 18 device–session profiles, without relabelling discovery-selected voltages after confirmation.

The original gap-defined fixed-state criterion required A to exceed both L and H in at least two sessions and the median A-to-comparator ratio to be at least two. The separate dynamic-range criterion required a max/min ratio of at least three in every session. Zero denominators were not assigned a pseudocount; with a nonzero numerator they represented detection-censored contrasts rather than infinite physical dynamic range. Cohort-level confirmation required at least three of the original four devices, while prospective fixed-state replication required both D07 and D08. Rank similarity did not replace these criteria.

Quality control (QC) for confirmation measurements required 419–422 s total duration, median intervals of 24.5–25.5 ms, no interval above 40 ms, no duplicate sample indices, no missing conductance rows and no nonzero instrument-status flags. Median bias had to match the target within max(0.05 V, 1%). Range or clamp deviations were retained as metadata. Current at least 80% of the metadata clamp was a diagnostic, not automatic exclusion if actual bias and status were valid. Start/end drift flags used an absolute relative conductance change above 10%, or a gap-rate change above the larger of 0.25 Hz and 25% of the mean anchor rate. Within-record half-window diagnostics used the analogous rate rule. Flagged records remained included.

### Method S2.6 | Threshold and sampling sensitivity analyses

Threshold sensitivity used 0.003–0.010 $G_0$ in 0.001 $G_0$ steps with the original 75-ms grouping rules (fig. S4). For sampling sensitivity, NumPy linear interpolation mapped the native conductance to $t_j = t_{\text{first}} + 0.025\text{j}$ s, stopping before the final original timestamp. No extrapolation or boundary padding was used. The long Pd record had no missing-sample gap; this interpolation was not a general method for bridging unavailable intervals. In the historical extraction, non-finite differences were set to zero for counting, a convention distinct from eligibility rules for later protocols. Both displayed rates divide counts by the same original 15,151.22-s observation span. The 25-ms representation is a resampling of the original record, not an independent acquisition.

The increment-core scale used finite signed increments. At each iteration, its centre was the median and its scale was 1.4826 times the median absolute deviation from that centre. Samples within five current scales were retained and the centre and scale recalculated, for at most five iterations. Iteration stopped when all samples were retained; a non-finite or nonpositive scale was returned without further clipping, and an empty input returned NaN. The reported value was the last calculated scale, including when the iteration limit was reached. The fixed 0.005 $G_0$ threshold divided by this scale gives fig. S4g. Material fluctuations may contribute to this within-record scale, so it is not an independently measured instrumental-noise floor. It did not replace the fixed detector.

## Method S3 | Hydrogen exposure and chemical-response protocols

### Method S3.1 | Gas delivery and concentration control

Commercial hydrogen (99.999%) was metered with an Alicat MC-series controller. Compressor-derived air was regulated upstream to 0.2–0.4 MPa, passed through a refrigerated dryer and divided into dry and humid branches metered by MKS 1179A controllers. The humid branch passed through a water bubbler downstream of its controller. The streams entered a mixing vessel before the flow-through chamber (fig. S38). The chamber cavity was 50 mm in diameter and 22 mm high, giving an empty geometric volume of approximately 43.2 mL. This estimate did not account for displacement by internal fittings or upstream tubing volume and was not used to infer gas-arrival time. A sidewall WS1x5 probe measured temperature and relative humidity (RH).

The usual total-flow target was 5,000 standard cubic centimetres per minute (sccm). Controller setpoints were rounded to their flow grids, and the nominal hydrogen fraction was

$$C_{\mathrm{H_2}}\ (\mathrm{ppm}) = 10^6\, f_{\mathrm{stock}}\, \frac{F_{\mathrm{stock}}}{F_{\mathrm{total}}}$$

where $f_{\mathrm{stock}}$ is the hydrogen fraction of the stock gas, $F_{\mathrm{stock}}$ is its metered flow and $F_{\mathrm{total}}$ is the sum of all metered gas flows. Added water vapour was not independently quantified for a wet-gas correction. Supply pressure, commanded flow and flow telemetry were not specimen-level pressure or gas-composition measurements. Gas-switch commands defined electrical-analysis boundaries; their time difference from an electrical response was not an intrinsic material response time. Actual ON/OFF intervals and synchronization were retained separately for each protocol.

## Method S3.2 | Hydrogen exposure protocol and response definitions

Electrical bias was held constant within each air–$H_2$–recovery record. Analogue and activity readouts were extracted from the same electrical record, with protocol-specific selection and time denominators. The signed net conductance response was

$$S_G\ (\%) = 100 \times \frac{G_{\mathrm{H_2}} - G_{\mathrm{Air}}}{G_{\mathrm{Air}}}$$

$$G_{\mathrm{Air}} = \mathrm{median}(G \text{ in preceding Air}), \quad G_{\mathrm{H_2}} = \mathrm{median}(G \text{ in } \mathrm{H_2})$$

Here the conductances are medians in the specified windows, and the net response is expressed as a percentage. Baseline medians were positive in the reported chemical datasets. All responses, including negative values, were included. The activity gain was

$$\Delta R_{\mathrm{supra}} = R_{\mathrm{H_2}} - R_{\mathrm{background}}, \quad R_{\mathrm{H_2}} = \frac{N_{\mathrm{H_2}}}{T_{\mathrm{H_2}}}, \quad R_{\mathrm{background}} = \frac{N_{\mathrm{background}}}{T_{\mathrm{background}}}$$

Rates, signed net conductance responses, polarity, background drift and missing values were analysed together using the specified observation windows.

The illustrative long record in Fig. 2b was D04/channel B at 14 V and nominally 6,245 ppm, from a separate session and history. Approximately 900 s of preceding air and the available exposure/recovery were retained. The increment display in fig. S6 uses phase-local differences, so the first difference in each phase is undefined. The long record was not included in the randomized concentration cohort. This display convention did not replace the continuous-grid endpoint rule used for that cohort.

### Method S3.3 | Paired conductance–activity readouts and sequential-bias measurements

The Fig. 2c sequence comprised three separate recordings at 0.5, 8 and 0.5 V, with five complete nominal 10,000-ppm $H_2$ exposures per stage. Channel A recorded T02 and channel B recorded T03 throughout the sequence; T02 supplies the main comparison. The source used NPLC = 1, automatic current ranging and a configured 10-mA limit. Low- and high-bias stages used 1- and 40-V source ranges, respectively. Actual sampling was approximately 25 ms. The three records were separated by unrecorded intervals and output-off events and were not concatenated into a continuously observed voltage ramp (fig. S7).

Conductance used measured $I/V$. Differences were formed on the complete record before cropping, requiring finite endpoints, positive voltage, consecutive sample indices and $0 < \Delta t \leq 50$ ms. Each increment and its valid adjacent duration were assigned by the later timestamp. Ten-second arithmetic mean conductance and counts divided by summed valid time were calculated on common ON-relative bins over $[-60,300)$ s. For the five-cycle profiles, each conductance trajectory was normalized by its own preceding 60-s Air mean before separately calculating median and interquartile summaries of the two readouts. These trajectories are mean-based displays, distinct from the median-based net response.

Whole-exposure scalar responses retained nominal ON $[0,180)$ s and Air $[-60,0)$ s. Actual-ON rates were a separate sensitivity, and boundary bins could contain samples on both sides of the actual OFF command. All five complete cycles were retained; a further command after the first saved record ended was not reconstructed as a sixth quantified exposure. The illustrative 8-V exposure was the author-selected fourth cycle, not an unbiased estimate of a typical exposure. Bias, elapsed time, prior stimulation and range differences remained confounded; return to 0.5 V was not proof of structural reversibility.

## Method S3.4 | Concentration-dependent hydrogen response

Devices D03/D04, D05/D06 and D07/D08 were acquired as three simultaneous pairs, each with two independently initiated randomized concentration blocks. The nine nominal concentrations were 1,000, 1,581, 2,499, 3,950, 6,245, 9,872, 15,606, 24,671 and 39,000 ppm. Six dual-channel runs yielded 108 device-exposures. The schedule used 600 s initial air, nominal 180-s ON and 360-s recovery. Working biases for D03–D08 were 20, 15, 18, 12, 16 and 16 V. D03/D04 used 1-mA ranges and clamps; the others used 10 mA. These were session-specific working points, not a common calibrated activity state (Fig. 2d,e and fig. S8).

Run checks required positive timestamp intervals no greater than 50 ms, nine ON/OFF stages, no recorded status faults and at least 99.5% scheduled-phase coverage. Channel checks required finite conductance and maximum absolute current below 98% of the configured clamp. Missing phase labels at some transitions were retained in the audit rather than filled with invented telemetry. No record was excluded because of weak activity or a negative conductance response.

The primary activity calculation formed differences on the continuous finite-sample grid and selected right endpoints in the onset-anchored preceding 60 s and nominal 180-s ON window. A valid predecessor immediately outside a window was allowed. Denominators were the physical 60 and 180 s, not episode duration or the span between detections. For the analogue conductance response, medians used the first 180 s of the ON phase and the final scheduled 60 s of PRE_FLOW or the preceding OFF phase. These phase-anchored samples differ from the onset-anchored activity windows. A same-phase increment sensitivity retained its own results without replacing primary counts.

Each device’s air and $H_2$ rate medians used all 18 exposures; its paired gain was the median of the 18 within-exposure differences, not the difference between those rate medians. Each device–concentration value combined its two blocks by the median, giving 54 values. Concentration summaries used the six device values rather than treating both blocks as independent devices. The nine-point Spearman correlations used average ranks for ties. Signed activity-minus-analogue coefficients were the primary contrast; absolute-coefficient differences were a post hoc polarity sensitivity (fig. S9). Exact two-sided sign-flip comparisons enumerated all 64 device-sign assignments. The bootstrap interval and sign-flip results are descriptive because the six devices formed three pairs sharing gas delivery. Device-level resampling and sign assignments do not account for dependence within a pair. No pooled exposure-level significance test, dose calibration or limit of detection was inferred.

Episode sensitivity used thresholds of 0.004, 0.005 and 0.006 $G_0$, grouping spans of 50, 75 and 100 ms, and both gap-defined and fixed-span rules (fig. S10b). Episode rate was episode count divided by physical window duration. The multi-increment fraction was the fraction of episodes containing at least three detected increments. For each threshold, 199 surrogates from a random stream initialized with seed 20260914 preserved detected counts within 10-s bins. Times were sampled without replacement from eligible sample positions and grouped across the complete window without resetting at bin boundaries. Temporal excess was $E_{\text{temporal}} = f_{\geq 3,\text{obs}} - \text{mean}(f_{\geq 3,\text{null}})$. Its paired chemical contrast was $\Delta \text{E}_{\text{temporal}} = E_{\text{temporal,}}\text{H}_2 - E_{\text{temporal,Air}}$, using full-180-s $H_2$ windows and preceding-60-s Air windows. Undefined fractions remained missing, not zero. For each device and concentration, the two block-specific contrasts were combined by their median. Panel b reports across-device mean Spearman correlations with concentration for paired episode-rate change, $H_2$ multi-increment fraction and paired temporal excess. Its positive-device counts and exact two-sided sign-flip $P$ values use each device's median temporal-excess contrast across exposures, enumerating all 64 sign assignments. These sensitivity diagnostics did not establish an additional positive chemical timing effect beyond activity recruitment and were not inputs to the frozen classifier.

## Method S3.5 | Repeated hydrogen exposures after prolonged storage

The Pd network T15 was retested on 28 October 2026 at an 8-V source setting during one approximately 5.5-h session with 40 successive nominal 1% $H_2$ commands (Fig. 3a and fig. S12). Its paired T16 record used 12 V and remained a separate device series. T15 had been kept in an ordinary plastic box without special storage protection or treatment.

The frozen instrument-reported conductance was retained; agreement with measured $I/V$ was a rounding check, not a replacement reconstruction. The first increment was undefined. Continuous-grid differences required consecutive finite samples and $0 < \Delta t \leq 50$ ms. Each exposure was paired with its immediately preceding 60-s air interval. Full ON used the actual command interval, not a forced 180 s. Activity rates divided counts by the sum of valid adjacent durations selected by right endpoint. No smoothing, merging or polarity-based exclusion was applied. Late-60-s $H_2$ analysis used the same Air reference and remained a sensitivity rather than replacing full ON.

The 10-s activity fingerprint was anchored separately to each actual ON command and clipped at OFF. All observed bins and short unsampled tails remained; missing bins were not interpolated and exposure durations were not time-normalized. Display-bin valid times and counts summed to the frozen full-ON endpoints. The E36 waveform retained its existing continuous 10-s display grid. Early, middle, final and full-ON conductance responses used the same preceding-air reference. The actual E36 ON duration was 179.885 s, so the middle and final 60-s windows overlap by 0.115 s (fig. S13). Their median responses are not additive.

Other supplied cycling records retained T13/T14, T16 and T47/T48, their actual biases, gas warnings and negative or weak gains. Each device had one observed session; crossing midnight was not a new session or evidence of between-day retest persistence. They were not combined into one continuous T15 record or used to enlarge its independent-device denominator.

## Method S3.6 | CO-background switching experiments

Two simultaneously measured networks, T15 on channel A at 8 V and T26 on channel B at 5 V, underwent three fixed-order records on 31 October 2026: Air-1, CO co-exposure and Air-2. The same channel assignments were used throughout. Each record contained ten nominal 1% $H_2$ exposures after 600 s preflow, with approximately 180-s ON and 300-s OFF intervals. In the middle record, 100 sccm of a 1% $CO/N_2$ premix contributed to 5,000 sccm total flow, giving nominal 200 ppm CO and changing the carrier mixture by approximately 1.98% $N_2$ (Fig. 3b and fig. S14). The CO value is the nominal mixed-stream concentration, not the cylinder specification.

Primary differences used unsmoothed measured $I/V$ on the continuous grid, consecutive sample indices, finite endpoints and $0 < \Delta t \leq 50$ ms. Right-endpoint selection assigned counts and valid durations to half-open windows. The prevailing background’s final 60 s was paired with actual full ON, including CO in the middle block. Signed conductance response used window medians. All 60 device-exposure pairs were retained. Fixed thresholds 0.003, 0.007 and 0.010 $G_0$ and late-60-s ON were sensitivities. Telemetry timeouts did not automatically invalidate electrical samples. Different biases, the $N_2$ carrier and fixed sequence limit attribution to CO alone.

## Method S3.7 | Nitrogen-background switching experiments

Devices T15 (channel A) and T46 (channel B) were simultaneously measured at a constant bias of 5 V during sequential Air-1, $N_2$ and Air-2 stages (Fig. 3c and fig. S15). The blocks contained five, ten and five $H_2$ exposures. $N_2$ background identity followed the operator-confirmed supply change, although software retained a dry-air field name. RH and flow telemetry were retained, but manual carrier-change time and specimen composition were not independently measured (Fig. 3c and fig. S15).

Each full-ON rate and conductance median was paired with its immediately preceding 60-s background. Measured $I/V$ was differenced without smoothing, separately within each acquisition file, with the strict fixed detector and valid adjacent-duration denominator. The fixed initial Air-1 MAD6 reference was a separate sensitivity and was not recalibrated to maximize any block response. Early/late windows, negative or zero gains, and incomplete recovery were retained. Stage diamonds in the two-rate state plot are separate medians of background and $H_2$ rates; the median paired gain was calculated from per-exposure differences. Fixed order, voltage restarts, humidity, elapsed time and cumulative exposure were not separated causally.

## Method S3.8 | Humidity-dependent hydrogen response

Four devices, D03–D06, received nominal 6,245 ppm $H_2$ at three measured RH levels with two exposures per condition, giving 24 device-exposures in twelve paired runs (fig. S16). The condition order was dry–intermediate–moderate–moderate–intermediate–dry for D03/D04 and intermediate–moderate–dry–dry–moderate–intermediate for D05/D06. Dry and humid branches were redistributed at 5,000 sccm total nominal flow. Initial Air lasted 1,200 or 1,800 s; nominal ON/OFF were 600/1,200 s. Actual phase edges were retained, including one approximately 584-s ON interval.

Both activity phases used their final 60 s and 60-s denominators. The fixed 0.005 $G_0$ detector was primary, with 0.004 and 0.006 $G_0$ sensitivities. Verified biases were approximately 12, 12, 22 and 8 V for D03–D06. Late-ON RH medians were approximately 5.0–6.3%, 20.9–23.3% and 35.3–37.0%. Two exposure gains were combined within device and condition before four-device condition summaries. Individual exposures and sign counts remained descriptive repeats rather than independent-device tests.

# Method S4 | Electrical-state perturbations and extended experiments

## Method S4.1 | Electrical-state mapping and AIR-MAD6 activity analysis

The operating-point dataset retained all 70 records from 12 Pd networks, including initial and post-redeposition states (fig. S28a–c). Actual current, voltage, range, chronology, channel and status were retained. Conductance was recomputed from measured $I/V$. Finite current-limited $I/V$ described the actual operating point but was not treated as conductance at a requested voltage for a nonlinear network.

Fixed-bias samples required measured voltage within max(1% of the setting, 2 mV), finite readings and no unresolved fault. Combined-channel compliance flags were interpreted with both channels’ measured voltages. Invalid points received a ±100-ms guard, and the first 20 s after loading were excluded. Both endpoints had to be eligible, in the same gas phase and separated by $0 < \Delta t < 40$ ms. Gaps and phase boundaries were not bridged. Software near-limit warnings alone did not invalidate otherwise valid voltage and status.

AIR-MAD6 held the centre and robust increment scale from initial [20,300) s air fixed across the record. The centre was the median signed normalized increment; the scale was 1.4826 times its median absolute deviation (*6*). The detector counted increments whose absolute deviation from that centre exceeded six scales (fig. S27a). Air used the final 300 s before ON and $H_2$ the full exposure. Rates used accumulated retained time. Paired coverage required at least 80% of both windows and 60 valid reference seconds. Records lacking this coverage remained actual-point evidence with no accepted primary paired response (fig. S28a–c).

Reference warnings included late-air scale outside 0.5–2 times initial scale, initial scale above twice an iterative-clipping diagnostic, late-air occupancy above 0.2, missing calibration or insufficient paired coverage. The clipping diagnostic used at most eight five-scale iterations and did not replace the primary scale. Warnings were retained (fig. S27d). Four electrical-QC settings used 0.5%, 1% and 2% bias tolerances and 1% plus exclusion of all near-limit warnings, keeping detector calibration fixed.

The detection grid combined $k$ = 4, 5, 6 and 8 with initial Air references [20,300), [30,300), [60,300) and [20,180) s (fig. S27c). Response categories used a one-count tolerance, one divided by the shorter valid Air/ON duration. Synthetic recovery sampled 4,000 measured late-air increments with replacement per record, adding random-sign amplitudes of 0, 2, 4, 6, 8 and 12 reference scales, and separately 0.005 $G_0$ (seed 20260928). The plotted denominator contained initially subthreshold samples. This isolated sampled-increment test did not validate pulse width, measurement bandwidth or instrumental false-positive rate (fig. S27b).

## Method S4.2 | Redeposition and matched-bias comparisons

Candidate comparisons linked the same physical device before and after further cluster deposition at the same source-bias setting. Both records had to meet paired Air/ON coverage requirements. Current-range equality was a flag, not an eligibility rule. Fifteen of seventeen candidate comparisons qualified, across four networks (Fig. 5d). For each detector, the endpoint was post-redeposition $H_2$-minus-air recruitment minus its initial-record counterpart. Same-device comparisons at several biases were repeated observations, not additional independent devices. All eligible increases and decreases were retained; conductance was not used to select a universal connectivity curve.

## Method S4.3 | Current-range and detection-threshold sensitivity

All fifteen pairs were assessed under twenty frozen detector settings: sixteen record-specific reference-window/MAD-multiple combinations, fixed $|\Delta G_i| > 0.005\, G_0$, and three common pairwise amplitude cutoffs (fig. S29). The common cutoffs were the smaller, geometric mean or larger of the two original MAD6 thresholds. Each record retained its own initial-air increment centre for these three shared-cutoff tests. The absolute 0.005 $G_0$ rule was centred on zero. Valid samples and Air/ON windows were unchanged across rules.

Comparisons were stratified into seven unchanged-range and eight changed-range pairs. Sign used a $10^{-10}$-Hz numerical tolerance, not a significance threshold. Crossing occupancy was retained to identify near-saturation under a small absolute cutoff. Threshold-free sensitivity used the post-minus-initial change in $\log_2(H_2\ P_{99}/\text{Air}\ P_{99})$, with $P_{99}$ calculated over all valid absolute increments. The grouped summaries were descriptive. Neither a range change nor a detector-dependent sign reversal isolated an instrumental or deposition cause.

## Method S4.4 | Bidirectional *I–V* scans and transport-history analysis

Six networks underwent matched $H_2$ and sham runs, each comprising initial air, exposure and final-air stages. Every stage contained twelve −20→+20→−20 V cycles at 0.25-V increments, 321 points per cycle and 3,852 points per stage (fig. S30). Acquisition used 100-ms settling, NPLC = 1 and current autoranging, with 8–12 current-range transitions in each of the 36 device–run–stage series. The recorded voltage grid, not the metadata step value of 0.005 V, defined the scan. All eighteen dual-channel bundles retained that metadata discrepancy. Gas assignments followed stage-folder records because synchronized gas/flow logs were unavailable.

Conductance used measured $I/V$. Up/down branches were aligned on the common set-voltage grid from −20 to +19.75 V, excluding the single +20-V turning point and exact-zero-voltage sample. The finite neighbours bridged the zero omission for integration. Normalized absolute hysteresis was

$$H = \frac{\int_{V_{\min}}^{V_{\max}} |G_{\text{up}}(V) - G_{\text{down}}(V)| \, \mathrm{d}V}{\int_{V_{\min}}^{V_{\max}} \frac{|G_{\text{up}}| + |G_{\text{down}}|}{2} \, \mathrm{d}V}$$

Return-point residual compared final and initial conductance at −20 V, normalized by the absolute initial value. The late-stage descriptor was the median of cycles 7–12. The convergence criterion required the absolute difference between medians over cycles 7–9 and 10–12 to be no greater than 10% of the absolute cycles-7–12 median. Time-course displays normalized each series to its own late median and used a pointwise median/interquartile band, not a confidence interval.

Device chemical contrasts subtracted each run’s initial-Air metric before $H_2$-minus-sham comparison. Confidence intervals were calculated using 20,000 device-bootstrap resamples (seed 20260816), with exact two-sided Wilcoxon tests on nonzero device contrasts. Range-boundary exclusion, branch interpolation, exclusion of $|V| \leq 1$ V and current-based hysteresis remained sensitivities. The 36 series were repeated measurements of six independent networks.

## Method S4.5 | Matched $H_2$/sham conditioning-history experiments

Six Pd networks, D03–D08, received mirrored low- and high-bias histories ending at the same device-specific anchor. Landmarks were D03/D04: 5, 18 and 25 V; D05/D06: 5, 15 and 25 V; D07/D08: 5, 10 and 18 V, in low/anchor/high order. Conditioning lasted 420 s, followed by 900 s Air PRE, 600 s exposure and 1,200 s recovery at the anchor. Nominal $H_2$ was 6,245 ppm at 5,000 sccm. Both paths were repeated under matched sham, giving twenty-four device–path–gas records at nominal 25-ms sampling (fig. S31).

The prespecified endpoint used strict 0.005 $G_0$ crossings grouped when successive detections were separated by no more than 75 ms, with a 10-μs timestamp tolerance. This clustered-event catalogue was not replaced by MAD detection. Rates used the final 60 s of PRE and ON. Within each gas and path, exposure-minus-PRE rate change was calculated before the high-minus-low path contrast. The chemical-by-history interaction was

$$C_{\text{chem}} = C_{\text{H}_2} - C_{\text{sham}}, \quad C_g = \delta r_{g,\text{high}} - \delta r_{g,\text{low}}$$

$$\delta r_{g,p} = R_{\text{ON},g,p} - R_{\text{PRE},g,p}$$

Signed zero and negative values remained. The primary median interval used 100,000 percentile device-bootstrap draws (seed 20260815). An exact two-sided sign-flip test enumerated all 64 sign assignments and compared absolute medians with $10^{-12}$ tolerance. Supporting path-averaged $R_{\text{chem}}$ and $A_{\text{chem}}$ used the same $H_2$-minus-sham, exposure-minus-PRE contrast, averaging across paths; $A_{\text{chem}}$ used $P_{99}$ of all valid absolute increments. Their bootstrap seeds were 20260819 and 20260820 (fig. S32). Device resampling did not correct dependence from shared gas-delivery pairs.

The Air path imprint compared [1,61) s after reaching the anchor with the final 60 s of PRE. Absolute path contrasts were taken separately within gas assignment before averaging; signed contrasts were averaged separately. The former was not the absolute value of the latter. Original threshold/gap sensitivities were 0.004/0.005/0.006 $G_0$ and 50/75/100 ms. They did not redefine $C_{\text{chem}}$.

### Method S4.6 | $H_2$/$D_2$ isotope-substitution experiments

Four devices in two simultaneous pairs received H–D–D–H and D–H–H–D sequences in opposite orders, with 600-s exposures at nominally 6,245 ppm and 25-ms sampling (fig. S33). Separate $H_2$ and $D_2$ gas lines and the recorded cylinder/Gas Select declarations were retained. These declarations did not independently establish equal composition, metering accuracy or arrival kinetics at the specimen.

Rates used strict ungrouped 0.005 $G_0$ crossings over full ON and preceding 600-s air. Activity $J$ was the sum of detected absolute increments per valid second; detected-amplitude medians remained missing when support was insufficient. Sequence-specific $D_2$-minus-$H_2$ contrasts were calculated before device means. DH03 remained in quantitative summaries although absent from the illustrative trace panel. Signed conductance responses, actual OFF coverage and incomplete recovery were retained. Two final OFF endpoints were partial and were not treated as complete intervals. Absolute thresholds from 0.003 to 0.010 $G_0$ and crossings per valid interval assessed finite-sampling sensitivity. No group significance, equivalence or isolated isotope-kinetic claim was made.

### Method S4.7 | Pt nanocluster network extension

Exploratory Pt measurements comprised six acquisition-channel series in three paired gas-delivery runs. Reported labels P1-A/P1-B through P3-A/P3-B followed recorded channel and run identities. Legacy DPt01–DPt06 labels were analysis keys, not six independently verified physical devices. The nine-concentration series supplied 54 channel-exposures; other acquired records remained in the source archive rather than being pooled with this series (fig. S34).

The analyses retained preceding-air-corrected ungrouped crossing rates under fixed 0.005 $G_0$, locally calibrated MAD6 and fixed initial-air MAD6. Signed net conductance responses, initial-air-MAD6 occupancy and preceding-air drift were retained for every exposure. Initial-Air calibration was not updated to maximize a response. Environmental comparisons used final-60-s ON minus preceding final-60-s Air medians. Shared channel duplicates were collapsed to 27 run-exposure environmental rows after verifying agreement of the underlying records. Activity modulation was associated with $H_2$ exposure, although the absence of matched sham exposures prevents contributions from concurrent humidity and temperature changes from being excluded.

Pt nanocluster networks were prepared from a Pt target with purity greater than 99.99%. The Ar pressure in the condensation chamber was 120 Pa, measured with a diaphragm pressure gauge. Sputtering was operated at a constant current of 25 mA, with a discharge voltage of 330 V and a power of approximately 8 W. The film-thickness monitor indicated a deposition rate of 1.6 Å $s^{-1}$.

## Method S5 | Digital acquisition and chemical-information decoding

### Method S5.1 | Electrical readout and ADS1220 calibration

The Pd network and a physical sensing resistor were connected in series. An ADS1220 measured the resistor voltage, while source-measure-unit (SMU) records provided the calibration reference (Fig. 4a and fig. S17). The nominal ADS1220 configuration was 175 samples $s^{-1}$; this was not the sampling frequency of the synchronized analysis grid. For each run, a linear fit of ADC voltage against SMU current estimated an effective calibration resistance and voltage offset, excluding the first 2 s. Recorded calibration acceptance and $R^2 \geq 0.995$ were required. Current and network conductance were reconstructed as

$$I_{\mathrm{ADC}} = \frac{V_{\mathrm{ADC}} - V_{\mathrm{offset,run}}}{R_{\mathrm{effective,run}}}$$

$$V_{\mathrm{device}} = V_{\mathrm{source}} - I_{\mathrm{ADC}} R_{\mathrm{physical}}, \quad G_{\mathrm{ADC}} = \frac{I_{\mathrm{ADC}}}{V_{\mathrm{device}}}$$

The fitted effective resistance was distinct from the independently specified physical series resistance used to calculate the voltage drop. SMU conductance used its measured terminal voltage corrected by the same physical resistor drop. Run-specific calibration coefficients were retained. For R1–R3 of the same device, sensing resistor and bias setting, the range of effective resistances divided by their median was required to be no greater than 5%. A nominal source voltage was not substituted for the actual network voltage. The ESP32 branch in Fig. 4a represents a deployment target; classification and alarm inference were performed offline.

## Method S5.2 | Signal synchronization and paired sampling

Hardware digital edges aligned the ADC and SMU clocks using an affine time transformation. At least six matching edges and a root-mean-square timing residual no greater than 2,000 μs were required. Computer receipt time was not used as the acquisition clock. Actual buffered SMU timestamps, nominally 25 ms apart, supplied the reference points. Bin boundaries lay halfway between successive reference points; the first and last boundaries extended by half the adjacent interval. Mapped native ADC samples were assigned to left-closed, right-open bins separately for each channel. The arithmetic mean of the shunt-voltage samples in each bin was used before calibration and conductance reconstruction. Empty bins retained NaN values and the NO_ADC_IN_BIN fault flag without interpolation or forward filling. The paired table retained each SMU timestamp and its original voltage, current and sample index without interpolation. For causal analysis, an ADC aggregate became available only at its right bin boundary. Native ADC conversion rate, paired-bin rate and dual-channel instrument throughput were reported separately.

For the SMU–ADC comparison, signed increments were differences between consecutive common-valid paired bins within each continuous protocol segment. Each chain used its own initial-Air increment centre and MAD scale. At $k = 6$, detections were matched chronologically within a common-valid phase segment: the earlier unmatched detection was advanced until the timestamps differed by no more than 0, 25 or 50 ms, then both detections were consumed. Matching ignored increment sign. $F_1 = 2M/(N_{\mathrm{SMU}} + N_{\mathrm{ADC}})$, where $M$ is matched count; an empty combined catalogue remained undefined. Circular controls shifted ADC detections by 1, 2 or 5 s modulo each continuous same-step segment of at least 800 paired samples and repeated matching at 25 ms. Pearson $r$ used finite paired signed increments. For window features, $\mathrm{CCC} = 2\mathrm{cov}(x,y)/[\mathrm{var}(x) + \mathrm{var}(y) + (\mathrm{mean}(x) - \mathrm{mean}(y))^2]$, with population variances and covariance; zero denominators remained undefined. The same feature extractor and each chain's own reference supplied the frozen multithreshold decoder. Decision agreement was the fraction of common eligible windows with identical predictions at score 0.5 (fig. S18).

The bridge comparison used the first Stage pair, T73/T74, across R1–R3. It checked native readings, bin aggregation and timestamp alignment without an additional lag fit or smoothing beyond bin averaging. The paired time traces are shown in fig. S17; agreement in increments, window features and decoder decisions is shown in fig. S18. ADC inputs were not replaced with SMU values. The historical source audit reproduced all 23 unique features for 28,424 development windows. Subsequent reconstruction from the original T65/T66 R1 signals verified another 836 windows, bringing numerical coverage to 29,260 of 30,066 training windows. All four frozen classifiers were fitted using the original 30,066-window cache, which included the 1,642 T65/T66 R1–R2 windows listed in Table S3.

The original R1 and R2 acquisition directories lacked the contemporaneous paired outputs. Both raw ADC and SMU records and the synchronization logs remained available. Rebuilding R1 with the strict pairing pipeline reproduced 418 windows per device, with matching labels and all 23 features within the existing tolerances. The strict R2 pairing stopped at an ADC sample-index discontinuity. Each channel contains 198 empty ADC bins, leaving 806 R2 windows outside verified raw-to-feature coverage. The original training cache and historical acquisition status are retained. The data and analysis code for this study will be deposited in Zenodo (https://doi.org/10.5281/zenodo.25079120).

**Table S3 | Source verification for the 1,642 T65/T66 R1–R2 frozen-cache windows.**

| Device | Run | Frozen cache windows | Source-reproduced windows | Outside source coverage | Reason |
| --- | --- | --- | --- | --- | --- |
| T65 | R1 | 418 | 418 | 0 | *R* |
| T66 | R1 | 418 | 418 | 0 | *R* |
| T65 | R2 | 403 | 0 | 403 | *P* + *G* |
| T66 | R2 | 403 | 0 | 403 | *P* + *G* |
| **Total** | | **1,642** | **836** | **806** | |

R1 is experiment_20261004_173148 and R2 is experiment_20261004_185736. R denotes numerical reconstruction from original signals with strict pairing. P denotes missing original-directory paired products. G denotes native ADC gaps and use of historical local-gap exclusions. Every window in this table was used when fitting the four frozen classifiers. Counts refer to 10 s windows.

## Method S5.3 | Initial-air reference, gas programme and MAD thresholds

Each device/run supplied a fixed initial-Air reference from [2,302) s, requiring at least 98% valid coverage. The reference provided the median conductance, median increment and normal-consistent scaled median absolute deviation (MAD) (*6*). Dimensionless increments and their crossing rules were

$$\delta g_i = \frac{\Delta G_i}{G_0}, \quad m_{\mathrm{Air}} = \mathrm{median}(\delta g_{\mathrm{Air}})$$

$$s_{\mathrm{MAD}} = 1.4826\,\mathrm{median}(|\delta g_{\mathrm{Air}} - m_{\mathrm{Air}}|), \quad |\delta g_i - m_{\mathrm{Air}}| > k\,s_{\mathrm{MAD}}$$

Both samples of an increment had to be eligible, with a separation no greater than 37.5 ms. MAD4, MAD6 and MAD8 denote $k = 4$, 6 and 8. Signs of positive and negative crossings followed the original signed increment, not its centred residual. Centres and scales were not updated during $H_2$ exposure or recovery. A new eligible initial-Air reference on a new run was part of the fixed preprocessing rule, not a refit of the classifier. These normalized thresholds differed from the absolute 0.005 $G_0$ definition in Methods S2 and S3.

Each run lasted 5,100 s and began with 900 s Air. R1 used nominal $H_2$ setpoints 5,000, 10,000 and 20,000 ppm; R2 used 10,000, 20,000 and 5,000 ppm; R3 used 20,000, 5,000 and 10,000 ppm. Each setpoint comprised a 180-s transition and 420-s hold. The first two recoveries lasted 600 s and the final recovery 1,200 s. Total flow was 5,000 sccm. Programme-defined initial Air and recovery were class 0; stable nonzero-$H_2$ holds were class 1. Transition steps and a 3-s label guard were excluded from model fitting and classification. Labels described gas commands rather than independently measured gas arrival or complete specimen recovery.

## Method S5.4 | Dynamic-signal feature representations

Four representations were evaluated on identical eligible windows (Fig. 4c–e). Analogue conductance plus history contained eleven columns: current-10-s mean conductance, relative mean change, normalized slope, normalized population standard deviation and normalized half-window median drift; past-60-s normalized mean, slope and population standard deviation; and current-10-s minus past-60-s mean, standard-deviation and median differences. Normalizations followed the fixed initial-Air conductance reference. The past-60-s interval included the current 10-s interval.

Continuous increments supplied five summaries: mean, median, 90th and 99th percentiles of absolute increments and population standard deviation of signed increments. Single-threshold activity supplied four quantities: MAD6 total, positive and negative counts divided by 10 s, and sign balance $(N_+ - N_-)/(N_+ + N_-)$, defined as zero when the denominator was zero. Multithreshold activity added total MAD4, MAD6 and MAD8 rates to those four columns. Its seven input positions therefore contained six unique quantities, including an exact duplicate of total MAD6 rate. This duplication was retained in the frozen model. Threshold counts were nested, not independent observables. Interval, burst, autocorrelation and additional amplitude features were not introduced into the primary classifiers.

The development-only increment-magnitude sensitivity in fig. S19b added two columns to the seven-input multithreshold representation: the median and 90th percentile of absolute signed increments passing the MAD6 detector in each 10-s window. Positive and negative detections were combined; these are increment magnitudes in $G_0$, not grouped-episode amplitudes or resolved microscopic spike heights. No division by an Air amplitude was applied to these two columns. Windows without detected increments had missing values. Within each training fold, median imputation with missingness indicators and retained all-empty columns preceded sample-weighted standardization and L2 logistic regression. The same 24-device, 12-pair, three-batch development cache and grouped nested $C$-selection procedure were used for whole-pair and whole-batch outer validation. This sensitivity did not replace the frozen seven-input model; duplicate-input removal in fig. S19c remained a separate comparison.

A separate post-Final-test development-only sensitivity removed the duplicate input and repeated the original $C$-selection procedure under whole-pair and whole-batch outer folds. It used the original 30,066-window cache and 24-device development population, giving fifteen outer fits per representation and thirty fits in total. Stage and Final data were not fitted in this sensitivity. It assessed the effect of a repeated input under L2 regularization rather than replacing the frozen seven-input classifier (fig. S19).

## Method S5.5 | Causal windows and technical eligibility

Classification used left-closed, right-open 10-s windows with a 10-s stride; the first candidate endpoint was 320 s. Each window required an eligible 60-s context, including the current window, containing at least 2,352 samples. Context qualification assessed signal integrity rather than requiring a single gas label over the whole history. No future sample, centred smoothing or completed future event entered a feature. All four representations shared the same window mask.

Fault masks covered missing samples, recorded ADC/SMU errors, ADC full-scale clipping, invalid conductance and source-voltage deviations greater than the larger of 1% or 0.01 V. Two-second guards surrounded electrical loading and withdrawal. The numerical current-fault rule was $|I_{\mathrm{SMU}}| \geq 0.100$ A, distinct from recorded channel hardware compliance. After model freezing and after Stage acquisition had begun, the authors amended the technical cutoff from 0.010 to 0.100 A on 10 October 2026. The reason was to align the analysis limit with the authorized instrument current ceiling and retain technically valid higher-current recordings. The authors had visually inspected some Stage traces. The amendment record predates documented Stage classifier scoring and the available Final scoring records. The formal eight-pair Final results were opened on 15 October 2026. Feature definitions and fitted models remained fixed. The current evaluation configuration is retained separately from the unchanged historical files, and sensitivity to the cutoff is reported in Table S5. Software warnings at 98% of a configured limit were retained as warnings and did not independently exclude samples. Unrecorded compliance status was not interpreted as confirmed absence of limiting. A fault censored the affected window and required history. Low, zero, negative or non-monotonic activity responses were not exclusion criteria, and signal faults were not converted into valid zero activity by imputation. The historical T65/T66 R2 recovery recorded formal acquisition HOLD before model freezing. Locally eligible windows entered the development cache under the implemented window-level rule. None of the 806 retained windows intersected an empty or gap-flagged bin in its preceding 60 s in the recovered product. The records inspected do not establish explicit authorization to override a formal run-level PASS requirement for R2.

## Method S5.6 | Decoder development and grouped validation

Development comprised 24 devices in twelve acquisition pairs from B2026_03, B2026_04 and B2026_06. Previously examined legacy-domain records remained separate historical diagnostics. Device, pair and batch identities, bias, commanded concentration, phase and elapsed programme time were not model inputs. Binary L2-regularized logistic regression used the lbfgs solver, a maximum of 5,000 iterations and random seed 42 in the archived Python/scikit-learn environment (*7*). The candidate inverse-regularization strengths were $C = 0.1$, 1 and 10. Three-fold inner grouped validation kept whole acquisition pairs together. Selection maximized batch-equal device balanced accuracy at score threshold 0.5, preferring the smaller $C$ for a numerical tie.

Median imputation, missingness indicators and weighted standardization were fitted within each training partition. Training weights were proportional to

$$w_{d,c} \propto \frac{1}{B \, D_b \, K \, n_{d,c}}$$

Here $B$ is the number of training batches, $D_b$ the number of devices in batch $b$, $K$ the number of classes and $n_{d,c}$ the number of eligible windows of device $d$ in class c. Weights were normalized to mean one. Outer leave-one-pair-out and leave-one-batch-out evaluations were development diagnostics. They were not independent confirmation after model selection. The final development fits selected $C = 0.1$, 10, 1 and 10 for analogue plus history, continuous increments, single-threshold activity and multithreshold activity, respectively.

## Method S5.7 | Frozen evaluation, classification metrics and validation history

Frozen exports specified feature order, imputation, scaling, coefficients, intercept and class order. Scores of at least 0.5 predicted $H_2$; confidence rejection and evaluation-specific recalibration were not used. Stage comprised five pairs and ten devices in B2026_07. Final comprised eight pairs and sixteen devices in three batches excluded from development: T22/T23, T24/T25 and T26/T27 in B2026_02; T54/T55 and T56/T57 in B2026_05; and T85/T86, T87/T88 and T89/T90 in B2026_08. Each included pair supplied R1–R3 for both channels. Fabrication identities follow the device registry; original acquisition identifiers are preserved. The source-data cohort manifest documents analysed membership, earlier candidates and the initial test allocation.

The Stage registration listed four primary pairs and a reserve pair, T83/T84, before testing. The reserve was acquired in the same Stage campaign, not added in response to T79 performance. Intermediate classification results were inspected during Stage acquisition, but features, parameters and the classification boundary remained frozen. Both the four-primary-pair and complete five-pair results were retained in Table S4. The complete Stage cohort was not described as an originally preregistered five-pair primary test. Final results were evaluated with the same frozen models and did not enter model development or retuning.

**Table S4 | Original four-pair, prelisted reserve-pair and complete five-pair Stage results.**

| Stage cohort | Representation | Pairs / devices | Eligible windows | Balanced accuracy (%) | AUROC |
| --- | --- | --- | --- | --- | --- |
| Original four pairs | Analogue + history | 4 / 8 | 10,032 | 72.76 | 0.9022 |
| Original four pairs | Continuous increments | 4 / 8 | 10,032 | 87.83 | 0.9515 |
| Original four pairs | Single threshold | 4 / 8 | 10,032 | 88.88 | 0.9616 |
| Original four pairs | Multithreshold | 4 / 8 | 10,032 | 91.20 | 0.9645 |
| Prelisted reserve pair | Analogue + history | 1 / 2 | 2,508 | 80.11 | 0.9144 |
| Prelisted reserve pair | Continuous increments | 1 / 2 | 2,508 | 95.31 | 0.9998 |
| Prelisted reserve pair | Single threshold | 1 / 2 | 2,508 | 97.33 | 0.9996 |
| Prelisted reserve pair | Multithreshold | 1 / 2 | 2,508 | 98.79 | 0.9999 |
| All five measured pairs | Analogue + history | 5 / 10 | 12,540 | 74.23 | 0.9046 |
| All five measured pairs | Continuous increments | 5 / 10 | 12,540 | 89.32 | 0.9612 |
| All five measured pairs | Single threshold | 5 / 10 | 12,540 | 90.57 | 0.9692 |
| All five measured pairs | Multithreshold | 5 / 10 | 12,540 | 92.72 | 0.9716 |

All cohorts belong to B2026_07 and use the same frozen classifiers and eligible-window rules. The reserve pair was T83/T84, listed before testing and measured during the same Stage campaign. Metrics are averaged within devices, pairs and the observed batch; windows are repeated observations. AUROC, area under the receiver operating characteristic curve. Balanced accuracy is shown to two decimal places and AUROC to four. Full unrounded values, including sensitivity and specificity, are retained in the accompanying frozen source table. The complete five-pair cohort is not described as an originally preregistered five-pair primary cohort (Supplementary Method S5.7).

Each evaluated device contributed 1,254 eligible windows: 885 Air and 369 $H_2$, with 123 $H_2$ windows per setpoint. Thus Stage and Final contained 12,540 and 20,064 windows per classifier. Technical omissions were recorded separately, not counted as correct predictions or zero activity. Balanced accuracy was

$$\mathrm{BA} = \frac{1}{2} \left[ \frac{\mathrm{TP}}{\mathrm{TP} + \mathrm{FN}} + \frac{\mathrm{TN}}{\mathrm{TN} + \mathrm{FP}} \right]$$

Metrics were calculated per device, averaged within pair, within observed batch and equally across batches. AUROC used raw scores and tied ranks and was aggregated over devices through the same hierarchy rather than from pooled scores. The primary representation contrast was within-device multithreshold-minus-analogue-plus-history balanced accuracy. Descriptive 95% intervals used 2,000 resamples of complete pairs within each fixed observed batch, seed 20261009, without model refitting. These intervals were conditional on observed batches and fixed predictions and did not include between-population-batch or model-selection uncertainty (figs. S20 and S21).

Confusion matrices pooled windows and normalized within true class; pooled counts were not substituted for macro balanced accuracy. Setpoint-specific $H_2$ recall and initial/recovery-Air specificity were retained. Historical four-concentration and operational-phase tasks used different populations and chance levels, 25% and 33.3%, respectively. Time-only controls assessed gas-programme information. They did not augment the independent binary test population (fig. S23). Illustrative classification timelines used saved causal window endpoints, leaving ineligible intervals blank rather than interpolated (fig. S22).

Retrospective sensitivity applied both current cutoffs without changing any other feature, label or classifier rule (Table S5). No guarded Development SMU point lay between 10 and 100 mA, so the current masks for all 30,066 frozen training-cache windows were unchanged. The original current-cutoff comparison used the historical source-coverage count of 28,424 windows. The subsequent R1 raw-source reconstruction is described in Supplementary Method S5.2. At 10 mA, T76 and T80 in Stage and T89 in Final had no eligible windows; Table S5 reports the remaining coverage. Predictions agreed on every window retained by both QC rules. The 100-mA replay exactly reproduced all 104 saved device-by-classifier confusion tables. No model was refitted, and this post hoc sensitivity was not a new independent blind test.

**Table S5 | Current-QC sensitivity of frozen classification performance and evaluation coverage.**

| Cohort | QC limit (mA) | Devices with windows | Eligible windows | Analogue + history BA (%) | Continuous increments BA (%) | Single-threshold BA (%) | Multithreshold BA (%) |
| --- | --- | --- | --- | --- | --- | --- | --- |
| Stage | 10 | 8 | 9,157 | 74.94 | 85.45 | 86.16 | 88.26 |
| **Stage** | **100** | **10** | **12,540** | **74.23** | **89.32** | **90.57** | **92.72** |
| Final | 10 | 15 | 18,810 | 80.62 | 90.60 | 92.37 | 94.23 |
| **Final** | **100** | **16** | **20,064** | **78.46** | **88.01** | **92.35** | **94.17** |

Balanced accuracy (BA) follows the device, pair and batch averaging in Method S5.7. The 100-mA rows are the reported primary analyses. The 10-mA rows have different coverage, so differences between rows are not paired performance changes in a fixed population. Devices with no eligible windows are unavailable, not assigned zero accuracy or counted as correct. All eligible windows are retained; model coefficients, preprocessing, feature definitions and the 0.5 classification boundary remain fixed. The complete record-level raw-current and window counts are provided with the QC sensitivity source data.

### Training-record exclusion sensitivity

The four frozen classifiers were fitted on 30,066 development windows, including 1,642 from the T65/T66 R1 and R2 recordings. Verification from original acquisition files to the frozen features remained incomplete for these windows. We evaluated the original frozen models (M0) and refitted each classifier after excluding R2 (M1), R1 and R2 (M2), or all records from T65/T66 (M3). Exclusions used archived device, run and window identifiers. The retained sets comprised 29,260, 28,424 and 27,588 windows, respectively.

The refits used the original feature sets, fitting procedure, selected regularization strength and fixed 0.5

decision threshold. Imputation, scaling and training weights were recalculated on the retained data. Initial-air references, eligible windows and labels in the original Stage and Final sets were held fixed. Balanced accuracy was averaged within pairs, then within batches, and finally across batches with equal weights. Conditional 95% intervals used 2,000 whole-pair bootstrap draws within the observed batches, with differences paired across scenarios. No statistical equivalence margin was specified. This post hoc analysis used already unblinded evaluation sets. It does not provide new independent validation or resolve the original provenance limitation.

Excluding both affected recordings (M2) changed Final multithreshold balanced accuracy from 94.1671% to 94.1658% (−0.00125 percentage points, conditional 95% interval −0.0163 to +0.0126). Its advantage over analogue conductance with history was 15.70 percentage points (12.00 to 20.10). The representations retained their original ranking in Stage and Final across all three exclusions. The largest device-level continuous-increment decrease was 0.81 percentage points for Final device T57 after removing the entire pair (M3).

**Table S6 | Decoder performance after exclusion of development records.**

| Cohort | Representation | Fit | Train n | BA, % (95% CI) | Δ vs M0, pp (95% CI) | Agreement, % |
| --- | --- | --- | --- | --- | --- | --- |
| Stage | Analogue + history | M0 | 30,066 | 74.23 (61.86 to 84.94) | +0.000 (+0.000 to +0.000) | 100.000 |
| Stage | Analogue + history | M1 | 29,260 | 74.22 (61.82 to 84.98) | -0.012 (-0.134 to +0.075) | 99.872 |
| Stage | Analogue + history | M2 | 28,424 | 74.32 (61.98 to 85.00) | +0.093 (-0.059 to +0.244) | 99.737 |
| Stage | Analogue + history | M3 | 27,588 | 74.48 (62.12 to 84.89) | +0.247 (-0.093 to +0.840) | 99.211 |
| Stage | Continuous increments | M0 | 30,066 | 89.32 (79.46 to 96.65) | +0.000 (+0.000 to +0.000) | 100.000 |
| Stage | Continuous increments | M1 | 29,260 | 89.80 (80.09 to 96.78) | +0.481 (+0.128 to +0.893) | 99.059 |
| Stage | Continuous increments | M2 | 28,424 | 89.77 (80.17 to 96.79) | +0.452 (+0.142 to +0.762) | 99.155 |

| Cohort | Representation | Fit | Train n | BA, % (95% CI) | Δ vs M0, pp (95% CI) | Agreement, % |
|---|---|---|---|---|---|---|
| Stage | Continuous increments | M3 | 27,588 | 90.15 (80.62 to 96.98) | +0.831 (+0.249 to +1.328) | 98.612 |
| Stage | Single threshold | M0 | 30,066 | 90.57 (81.58 to 97.58) | +0.000 (+0.000 to +0.000) | 100.000 |
| Stage | Single threshold | M1 | 29,260 | 90.62 (81.62 to 97.59) | +0.049 (+0.003 to +0.113) | 99.904 |
| Stage | Single threshold | M2 | 28,424 | 90.62 (81.62 to 97.59) | +0.049 (+0.003 to +0.113) | 99.904 |
| Stage | Single threshold | M3 | 27,588 | 90.61 (81.63 to 97.58) | +0.040 (+0.006 to +0.079) | 99.944 |
| Stage | Multiple thresholds | M0 | 30,066 | 92.72 (83.54 to 98.53) | +0.000 (+0.000 to +0.000) | 100.000 |
| Stage | Multiple thresholds | M1 | 29,260 | 92.73 (83.56 to 98.53) | +0.011 (+0.000 to +0.023) | 99.984 |
| Stage | Multiple thresholds | M2 | 28,424 | 92.72 (83.54 to 98.55) | +0.006 (+0.000 to +0.017) | 99.992 |
| Stage | Multiple thresholds | M3 | 27,588 | 92.72 (83.57 to 98.52) | +0.005 (-0.028 to +0.043) | 99.920 |
| Final | Analogue + history | M0 | 30,066 | 78.46 (75.42 to 81.58) | +0.000 (+0.000 to +0.000) | 100.000 |
| Final | Analogue + history | M1 | 29,260 | 78.40 (75.28 to 81.53) | -0.058 (-0.142 to +0.026) | 99.741 |
| Final | Analogue + history | M2 | 28,424 | 78.46 (75.46 to 81.57) | +0.001 (-0.056 to +0.058) | 99.756 |
| Final | Analogue + history | M3 | 27,588 | 78.40 (75.37 to 81.47) | -0.063 (-0.175 to +0.050) | 99.611 |
| Final | Continuous increments | M0 | 30,066 | 88.01 (83.82 to 92.02) | +0.000 (+0.000 to +0.000) | 100.000 |

| Cohort | Representation | Fit | Train n | BA, % (95% CI) | Δ vs M0, pp (95% CI) | Agreement, % |
|---|---|---|---|---|---|---|
| Final | Continuous increments | M1 | 29,260 | 88.16 (84.14 to 91.88) | +0.151 (-0.121 to +0.421) | 99.502 |
| Final | Continuous increments | M2 | 28,424 | 88.14 (84.11 to 91.90) | +0.132 (-0.111 to +0.367) | 99.546 |
| Final | Continuous increments | M3 | 27,588 | 88.29 (84.36 to 91.97) | +0.279 (-0.169 to +0.726) | 99.357 |
| Final | Single threshold | M0 | 30,066 | 92.35 (88.95 to 95.56) | +0.000 (+0.000 to +0.000) | 100.000 |
| Final | Single threshold | M1 | 29,260 | 92.40 (89.00 to 95.61) | +0.046 (+0.025 to +0.066) | 99.940 |
| Final | Single threshold | M2 | 28,424 | 92.39 (89.00 to 95.61) | +0.038 (+0.010 to +0.066) | 99.935 |
| Final | Single threshold | M3 | 27,588 | 92.39 (88.99 to 95.60) | +0.036 (+0.016 to +0.053) | 99.955 |
| Final | Multiple thresholds | M0 | 30,066 | 94.17 (91.16 to 96.68) | +0.000 (+0.000 to +0.000) | 100.000 |
| Final | Multiple thresholds | M1 | 29,260 | 94.19 (91.19 to 96.72) | +0.021 (+0.003 to +0.038) | 99.970 |
| Final | Multiple thresholds | M2 | 28,424 | 94.17 (91.15 to 96.70) | -0.001 (-0.016 to +0.013) | 99.975 |
| Final | Multiple thresholds | M3 | 27,588 | 94.16 (91.13 to 96.69) | -0.010 (-0.038 to +0.017) | 99.925 |

The table gives the development window count, balanced accuracy, paired difference from the corresponding M0 model and percentage of evaluation windows with identical predicted labels. The 100 mA evaluation windows are the same across training scenarios within each cohort. Intervals are conditional 95% whole-pair bootstrap intervals based on the observed batches and fitted models. Label agreement is calculated over eligible windows. BA, balanced accuracy. pp, percentage points.

## Method S5.8 | Post-Final-test multithreshold activity comparison

The descriptive analysis in Fig. 4b used all ten Stage and sixteen Final devices, thirteen pairs and four fabrication batches. It was specified after the Final blind-test evaluation and did not select devices, features, thresholds or models. Only eligible initial-Air and stable-$H_2$ windows were used; recovery was not combined with initial Air. These initial-Air windows began at 310 s or later, outside the [2,302)-s reference interval. Saved 10-s rates were converted to integer counts and pooled across R1–R3 within each device and condition. Rates and conditional crossing fractions were

$$R_{d,c,k} = \frac{N_{d,c,k}}{T_{d,c}}, \quad Q_{d,c,8|4} = \frac{N_{d,c,8}}{N_{d,c,4}}$$

The ratio was undefined when $N_4$ was zero, rather than imputed as zero; all 52 device-condition denominators were positive. It was calculated from condition-pooled counts, not by averaging window ratios or selecting positive-activity windows. Device values were averaged within acquisition pair, within batch and equally across the four batches. $H_2$ setpoints were pooled for a binary-condition comparison, not fitted as a concentration calibration. No new independent-window significance test was performed. Nested threshold counts and the approximately 40-Hz counting ceiling limited interpretation as microscopic amplitude coding or a uniquely identified change of distribution shape.

## Method S5.9 | Retrospective alarm cohorts and model construction

Alarm analysis was a separate retrospective evaluation of fixed models on the Stage and Final records (Fig. 4f–h and fig. S24). Development used eighteen physical devices in nine complete pairs at a 5-V source setting: T41/T42, T44/T45, T46/T47 and T48/T49 in B2026_04; and T63/T64, T65/T66, T67/T68, T69/T70 and T71/T72 in B2026_06. This was the 5-V-eligible subset of the 24-device classification development cohort, not an independent additional cohort. T34/T35, T38/T39 and T61/T62 at 8 V were ineligible for this fixed operating domain. Stage and Final supplied 90 and 144 device-exposures, respectively. Repeated exposures were nested within devices and shared gas-delivery pairs.

All alarm models used the same reconstructed ADC conductance, initial-Air reference and technical mask specified above. Eligible references additionally required positive finite conductance, scaled MAD and continuous-summary denominators. Causal features used $[t - 10,t)$ s and a valid past-60-s context. Inference began at 320 s and updated every 1 s. Models were trained on 22,218 stable-label development windows at non-overlapping 10-s endpoints, with the same programme labels and 3-s label guards used for classification. Training stride and alarm-update stride were therefore different.

Six models, M0–M5, were retained. M0 used relative current-window median conductance $r$, $|r|$ and $\log_{10}(G_{\mathrm{Air}}/G_0)$. M1 added the current-window ordinary-least-squares conductance slope divided by $G_{\mathrm{Air}}$ and the current-10-s minus past-60-s mean conductance divided by $G_{\mathrm{Air}}$. M2 used the five continuous-increment summaries of Method S5.4, each transformed as log[1 + current summary/its fixed initial-Air summary]. M3 used the four single-threshold MAD6 features. M4 combined all five M1 features with all four M3 features. M5 used the seven saved multithreshold input positions, including the duplicate MAD6 total rate. Thus M4 was a conductance-plus-single-threshold model, not the multithreshold classifier of Fig. 4c–e.

Every alarm model used weighted standardization and L2 logistic regression with $C = 1$, lbfgs, a maximum of 5,000 iterations and seed 20261024. Inverse-count batch/device/class weights had mean one. Nine whole-pair leave-one-pair-out folds were development diagnostics. The six final models were fitted on the eighteen development devices and remained fixed for Stage and Final. No concentration, phase, programme clock, future sample or per-exposure reference update was added.

## Method S5.10 | Fixed alarm thresholds and continuous alarm state

For each model, candidate thresholds were 401 equally spaced quantiles of development initial-Air scores plus the next floating-point value above the maximum; duplicate candidates were removed. The lowest threshold meeting both observed initial-Air limits was retained: no more than six new starts per device-hour and no more than 5% time in alarm. Available monitoring time had to support at least three permitted expected starts, $6T_{\text{device-hours}} \geq 3$. $H_2$ detection rates and Stage/Final outcomes did not select alarm thresholds. The fixed score thresholds were M0, 0.6584; M1, 0.6661; M2, 0.1546; M3, 0.3518; M4, 0.6564; and M5, 0.2095. Full-precision thresholds are provided in the frozen model files.

The alarm state began inactive after calibration at each separate acquisition. Two consecutive finite updates at or above threshold started an alarm. An active alarm persisted for at least 30 s. Five consecutive finite updates below threshold released it only after the minimum hold; low-score counting could accumulate during that hold. An invalid score cleared high/low counters but did not clear an active alarm. A new start required prior release. Gas commands did not reset, rearm or otherwise alter the state. Technical faults suppressed the same required histories for every model. Thresholds and model exports were frozen before saved Stage/Final alarm evaluation. This lock did not convert retrospective reuse of the records into prospective online validation.

## Method S5.11 | Detection deadlines, alarm burden and reporting

Alarm state immediately before each $H_2$ command defined pre-existing alarm status. Such an exposure remained an unsuccessful new detection in the primary analysis even if a later alarm transition occurred; later transitions were stored separately. Otherwise latency was the first valid new-alarm start minus command time. Missing detections retained missing latency and were not assigned 180 s. Cumulative detection at 30, 60, 120 and 180 s used all complete exposures, including pre-existing alarms and misses. End-of-exposure detection used the actual commanded ON interval. The saved restricted-undetected-time summary at 180 s was the complementary area of the cumulative detection curve, not an intrinsic response time or a latency assigned to failures.

Alarm states were piecewise constant between prediction endpoints and clipped to actual phase boundaries. Initial-Air monitoring began at 320 s, after reference calibration. New-alarm rate was starts within the region divided by valid device-hours. Alarm occupancy was held active duration divided by monitoring duration, including state held during invalid updates; invalid duration was separately retained. An alarm already active on entry to a region was not a new start there. Recovery 0–180 s after OFF and subsequent recovery were reported separately from initial Air. Zero commanded $H_2$ did not establish complete chemical clearance. The six-start/5% limits applied to initial-Air cohort summaries rather than to every individual device or recovery interval.

All M0–M5 results, denominators, pre-existing fractions and recovery analyses were retained in fig. S24. Common limits did not imply equal realized false-alarm rates at different fixed operating points. No independent-exposure significance test, gas-arrival latency, prospective alarm validation, concentration estimation or on-board inference was inferred from these records. Continuous-increment M2 results did not depend on assigning a thresholded event to every increment.

# Method S6 | Structural characterization and network modelling

## Method S6.1 | Ex situ HAADF-STEM and specimen preparation

Separately prepared microscopy specimens were imaged using high-angle annular dark-field scanning transmission electron microscopy (HAADF-STEM) on a Thermo Fisher Scientific Spectra 300 at 300 kV. Pd nanoclusters were deposited onto microscopy supports under the recorded preparation conditions. Low- and high-magnification fields described network morphology at different scales (fig. S3). These supports were not the PCB electrical devices, and a projected microscopy region did not independently identify the junctions carrying current in a particular measured device. Microscopy specimen identity, magnification, crop and coordinate provenance were retained separately from electrical-device identity.

## Method S6.2 | In situ TEM under hydrogen exposure

In situ observations were performed with a spherical-aberration-corrected FEI Titan environmental transmission electron microscope (ETEM) operated at 300 kV. A silicon nitride (SiN) membrane chip was mounted in a microelectromechanical systems (MEMS) heating holder from DENSsolutions. The MEMS heater remained off throughout the before–during–after imaging sequence. A differential pumping system controlled the gas environment around the specimen. The same Pd nanocluster field was imaged before $H_2$ introduction (H--0192), during exposure at approximately 0.4 mbar $H_2$ (H--0215), and after $H_2$ withdrawal and evacuation (H--0260; Fig. 5a). Native acquisition timestamps give image-to-image intervals of 18 min 43 s and 27 min 59 s, respectively. These timestamps could not be aligned unambiguously with the handwritten gas-switching record, so they do not establish exact delays from gas admission or withdrawal. Before gas admission and after evacuation, the pressure was typically near $1 \times 10^{-7}$ mbar or lower, depending on pumping duration. The images provided local projected morphology rather than a synchronized measurement of individual terminal-conductance increments. They do not by themselves establish a hydrogen-specific atomic rearrangement mechanism.

## Method S6.3 | Projected junction morphology measurements

Image scale bars calibrated apparent lengths. The same neck-like region and two particle pairs were followed across the before/during/after images. Neck width was measured across the indicated projected constriction. For each particle pair, the minimum projected edge-to-edge separation was measured between the annotated boundaries. Approximate dimensions and measurement positions were retained with the images. Changes were not converted into three-dimensional contact areas, atomic contact counts, hydride fraction or crystallographic phase. Particle overlap in projection was not proof of a fused conductive junction. Segmentation and annotation uncertainty limited interpretation of subnanometre differences, and the imaged field was not substituted for the separate coordinate region used below.

## Method S6.4 | TEM-derived geometry and static resistor-network reconstruction

Particle centres and equivalent-circle diameters were taken from the central $120 \times 120$ nm crop of a 320-nm HAADF-STEM field. Coordinates in [100,220] nm on both axes were translated to the crop frame and exact coordinate/diameter duplicates collapsed, leaving 651 particles (fig. S35a). The projected surface separation of particles i and j was

$$s_{ij} = \sqrt{(x_i - x_j)^2 + (y_i - y_j)^2} - \frac{D_i + D_j}{2}$$

All pairs were screened at candidate cutoffs of 0.5, 1, 1.5 and 2 nm. Virtual left/right electrodes contacted particles whose projected surfaces lay within the chosen boundary reach. Reach sensitivity used 0.5, 1, 1.5, 2, 5 and 10 nm. The spanning component at the 1.5-nm candidate cutoff contained 376 particle nodes and 578 candidate edges (fig. S25a). Source/drain boundary particle sets were retained from the frozen topology. It was also a different field from the in situ TEM observations.

The baseline for the qualitative dynamic model in Methods S6.6–S6.9 used relative edge conductance $\exp[-2 \max(s,0)]$, with $s$ in nanometres. Its arbitrary conductance units were not experimental $G_0$. Baseline power summaries ranked 486 numerically positive-power edges, making the top 1% five edges. A separate $|I_{\text{edge}}| > 10^{-12}$ normalized-current rule gave 327 current-carrying edges. These denominators were numerical descriptors, not independent physical contact counts.

The current static calculations in Fig. 5b used the same 376-node/578-edge topology with a separate finite-transmission conductance assignment. Effective electrical gaps were projected gaps minus a 0.6-nm classification offset. Positive effective gaps were gap-class candidates; nonpositive values were contact candidates. These labels represented a two-dimensional modelling assumption, not directly observed conductive contacts. The primary reference spectrum comprised five channels with transmissions 0.8, 0.55, 0.3, 0.2 and 0.15. Gap transmissions were attenuated by $\exp[-\beta \max(s_{\text{effective}},0)]$ with $\beta = 5\ \text{nm}^{-1}$. Junction conductance was $G_0$ times the summed transmissions (*8*), combined in series with particle access resistance. Access resistance summed $\rho r/A$ over the two particles, with $\rho = 1.3 \times 10^{-7}\ \Omega\ \text{m}$ and circular port radius 0.15 times the particle radius, using consistent length units. A 10-mV local probe was a circuit-model setting, not an inferred division of the macroscopic experimental bias. Two frozen disorder realizations, seeds 22030001 and 22030002, retained identical geometry and topology.

The two finite-transmission realizations preserve every node coordinate, candidate edge and gap/contact label. Their frozen parameter arrays were generated with NumPy default_rng at seeds 22030001 and 22030002. Edge log-rate offsets were independent normal draws with mean 0 and standard deviation 0.45, without clipping. An independent stream at seed + 40,000,000 supplied node standard-normal time-scale offsets and uniform initial-state draws; fast states were initially one when the corresponding uniform draw was below 0.35. Hydrogen uptake/release time constants were $8\text{f}_\text{i}$ and $16\text{f}_\text{i}$ model units, with $\text{f}_\text{i} = (\text{r}_\text{i}/\text{median}(\text{r}))\ \exp(0.35\text{Z}_\text{i})$, without truncation. The same parameter arrays were used in subsequent calculations. Only the parameters entering each model are shared; the five-channel static calculation, earlier relative-conductance dynamics and paired structural-evolution study have distinct conductance and kinetic equations.

## Method S6.5 | Differential edge sensitivity and finite single-edge perturbations

Kirchhoff equations were solved with fixed source and drain potentials. For terminal bias $V$, differential edge sensitivity followed the conductance form of Cohn’s relation (*9*)

$$S_e = \frac{\partial G_{\text{net}}}{\partial g_e} = \frac{{\Delta V_e}^2}{V}$$

This local derivative was distinct from the finite perturbations below. In Fig. 5b(i), sensitivity was shown on a $\log_{10}$ scale; edges at or below $10^{-12}$ were marked separately.

One edge was perturbed at a time against its unchanged realization-specific background. For channel appearance, its transmission spectrum changed from $T_n$ to $T_n + (1 - T_n)aT_{\text{ref},n}$, with $a = 0.1$. For enhanced transmission through an existing connection, it changed to sigmoid[logit($T_n$) + 2a]. These were bounded hypothetical local interventions applied to every candidate edge, not mechanisms assigned from experimental events. Junction conductance and the series access resistance were recombined, and the complete circuit was solved again. The recorded finite effect was the new minus baseline terminal conductance. The inherited global observation factor, 15.4868, scaled all effects equally; it was not independently fitted per edge or realization.

For each of the four combinations of perturbation type and realization, all 578 edges were ranked separately by absolute finite effect. Cumulative sums were normalized by the sum of those 578 absolute effects (fig. S25d). The top 29 edges, approximately 5%, defined each case-specific high-effect set. Gap-class fraction in each set was compared with the baseline 285/578 candidate-edge fraction (fig. S25e). Summed separate perturbations were not the response to simultaneously changing 29 edges, nor a fraction of baseline terminal conductance. Alternative gap classifications and matched sensitivity/initial-conductance comparisons were source-level sensitivities; no ranking identified the junction responsible for a measured increment.

## Method S6.6 | Qualitative dynamic-network geometry and junction states

The earlier qualitative stateful-network model in Methods S6.6–S6.9 provides the simulations in figs. S35–S37. Its relative conductance, slow-state variables and capped numerical procedure are separate from the finite-transmission model of Method S6.10 and the paired structural-evolution example of Method S6.11. The latter is the model used in Fig. 5c and fig. S26.

Earlier models coupled local junction switching to network activity (*10, 11*) and examined how added memory changes spiking dynamics (*12*). The qualitative model used the relative-conductance graph described in Method S6.4, with 376 nodes and 578 edges. Each edge had a binary state $q_e$ and bounded slow variable $m_e$. Conductance was

$$g_e(q,m) = {g_e}^0 \exp[\mathrm{clip}(aq_e + b\, w_e(m_e - 0.5), -2.5, 2.5)]$$

Here $a = 0.5306282511$ and $b = 0.22$. The states and coefficients were dimensionless. For virtual device index $d = 0,…,5$, NumPy default_rng($s + 1000d$) generated quenched variables in the following order: $\eta_e$ from Normal($0,0.45^2$), $\xi_e$ from Normal($0,0.75^2$), $w_e$ from Normal($0,0.50^2$), $\omega_e$ from Normal($1,0.18^2$) clipped to [0.35,1.65], and one $\chi_d$ from Normal($0,0.80^2$). A separate generator with seed $s + 1000d +$ 17 initialized independent $q_e$ with probability 0.35; all $m_e$ began at 0.5. These virtual devices were stochastic realizations, not additional experimental networks.

Unit-potential boundary conditions were 1 and 0 on the left and right. Internal potentials satisfied the Kirchhoff balance at each node. For an oriented edge, $u_e$ was the unit-bias voltage drop and $I_e = g_e u_e$. Terminal conductance was the net current leaving the source, bounded below by zero in the implementation. The initial solution defined $v_{\text{ref}}$ as the 90th percentile of $|u_e|$ above $10^{-12}$; $\max(v_{\text{ref}},10^{-12})$ remained the denominator throughout that virtual device’s protocol.

## Method S6.7 | Junction hazards, slow variables and numerical integration

The dimensionless electrical drive was $D_e = \text{clip}(|V_{\text{model}} u_e|/\max(v_{\text{ref}},10^{-12}),0,2)$. The log flip hazard and bounded rate were

$$
\begin{aligned}
\ell_e &= \ln(0.0002) + \eta_e + 0.85\, D_e + 0.95\, h\, \omega_e + 0.35\, h\, D_e \\
&\quad + 0.70\, \xi_e (m_e - 0.5) + \chi_d\, h\, (m_e - 0.5) + q_e \ln(0.90)
\end{aligned}
$$

$$
\lambda_e = \text{clip}(\exp(\ell_e), 10^{-10}, 0.08)
$$

The same expression selected either binary transition; the $q_e \ln(0.90)$ term applied a reverse-state multiplier before clipping. Local changes were coupled through a fresh Kirchhoff solution after every flip. Each unit model step used continuous-time event sampling (*13*). An exponential waiting time with mean $1/\Sigma\lambda_e$ was drawn, followed by an edge with probability $\lambda_e/\Sigma\lambda_e$. If its waiting time exceeded the remaining step, no further event occurred in that step. Otherwise the state flipped, conductance was recomputed and hazards were updated. The loop stopped below $10^{-9}$ remaining time or at 24 flips. At the cap, unused event time was not simulated. This cap was numerical rather than a physical activity limit.

After the event loop, the slow target used $z_e = |V_{\text{model}} u_e|/\max(v_{\text{ref}},10^{-12})$ from the final pre-memory solution. The ordered update was

$$
{m_e}^{*} = \text{clip}[0.20 + 0.55\, \frac{\text{clip}(z_e, 0, 1.5)}{1.5} + 0.05\, h, 0, 1]
$$

$$
\tilde{m_e} = m_e + \frac{{m_e}^{*} - m_e}{80}
$$

$$
{m_e}^{\text{next}} = \text{clip}[\tilde{m_e} + 0.055\, n_e (1 - \tilde{m_e}), 0, 1]
$$

Here $n_e$ counted all flips of that edge during the step. Event writing used the already relaxed value of $m$. The original step trace stored conductance before the slow update and memory descriptors after it; these were not treated as a synchronized electrical state. Synchronized movie states were saved separately. Neither model time nor normalized conductance was calibrated to experimental seconds or $G_0$ in this qualitative implementation.

## Method S6.8 | Chemical drive, protocols and model observables

Chemical drive $h$ entered both hazards and the slow target. $h = 1$ was a dimensionless simulated stimulus, not a specified concentration. Low, anchor and high biases were 0.75, 1 and 1.25 model units. Conditioning lasted 60 steps, PRE 120 and ON 80, with early/late readouts over 20 steps. Simulated bidirectional scans used twelve cycles and twenty-one points per leg up to magnitude 1.3 (figs. S35–S37).

Internal flip rate was the number of binary transitions per readout step, without the experimental crossing detector. The model $P_{99}$ endpoint used absolute changes in terminal conductance across binary flips in the selected late-20-step event catalogue. The implementation returned zero for an empty model event catalogue. This convention differed from experimental all-increment $P_{99}$ and from missing detected-amplitude medians when no experimental detection was available. Adjacent sampled conductance increments, internal flips and slow-state contributions remained distinct model quantities. Compatibility with experimental patterns did not establish one-to-one microscopic event correspondence.

## Method S6.9 | Ablations, stochastic realizations and saved model outputs

The no-memory arm fixed $m$ at 0.5 and removed its conductance and hazard terms. The no-chemical-coupling arm set $h$ to zero in hazards and slow-state updates. The fixed hazard-voltage-map arm froze only the map used in the hazard to its initial unit-drop values; Kirchhoff readout and voltage-dependent slow updates continued to evolve. It did not remove all network current redistribution.

The six-realization baseline used parameter seed 20260818. Protocol random seeds were $s + 10000d + 100p + g$ for path index $p = 0,1$ and gas index $g = 0,1$; principal ablations added 700000. Baseline sensitivity used eight ensemble seeds, 20260818–20260825. One-at-a-time 0.8× and 1.2× changes to the chemical hazard coefficient, slow relaxation time and event-write fraction used seeds 20260818, 20260821 and 20260824. All other rules remained fixed. Qualitative gates required at least four of six positive recruitment changes, four of six positive $P_{99}$ changes, four of six decaying Air path imprints, and both signs of chemical-by-history modulation. Gate fractions were descriptive simulation outcomes rather than experimental confidence levels.

Supplementary Movie S2 combines a positional schematic, the paired structural-evolution example of Method S6.11 and two held-out-batch experimental records (Fig. 5b,c, fig. S26 and Fig. 4). The earlier qualitative-model trajectories and stochastic seeds underlying figs. S35–S37 remain available in the model source data.

## Method S6.10 | Finite-rate transport candidates and measurement-aware Air diagnostics

A separate exploratory implementation used finite-channel junction transport on the same topology. It did not replace the qualitative model above (fig. S37e,f). The primary fast-state amplitude was 0.1, effective clock multiplier 16, global observation factor 15.4868 and local circuit probe 10 mV, inherited from earlier Air calibration. Those settings remained fixed during the later diagnostics; they were not independently identified atomic attempt rates, local experimental voltages or material constants. All diagnostic Air records had already been examined in previous work. The later comparisons therefore did not constitute a new blind test.

The observation operator integrated the exact piecewise-constant stochastic conductance path over a finite rectangular aperture before differencing:

$$\bar{G}_k = \frac{1}{w} \int_{l_k}^{r_k} G(t)\,\mathrm{d}t, \quad w = r_k - l_k$$

The primary aperture and sampling interval were 20 ms; 25-ms sampling and start/centre/end timestamp placements were sensitivities. Samples whose integration support extended beyond the simulated path were dropped rather than constant-padded. No noise was injected. A 20-ms aperture is consistent with NPLC = 1 at 50 Hz, but the original long-Air record’s NPLC, range and timestamp placement were not independently recovered for this comparison. The operator was a physically motivated observation scenario, not a verified reconstruction of all instrument settings.

For Air intermittency, one local slow binary configuration was added at the initial gap-class edge with largest differential sensitivity, selected without experimental activity timing. Its two-hop neighbourhood defined the local coupling region. One arm changed that edge’s transmission logit by at most log(2); a second also permitted a bounded log(4) modulation of the neighbourhood fast-state barrier. Preset slow times were 600 and 1,200 effective seconds. Two disorder seeds, two time scales and two arms generated eight trajectories; the two no-slow baselines were retained. Joint continuous-time sampling and Kirchhoff re-solving included both fast and slow events (*13*). Reusing a random-stream identifier across arms did not produce event-by-event paired realizations after adding transition channels.

All candidates were assessed over [20,10800) effective seconds. Full non-overlapping 60-s windows began at 20 s and ended no later than 10760 s, giving 179 windows per trace. Fixed 0.005 $G_0$ crossings after the observation operator supplied rate distributions, empirical cumulative distributions and the fraction above 1 Hz. Count dispersion used the sample variance divided by the mean of 60-s counts, with degrees of freedom one; it was undefined at zero mean. This window-specific descriptor differed from the 1-s Fano summaries elsewhere in the exploratory source archive. No requirement placed simulated bursts at experimental absolute times. Failed candidate outcomes remained in the comparison, and no additional slow variable or parameter search was introduced to force agreement.

## Method S6.11 | TEM-directed paired structural evolution and terminal activity

The paired structural-evolution study is an illustrative model of persistent chemical activity under electrical reweighting (Fig. 5c and fig. S26). It uses the 376-node, 578-edge topology and finite-transmission reference of Methods S6.4–S6.5, not the in situ TEM field or a full-device reconstruction. Each edge has a binary fast state $x_e$; node hydrogen loading $u_i$ and the affected junction's reversible/residual geometry states r and $m$ are distinct. The initial electrical gaps and series particle-access resistances are those of the frozen Air circuit. The persistent-cycle dataset contains neck-widening and withdrawal-residual-gap families, with nonmandatory and bottleneck placements. Reversible ON-opening belongs to the preceding mapping sensitivity, not a third independently tested family in this dataset.

For junction transport, reference transmissions are $w_n = (0.8, 0.55, 0.3, 0.2, 0.15)$. Gap candidates use $t_{en} = w_n \exp[-5 \max(d_e,0)]$ and $T_{en} = t_{en} + (1 - t_{en})0.1x_ew_n$, with $d$ in nm. Contact candidates use $\mathrm{sigmoid}[\mathrm{logit}(w_n) + 0.1(2x_e - 1)]$. On the affected gap edge, its positive baseline attenuation is increased by $\beta\eta\delta d$, with $\beta = 5$ $nm^{-1}$ and $\eta = 1$ in the central mapping; the same fast-channel rule remains. On the affected neck edge, $T$ is transformed to $1 - (1 - T)^c$ with $c = (W/W_0)^p$, $W_0 = 3$ nm and $p = 1$. Here $W$ is the instantaneous neck width; $W_0$ normalizes the width ratio so that $c$ is dimensionless and equals one at the reference width. The exponent $p$ controls the strength of this geometry-to-transmission mapping while retaining bounded transmissions. Each $T$ remains in [0,1]. Junction conductance is $G_0\Sigma T$ and is combined in series with the unchanged reference access resistance, followed by a complete Kirchhoff solve. Geometry changes the five existing transmission channels without changing the candidate-edge set.

Fast hazards use the junction-region voltage $V_{\mathrm{J},e} = I_e/g_{\mathrm{J},e}$ and power $P_{\mathrm{J},e} = V_{\mathrm{J},e}^2 g_{\mathrm{J},e}$ after each circuit solution, not the entire edge voltage including access resistance. The log clock is $L_e = \ln(0.001) + \ell_e + 0.85v_e + 0.35p_e$. Here $v$ is $\ln(1 + |V_\mathrm{J}|/V^*)$ minus its reference-Air value, and $p$ is $\ln(1 + P_\mathrm{J}/P^*)$ minus its reference-Air value. $V^*$ and $P^*$ are the reference circuit's 90th-percentile magnitudes, floored at $10^{-12}$ V and $10^{-20}$ W. With $\Delta = \ln(0.65/0.35)$, available $0 \rightarrow 1$ and $1 \rightarrow 0$ hazards are $16 \exp(L)/(1 + \exp(\Delta))$ and $16 \exp(L)/(1 + \exp(-\Delta))$, respectively. Only the 285 initial gap-class candidates switch in this study. The full branch multiplies either available direction by $\exp(\mathrm{bu_e})$, with $b = 1$, $u_e = (u_i + u_j)/2$ and zero directional tilt. The no-direct-rate branch sets $b = 0$ while preserving uptake, geometry and electrical feedback. Direct stochastic sampling consumes an exponential integrated-hazard budget and selects a connection in proportion to its current hazard; every switch triggers a circuit re-solve. No rate cap or external spike source is applied.

A fixed hydrogen reference loading is defined by $u_{\mathrm{ref}} = a_{\mathrm{ref}}/(1 + a_{\mathrm{ref}})$, with $a_{\mathrm{ref}} = \mathrm{sqrt}(c_{\mathrm{ref}}/c_{50})$, $c_{\mathrm{ref}} =$ 10,000 ppm and $c_{50} =$ 6,245 ppm. It is positive and shared across the structural profiles and gas branches. The instantaneous loading target $u_{\mathrm{target}}(\mathrm{t})$ equals $u_{\mathrm{ref}}$ during $H_2$ commands and zero during Air commands. Each node relaxes exponentially toward this target using its on- or off-command time constant from Method S6.4. Initial loading is zero; residual loading carries between cycles. On each slow step of duration $\Delta t = 0.25$ model units, the exact loading update is performed before the geometry and hazard updates. Setting the Air target to zero does not reset the node loading or geometry states. The loading law is a saturating exploratory mapping, not measured H/Pd stoichiometry or a prescribed hydride phase fraction.

For the affected junction, $u_{\mathrm{before}}$ and $u_{\mathrm{after}}$ are the mean loadings of its two endpoint nodes before and after a slow step. The code variable progress is defined as progress = $(u_{\text{before}} + u_{\text{after}})/(2u_{\text{ref}})$. Thus its normalization uses the fixed positive reference loading, not the instantaneous gas-command target, including during Air release. In the evolving-geometry arm, the reversible state updates as $r_{\text{next}} = \text{progress} + (r - \text{progress}) \exp(-\Delta t/\tau_r)$, with $\tau_r = 8$ model units. For the neck family, $W = W_0 + (1.5\text{ nm})r + (1.7\text{ nm})m$ and $m_{\text{next}} = 1 - (1 - m) \exp[-\Delta t \cdot \text{progress}/\tau_m]$. For the residual-gap family, $\delta d = (1.4\text{ nm})m$ and $m_{\text{next}} = 1 - (1 - m) \exp[-a_{\text{rel}} \max(u_{\text{before}} - u_{\text{after}},0)/u_{\text{ref}}]$. Both states remain within [0,1], giving reversible/residual neck-width bounds of 1.5/1.7 nm and a residual-gap bound of 1.4 nm. Rapid-reference and persistent-slow profiles use $\tau_m = 20$ and 240 model units, respectively, and $a_{\text{rel}} = 3.0$ and 0.15. These bounded geometry mappings and rate parameters are scenario assumptions, not values fitted to the three TEM time points.

Twelve registered stochastic streams, 49111701–49111712, covered neck, nonmandatory-gap and bottleneck scenarios in the two disorder realizations. Each stream was paired across rapid-saturation and persistent-slow structural profiles, giving 24 profile-specific trajectories. Each was evaluated over five 180-unit cycles, with nominal hydrogen input from time 60 to 120 and air otherwise, at the locked 10,000-ppm input. Both geometry arms started from the same finite 600-unit Air conditioning state; this was not described as equilibrium. The full branch carried its fast state, residual geometry, hydrogen loading, random-generator state and unspent integrated hazard continuously into the next cycle. An early-frozen-geometry arm retained its initial geometry while keeping hydrogen loading and the candidate fast chemical coupling. There were 240 arm-specific cycle states: 120 evolving and 120 early-frozen. The two disorder realizations share one topology and are not independent structural replicates.

Intervention locations were chosen from initial geometry and electrical criteria before the new activity outcomes; the preselected bottleneck was retained as a separate failure-boundary scenario. No outcome-dependent reselection or refitting was performed.

For every arm and cycle, full $H_2$, same-duration sham and no-direct-rate branches forked from the same pre-ON fast state, slow geometry, hydrogen loading, random state and unspent hazard. Sham used continued air input, including release of residual hydrogen; it was not a reset network. Only the full branch supplied the next-cycle initial state. The air and stable-ON windows were [30.05,60) and [90.05,120), each 29.95 model units; transition and recovery windows were kept separately. Let $G_{\text{patch}}(\text{t})$ denote the unscaled, right-continuous piecewise-constant terminal-conductance path in $G_0$ units. The observation multiplier $C_{\mathrm{obs}} \approx 15.4868$ rescales the whole terminal path, including its initial value and all jumps; it does not modify edge conductances, Kirchhoff solutions or switching hazards. The simulated samples are defined by $G_{\mathrm{obs}}(t_k) = \frac{C_{\mathrm{obs}}}{w} \int_{t_k-w}^{t_k} G_{\mathrm{patch}}(s)\mathrm{d}s$, with trailing aperture width $w = 0.020$ model units and sample endpoints $t_k = 0.025\mathrm{k}$ for integer $k$. The integral is evaluated exactly on the continuous path before sampling and differencing, rather than by averaging already digitized samples. Only samples whose complete aperture lies within the 180-unit path are retained; the first valid endpoint is 0.025. Adjacent integrated samples are then differenced. The fixed detector counted $|\Delta G| > 0.005\ G_0$. The local circuit probe is 10 mV and the catalogue-clock multiplier is 16. These inherited observation and clock scales are not independently identified macroscopic-device or atomic material constants; the model time units are not independently calibrated to experimental seconds. Internal switches, finite single-switch terminal jumps, instantaneous sampled differences and integrated supra-threshold increments remained separate outputs. ON-minus-preceding-Air and ON-minus-same-duration-sham contrasts were reported separately.

Electrical reweighting was assessed at the same ON phase, time 105. A common post-conditioning fast-state vector was frozen while only the two adjacent cycles' slow geometries were exchanged. Differential edge sensitivities and finite flips of all 578 candidate edges were evaluated, retaining the actual active-edge flag. The primary reweighting criterion was a sensitivity cosine distance of at least 0.05, defined as one minus the normalized inner product of the two sensitivity vectors. This was an operational gate, not a material constant. The alternative check froze the earlier cycle's actual time-105 fast vector across both geometries. Identical earlier-cycle fast-event catalogues were also replayed through earlier/later geometries, isolating observability changes without changing event locations, times or states. These deterministic interventions did not imply that every hypothetical candidate edge actually switched.

All 96 adjacent evolving pairs were retained, comprising 48 rapid-reference and 48 persistent-slow pairs. A pair was classified as retaining activity only if the stable-ON count in each cycle exceeded both its preceding-air count and its same-duration sham count. Outcomes, continuous distances and near-disconnection flags were retained regardless of sign or gate status. Summary units were trajectories; adjacent pairs and repeated cycles were not treated as independent devices. Within the persistent-slow evolving arm, we selected the first adjacent pair in the locked order that met the primary electrical-reweighting criterion and retained activity in both cycles. Selection did not maximize the activity difference. The complete protocol, state tables, alternative-fast-state check and negative results accompany fig. S26. The paired comparisons test conditional mechanism compatibility rather than universal cross-state robustness or microscopic-mechanism identification.